\documentclass[preprint, 12pt, sort&compress]{elsarticle}

\usepackage{extsizes}

\usepackage[version=3]{mhchem}
\usepackage{amssymb}
\usepackage[left=1.5cm,right=1.5cm,top=1.785cm,bottom=2.0cm]{geometry}
\usepackage{balance}
\usepackage{mathptmx}
\usepackage{sectsty}
\usepackage{graphicx}
\usepackage{lastpage}
\usepackage[format=plain,justification=justified,singlelinecheck=false,
  font={stretch=1.125,small,sf},labelfont=bf,labelsep=space]{caption}
\usepackage{float}
\usepackage{fancyhdr}
\usepackage{fnpos}
\usepackage[british]{babel}
\addto\captionsbritish{}
\usepackage{array}
\usepackage{droidsans}
\usepackage{charter}
\usepackage[T1]{fontenc}
\usepackage{lmodern}  
\usepackage[utf8]{inputenc}
\usepackage[usenames,dvipsnames]{xcolor}
\usepackage{setspace}
\usepackage[compact]{titlesec}
\usepackage{hyperref}
\usepackage{epstopdf}

\usepackage{booktabs}
\usepackage{tabularx}
\usepackage{ragged2e}
\usepackage{enumitem}
\usepackage{xurl}
\usepackage{microtype}

\definecolor{cream}{RGB}{222,217,201}
\definecolor{draftblue}{RGB}{20,63,112}
\definecolor{lightcream}{RGB}{247,245,238}
\definecolor{rscbar}{RGB}{147,166,184}

\hypersetup{
  colorlinks=true,
  linkcolor=draftblue,
  citecolor=draftblue,
  urlcolor=draftblue,
  pdftitle={Topology and Curvature in Carbon Lattices},
  pdfauthor={G. B. Kanegae, R. Paupitz, R. M. Tromer, D. S. Galv\~ao, L. A. Ribeiro Junior and A. F. Fonseca}
}

\newcolumntype{Y}{>{\RaggedRight\arraybackslash}X}
\newcolumntype{L}[1]{>{\RaggedRight\arraybackslash}p{#1}}

\usepackage{doi}

\usepackage[normalem]{ulem}

\begin{document}

\pagestyle{fancy}
\thispagestyle{plain}
\fancypagestyle{plain}{\renewcommand{\headrulewidth}{0pt}}

\makeFNbottom
\makeatletter
\renewcommand\LARGE{\@setfontsize\LARGE{15pt}{17}}
\renewcommand\Large{\@setfontsize\Large{12pt}{14}}
\renewcommand\large{\@setfontsize\large{10pt}{12}}
\renewcommand\footnotesize{\@setfontsize\footnotesize{7pt}{10}}
\makeatother

\renewcommand{\thefootnote}{\fnsymbol{footnote}}
\renewcommand\footnoterule{\vspace*{1pt}%
  \color{cream}\hrule width 3.5in height 0.4pt \color{black}\vspace*{5pt}}
\setcounter{secnumdepth}{5}

\makeatletter
\renewcommand\@biblabel[1]{#1}
\renewcommand\@makefntext[1]{\noindent\makebox[0pt][r]{\@thefnmark\,}#1}
\makeatother
\renewcommand{\figurename}{\small{Fig.}~}
\sectionfont{\sffamily\Large}
\subsectionfont{\normalsize}
\subsubsectionfont{\bfseries}
\setstretch{1.125}
\setlength{\skip\footins}{0.8cm}
\setlength{\footnotesep}{0.25cm}
\setlength{\jot}{10pt}
\titlespacing*{\section}{0pt}{4pt}{4pt}
\titlespacing*{\subsection}{0pt}{15pt}{1pt}

\fancyfoot{}
\fancyfoot[LO,RE]{\vspace{-7.1pt}\includegraphics[height=9pt]{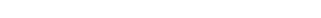}}
\fancyfoot[CO]{\vspace{-7.1pt}\hspace{13.2cm}\includegraphics{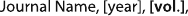}}
\fancyfoot[CE]{\vspace{-7.2pt}\hspace{-14.2cm}\includegraphics{RF}}
\fancyfoot[RO]{\footnotesize{\sffamily{1--\pageref{LastPage}~\textbar\hspace{2pt}\thepage}}}
\fancyfoot[LE]{\footnotesize{\sffamily{\thepage~\textbar\hspace{3.45cm}1--\pageref{LastPage}}}}
\fancyhead{}
\renewcommand{\headrulewidth}{0pt}
\renewcommand{\footrulewidth}{0pt}
\setlength{\arrayrulewidth}{1pt}
\setlength{\columnsep}{6.5mm}
\setlength\bibsep{1pt}

\makeatletter
\newlength{\figrulesep}
\setlength{\figrulesep}{0.5\textfloatsep}
\newcommand{\topfigrule}{\vspace*{-1pt}%
  \noindent{\color{cream}\rule[-\figrulesep]{\columnwidth}{1.5pt}}}
\newcommand{\botfigrule}{\vspace*{-2pt}%
  \noindent{\color{cream}\rule[\figrulesep]{\columnwidth}{1.5pt}}}
\newcommand{\dblfigrule}{\vspace*{-1pt}%
  \noindent{\color{cream}\rule[-\figrulesep]{\textwidth}{1.5pt}}}
\makeatother

\setlist[itemize]{leftmargin=*,itemsep=1.5pt,topsep=3pt,parsep=0pt}
\setlist[enumerate]{leftmargin=*,itemsep=1.5pt,topsep=3pt,parsep=0pt}

{\sffamily\fontsize{22}{24}\selectfont Chemical Society Reviews\hfill
\raisebox{0pt}[0pt][0pt]{\includegraphics[height=55pt]{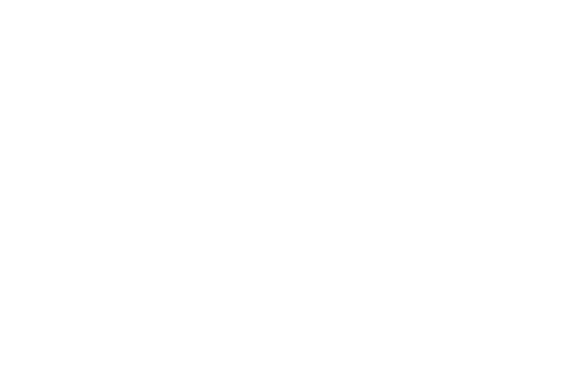}}\\[1ex]
\begingroup\setlength{\fboxsep}{0pt}%
\colorbox{rscbar}{\parbox[c][0.72cm][c]{\textwidth}{\hspace{0.28cm}\color{white}\sffamily\large REVIEW}}%
\endgroup}\par
\vspace{1em}
\sffamily
\begin{tabular}{m{4.5cm} p{13.5cm}}
\includegraphics{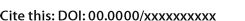} &
\noindent\LARGE{\textbf{Topology and Curvature in Carbon Lattices: From Two-Dimensional Allotropes to Nanotubes}}\\
\vspace{0.3cm} & \vspace{0.3cm}\\
& \noindent\large{Guilherme Brunharo Kanegae\textit{$^{a}$},
Ricardo Paupitz\textit{$^{b}$}, Raphael Matozo Tromer\textit{$^{c}$},
Douglas Soares Galv\~ao\textit{$^{a}$}, Luiz Antonio Ribeiro Junior\textit{$^{d,e}$}
 and Alexandre F. Fonseca\textit{$^{\ast a}$}}\\
\includegraphics{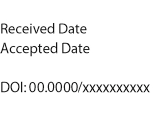} &
\noindent\normalsize{Carbon materials provide a uniquely broad platform for relating atomic connectivity to physical behaviour across dimensions. This review develops a topology--curvature framework for planar carbon lattices and their one-dimensional descendants: nanotubes, nanoribbons and nanoscrolls. Graphene serves as the reference Hamiltonian and structural network, while graphyne-family, porous, non-hexagonal, fullerene-derived, azulenoid/kekulene-inspired and amorphous monolayers define the broader design space. The emphasis is physical: we examine how real-space connectivity, boundary conditions, curvature-induced rehybridisation, strain, finite-width confinement and reciprocal-space topology control band gaps, mechanical and thermal response, magnetism, optical behaviour, chemical reactivity and applications. We show that rolling, cutting and scrolling are not merely geometric operations but transformations that change the underlying quantum, mechanical and chemical problem, and we distinguish explicitly between experimentally realised structures and theoretical predictions through a set of evidence classes. We also assess how computation, synthesis and multimodal characterisation can converge on reliable structural validation, and we propose falsification-oriented workflows and reporting standards for new carbon lattices. The intended outcome is a physics-based set of transferable structure--property--function rules rather than a catalogue of named allotropes.}\\
\end{tabular}
\vspace{0.6cm}

\renewcommand*\rmdefault{bch}\normalfont\upshape
\rmfamily
\section*{}
\vspace{-1cm}

\footnotetext{\textit{$^{a}$~Department of Applied Physics, Gleb Wataghin Institute of Physics, Universidade Estadual de Campinas (UNICAMP), 13083-859 Campinas, SP, Brazil. E-mail: afonseca@ifi.unicamp.br}}
\footnotetext{\textit{$^{b}$~Department of Physics, IGCE, S\~ao Paulo State University (UNESP), Rio Claro, S\~ao Paulo 13506-900, Brazil.}}
\footnotetext{\textit{$^{c}$~Institute of Physics, University of Bras\'ilia (UnB), Bras\'ilia, Federal District 70910-900, Brazil.}}
\footnotetext{\textit{$^{d}$~Department of Physics, Norwegian University of Science and Technology, NO-7491 Trondheim, Norway.}}
\footnotetext{\textit{$^{e}$~Computational Materials Laboratory (LCCMat), Institute of Physics, University of Bras\'ilia, Bras\'ilia, Federal District, 70910-900, Brazil.}}

\begin{figure*}[t]
\centering
\fcolorbox{cream}{lightcream}{%
\parbox{0.965\textwidth}{
\sffamily\small
\textbf{Key learning points}
\begin{enumerate}
  \item Topology, curvature and dimensional confinement provide a common framework for understanding planar and one-dimensional carbon lattices.
  \item Rolling, cutting or scrolling a graphene-like sheet changes the allowed electronic states through boundary conditions, symmetry breaking and orbital rehybridisation.
  \item Real-space structural topology must be distinguished from reciprocal-space concepts such as Berry phase, Berry curvature and symmetry-protected electronic states.
  \item Stability in a calculation does not, by itself, establish synthesisability; validation requires plausible formation pathways and experimental fingerprints.
  \item Reliable progress requires theory, synthesis, spectroscopy and atomically resolved characterisation to operate as a closed, falsification-oriented feedback loop.
\end{enumerate}
}}
\end{figure*}

\section{Introduction: why topology and curvature now?}
\label{sec:introduction}

\subsection{Carbon lattices beyond graphene}

Carbon provides an unusually clear demonstration that chemical composition alone does not determine materials behaviour. The same element forms closed molecular cages, tubular crystals and atomically thin sheets, depending on how its atoms are bonded and how the resulting network is arranged in space. The identification of \ce{C60}, the observation of graphitic carbon nanotubes and the electrical characterisation of atomically thin graphitic films established fullerenes, nanotubes and graphene as distinct low-dimensional forms of carbon.\cite{Kroto1985C60,Iijima1991Helical,Novoselov2004Electric} Among them, graphene is the natural reference lattice for this Review: it consists of threefold-coordinated carbon atoms arranged in a periodic honeycomb network, and its low-energy electronic structure has supplied much of the language used to describe two-dimensional carbon and the nanotubes obtained by rolling a hexagonal sheet.\cite{Geim2007Rise,Hamada1992New}

Graphene's reference status is not merely historical; it is also pedagogical. A single $p_z$ orbital per carbon atom on a honeycomb lattice is sufficient to explain why, in a nearest-neighbour tight-binding description, two bands touch at the inequivalent $K$ and $K'$ points, an idea that can be traced to Wallace's band-theory treatment of graphite.\cite{Wallace1947Band} This simple model provides a powerful first language for semimetallicity, chirality-dependent nanotube gaps and confinement effects in graphene nanoribbons. Yet it also exposes the limits of analogy. Once the bond graph contains acetylenic linkages, odd-membered rings, large pores, fused non-benzenoid motifs or disorder, the phase relations that create graphene's Dirac points may be preserved, shifted, distorted or destroyed. The relevant question is therefore not whether a candidate lattice visually resembles graphene, but which parts of the graphene Hamiltonian survive once the network topology and geometry have changed.

Graphene is, however, a reference point rather than the endpoint of carbon-lattice design. Long before graphene was isolated, planar networks containing both $sp$- and $sp^2$-bonded carbon were proposed as alternative layered phases.\cite{Baughman1987Structure} First-principles calculations later suggested that selected graphyne-family lattices can also host Dirac-like cones, including structures that lack graphene's full hexagonal symmetry.\cite{Malko2012Graphynes} The subsequent report of graphdiyne films demonstrated the synthetic appeal of acetylenic carbon networks, although the structural precision and the quality of the evidence remain uneven across the graphyne family.\cite{Li2010Architecture,Gao2019Graphdiyne} More recently, bottom-up synthesis produced a metallic biphenylene network containing periodically arranged four-, six- and eight-membered rings.\cite{Fan2021Biphenylene} Graphenylene, which is likewise built from biphenylene-type units but contains four-, six- and twelve-membered rings, has been reported from a bottom-up chemical route and is predicted to be semiconducting.\cite{du2017,brunetto2012nonzero} In parallel, atomically resolved microscopy revealed a free-standing amorphous carbon monolayer with a broad ring-size distribution,\cite{Toh2020Synthesis,Tromer2021} and an interlayer-cleavage strategy yielded a covalently bonded fullerene monolayer network.\cite{Hou2022Fullerene} These advances extend the experimental landscape from dense crystalline sheets to porous, non-benzenoid, disordered and cluster-assembled networks. They also show why structures that share the label ``two-dimensional carbon'' cannot be treated as equivalent: their connectivity, ring statistics, local bonding, degree of order and level of experimental validation differ substantially.

A useful way to view the present field is as a sequence of controlled departures from an ideal honeycomb sheet. Replacing some C--C bonds by acetylenic linkers lowers the areal carbon density and creates pores; rotating bonds or inserting non-hexagonal rings redistributes strain and may break bipartite symmetry; finite width introduces edges and intervalley mixing; and rolling imposes circumferential quantisation and curvature-induced rehybridisation. Scrolling preserves curvature but removes the closed periodic boundary condition of a nanotube, whereas perforating a sheet introduces internal edges. Each departure changes more than one property at once. A pore, for example, simultaneously changes the accessible surface area, the electronic hopping pathways, the mechanical load paths and the available adsorption sites; a curved bond changes orbital orientation, local strain and chemical susceptibility. This coupling is why the Review is organised around descriptors and mechanisms rather than around a list of named allotropes.

The breadth of the field also reflects the convergence of literatures that developed largely independently. For two-dimensional carbon, the framework presented here builds on the work that established the electronic physics of graphene, including its Dirac fermions, Berry phase and Klein tunnelling, as well as its epitaxial and suspended forms.\cite{Novoselov2005DiracFermions,Zhang2005BerryPhase,Berger2006EpitaxialGraphene,Katsnelson2006Klein,Meyer2007SuspendedGraphene} For one-dimensional carbon, it relies on the studies that established the synthesis, structural assignment and electronic quantisation of carbon nanotubes.\cite{Iijima1993SWCNT,Bethune1993CobaltCatalysedCNT,Mintmire1992FullereneTubules,Saito1992GrapheneTubules,Thess1996CrystallineRopes}

\subsection{Why this review is needed}

The growth of the field has naturally encouraged material-centred accounts. Graphene, carbon nanotubes and graphdiyne, for example, each support extensive and largely self-contained bodies of literature.\cite{Geim2007Rise,Niyogi2002Chemistry,Gao2019Graphdiyne} This organisation is useful for specialists, but it makes it harder to identify which conclusions transfer from one lattice family to another. A band-gap trend attributed to porosity may instead arise from boundary conditions or sublattice symmetry; a mechanical response associated with a named allotrope may be controlled more directly by ligament orientation and ring adjacency; and a stability claim for a planar lattice does not establish that every corresponding nanotube, nanoribbon or nanoscroll is mechanically viable or synthetically accessible.

The need for a transferable framework is greatest at the interface between chemistry and physics. In chemical language, carbon lattices are described through local bonding motifs, reaction pathways, precursor design and structural fingerprints. In physical language, the same systems are described through Bloch states, boundary conditions, valley mixing, phonon scattering, gauge fields, excitons and transport channels. Both descriptions are necessary, but neither is sufficient on its own. A graph-theoretical change in ring connectivity may alter aromatic stabilisation and, at the same time, the allowed electronic wavefunctions. A curvature field may be described chemically in terms of pyramidalisation and $\pi$-orbital misalignment, while the same deformation appears physically as a perturbation of hopping amplitudes, strain fields or local charge distribution. The curvature dependence of nanotube addition reactions illustrates this dual character: convex and concave surfaces can differ in reactivity because curvature changes the local bonding geometry and the cost of forming new covalent bonds.\cite{Haddon1993Chemistry,Chen2003ConvexConcave}

This Review therefore adopts a mechanism-led rather than catalogue-led organisation. Its starting point is that \emph{topology} and \emph{geometry} play different but coupled roles. In the practical, real-space sense used here, topology describes which atoms are connected, how bonds form rings, how rings are adjacent to one another, whether pores form connected pathways and whether the network can be divided into distinct sublattices. Geometry describes how that network is embedded in space through bond lengths, bond angles, strain, corrugation and curvature. Electronic band topology, which includes the Berry phase, Berry curvature and symmetry-protected states, is a separate reciprocal-space concept; it is treated explicitly where relevant rather than conflated with structural topology. The distinction matters because a lattice with non-hexagonal rings is not automatically a topological electronic material, whereas atomically precise graphene nanoribbons can realise distinct electronic topological phases even though their carbon backbone remains locally graphene-like.\cite{Rizzo2018TopologicalBand,Groening2018TopologicalQuantum}

The central premise is therefore not simply that carbon lattices are diverse, but that their diversity can be rationalised by transferable physical rules. Topology supplies the discrete network constraints---ring content, connectivity, porosity, sublattice organisation and defect structure---within which a carbon lattice can respond. Curvature and finite-size confinement supply geometric and boundary-condition perturbations that change orbital alignment, allowed wavevectors, strain distribution and symmetry. This distinction is essential for one-dimensional systems. A nanotube imposes periodic boundary conditions around a closed circumference; a nanoribbon imposes edge-dependent finite-width confinement; and a nanoscroll introduces curvature and interlayer overlap without closing the circumference into a single periodic loop. Controlled fabrication experiments have shown that carbon nanoscrolls obtained from monolayer graphene can retain tube-like hollow morphologies while exhibiting electronic and phonon behaviour that differs from that of flat graphene.\cite{Xie2009CarbonNanoscrolls}

The aim is not to argue that a single descriptor controls all properties. Rather, the Review asks which descriptors remain predictive across related families and where they fail. Ring statistics are useful for discussing strain and disorder, but they do not by themselves determine a band gap. Curvature is useful for discussing reactivity and the electronic structure of small-diameter nanotubes, but its effect depends on chiral angle, radius, local relaxation and environment. Porosity can enhance molecular access, but the same missing density may reduce stiffness and interrupt charge transport. A central task is therefore to formulate structure--property rules together with their limits. This is particularly important for applications, in which a descriptor that improves one performance metric often degrades another.

\subsection{Scope, evidence classes and terminology}
\label{sec:scope}

The core scope comprises graphene as a benchmark; graphyne- and graphdiyne-related lattices; periodic porous and non-hexagonal all-carbon sheets; biphenylene-, azulenoid-, kekulene- and fullerene-derived networks; monolayer amorphous carbon; and the one-dimensional structures derived from, or structurally related to, these parent lattices. Nanotubes, nanoribbons and nanoscrolls are treated as distinct one-dimensional limits rather than as interchangeable curved or confined forms. Defects are included when they change ring topology, induce curvature, create junctions or control an experimentally relevant property. Electronic, mechanical, thermal, magnetic, optical and interfacial behaviour is discussed where it can be traced to these structural descriptors. Applications in nanoelectronics, sensing, energy storage, catalysis and molecular transport are treated as tests of the resulting structure--property--function framework rather than as independent device surveys.

Several neighbouring subjects serve only as supporting context. Graphite and multilayer graphene are discussed where interlayer interactions influence synthesis or characterisation. Conventional carbon nanotubes provide the essential benchmark for roll-up geometry, chirality and curvature effects, but this article is not intended as a general review of nanotube science. Isolated fullerenes, heteroatom substitution, covalent functionalisation, composites and complete devices are considered only when they clarify a transferable topology--curvature mechanism or an experimental validation problem. These boundaries are necessary to retain both depth and accessibility within the length of a full \emph{Chemical Society Reviews} article.

A persistent difficulty in this field is that visually similar structural models can rest on very different forms of evidence. We therefore use a simple, author-defined classification throughout the Review: \textbf{E}, experimentally realised with convincing structural evidence; \textbf{E*}, experimentally observed but substrate-stabilised, restricted to finite domains or not yet completely resolved; \textbf{T+}, theoretically predicted and supported by several complementary stability assessments; \textbf{T}, theoretically predicted with limited validation; and \textbf{U}, uncertain, disputed or insufficiently characterised. The classification is not a ranking of scientific importance, and individual assignments may change as new evidence becomes available. Its purpose is to prevent calculated possibility, experimental indication and structurally confirmed material from being described with the same degree of certainty.

Operationally, the classification is applied conservatively. An \textbf{E} assignment is reserved for structures supported by atomically resolved imaging, diffraction or spectroscopy consistent with a well-defined extended lattice, ideally together with simulated observables; even then, the label does not imply scalability, air stability, transferability or device readiness. \textbf{E*} covers on-surface structures, finite nanoribbons or local domains, partial spectroscopic fingerprints and substrate-supported networks for which the existence of the motif is experimentally credible but a free-standing or bulk-accessible material has not yet been established. \textbf{T+} requires more than a relaxed geometry: relative-energy comparisons, phonon stability, finite-temperature dynamics and consideration of defects or competing phases are expected, while synthetic accessibility and experimental persistence remain open questions. \textbf{T} is used for structures supported mainly by a relaxed model, a band structure, a property calculation or other limited validation, which should therefore not be described as experimentally available or generally stable. Finally, \textbf{U} denotes cases with conflicting assignments, indirect evidence, ambiguous images or incomplete structural information, for which explicit verification is required before the structure is used as a benchmark.

This evidence language also reflects a pedagogical choice. The readership of \emph{Chemical Society Reviews} spans synthetic chemists, spectroscopists, condensed-matter physicists, modellers and materials engineers. For such an audience, it is more helpful to state the evidentiary status of a structure explicitly than to assume that every reader knows which carbon lattices are isolated materials, which are on-surface products and which remain computational models. The same principle guides the display items. Wherever possible, figures and tables compare families through shared descriptors rather than through isolated structural drawings; most figures are original schematics that translate specialised results into a common language, and images reproduced from the literature are used sparingly.

\begin{figure*}[!tp]
    \centering
    \includegraphics[width=1\linewidth]{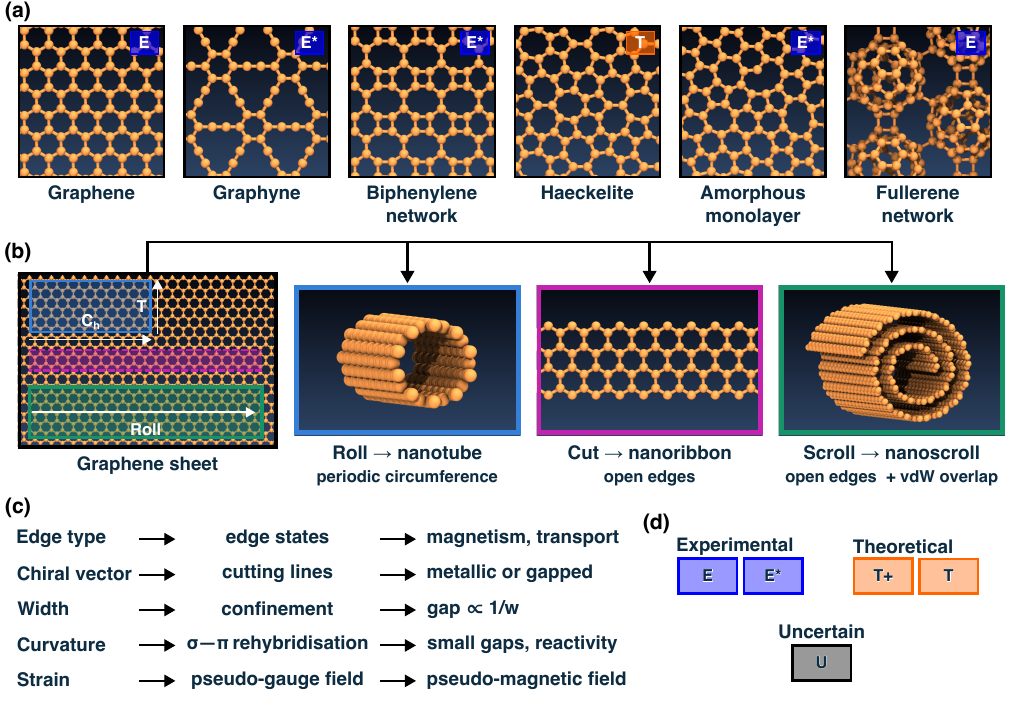}
    \caption{The topology--curvature design space. (a) Representative planar carbon networks, drawn at the same scale: graphene (hexagons only), graphyne (hexagons joined by acetylenic links), the biphenylene network (4--6--8 rings), Haeckelite (5--6--7 rings), monolayer amorphous carbon and the monolayer fullerene network (covalently linked \ce{C60} cages). Badges give the evidence class of each parent sheet. (b) Three routes from a sheet to a one-dimensional system: closing the circumference of the $\mathbf{C}_\mathrm{h} \times \mathbf{T}$ rectangle gives a nanotube, cutting leaves a nanoribbon with open edges, and rolling a wider strip with overlap gives a nanoscroll with open edges and van der Waals contact. (c) Representative descriptor--mechanism--response chains, developed in Sections~\ref{sec:physical-foundations} and \ref{sec:properties-applications}. (d) Evidence classes used throughout the Review: experimental (E, E*), theoretical (T+, T) and structurally uncertain (U) systems (Section~\ref{sec:scope}).}
    \label{fig:topology-curvature-design-space}
\end{figure*}

The analysis that follows is organised around four questions. First, which structural descriptors survive when one moves between different planar carbon networks? Second, how do boundary conditions and curvature transform the electronic states of graphene-like systems and their non-hexagonal analogues? Third, which properties and applications are inherited, modified or created when planar networks are cut, rolled or scrolled into one-dimensional structures? Fourth, what combination of computation, synthesis and characterisation is required to convert a plausible model into a validated material? Fig.~\ref{fig:topology-curvature-design-space} summarises this logic and serves as a visual map of the Review. Its panel (a) introduces the parent sheets, from dense graphene to cage-based and disordered monolayers; panel (b) distinguishes the three dimensional-reduction operations---rolling, cutting and scrolling---that are developed physically in Section~\ref{sec:physical-foundations}; panel (c) anticipates the descriptor--mechanism--response chains discussed in Sections~\ref{sec:physical-foundations} and \ref{sec:properties-applications}; and panel (d) defines the evidence classes used throughout. Section~\ref{sec:lattice-families} then surveys the principal lattice families and their one-dimensional descendants, Section~\ref{sec:properties-applications} examines the resulting properties and applications, Section~\ref{sec:prediction-synthesis-validation} addresses prediction, synthesis and validation, and Section~\ref{sec:perspectives-outlook} outlines the perspectives for predictive topology--curvature design.

\section{Physical foundations: topology, curvature, confinement and bonding}
\label{sec:physical-foundations}

\begin{figure*}[!tp]
    \centering
    \includegraphics[width=1\linewidth]{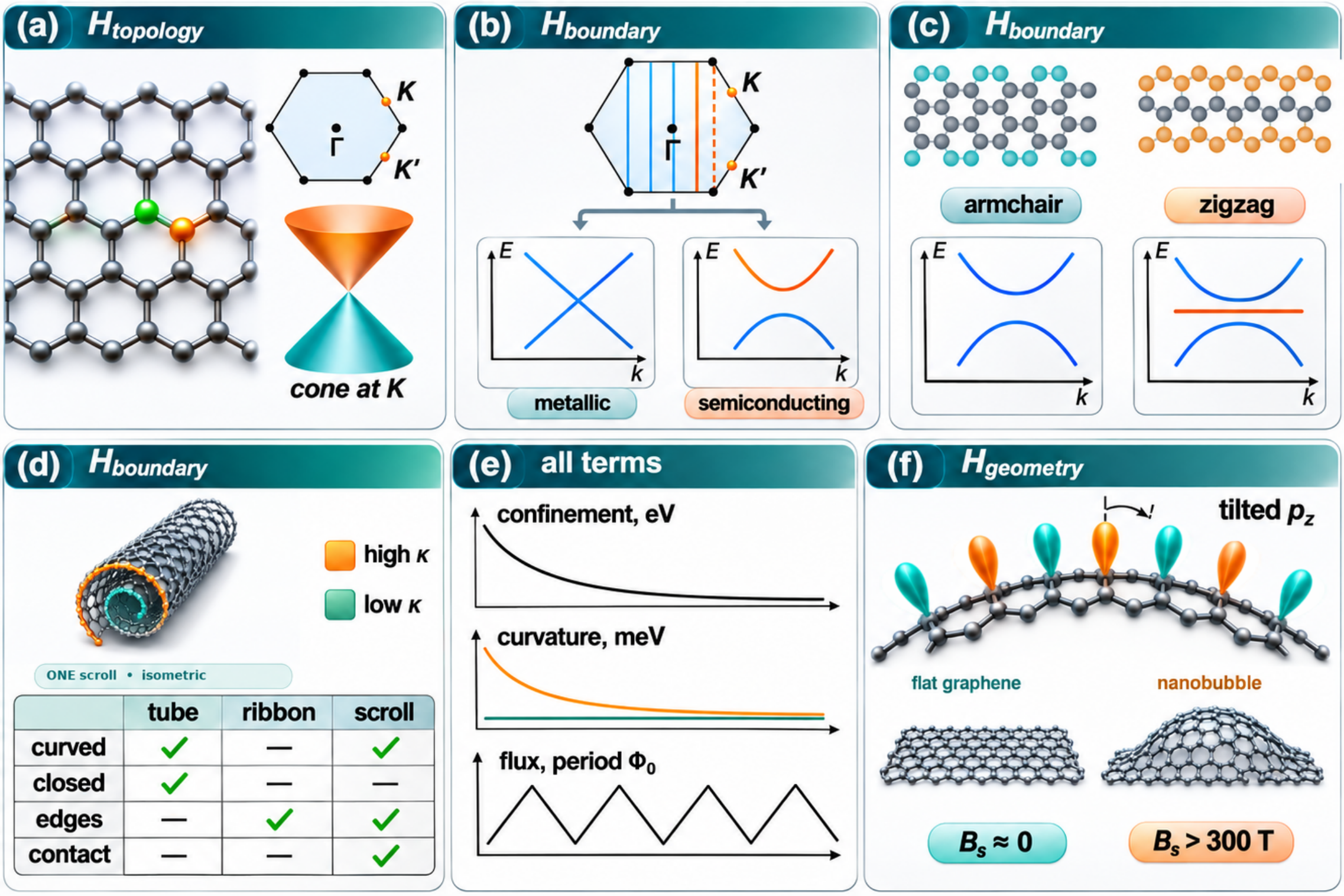}
    \caption{Physics of dimensional reduction, organised by the terms of the Hamiltonian hierarchy of Eq.~\ref{eq:hamiltonian_hierarchy}. (a) $H_{\mathrm{topology}}$: the honeycomb lattice with its two sublattices (green and orange), the hexagonal Brillouin zone with the inequivalent $K$ and $K'$ points, and the Dirac cone at $K$. (b) $H_{\mathrm{boundary}}$ for nanotubes: circumferential quantisation (Eq.~\ref{eq:circ_quantisation}) restricts the allowed states to cutting lines; the tube is metallic when a line passes through $K$ (Eq.~\ref{eq:metallicity_condition}) and semiconducting otherwise. (c) $H_{\mathrm{boundary}}$ for nanoribbons: armchair ribbons develop confinement gaps, whereas zigzag ribbons host a nearly flat, edge-localised band (orange) close to the Fermi level. (d) $H_{\mathrm{boundary}}$ for nanoscrolls: an open spiral with regions of high and low local curvature (here denoted $\kappa$), and a comparison of tubes, ribbons and scrolls in terms of curvature, circumferential closure, open edges and interlayer contact. (e) Schematic energy scales: the confinement gap of semiconducting tubes (eV range, $\propto 1/d$; Eq.~\ref{eq:cnt_zonefold_gap}); the curvature gap (meV range, $\propto 1/d^2$; Eq.~\ref{eq:curvature_gap}) of nominally metallic non-armchair tubes (orange), which vanishes for armchair tubes (green); and the Aharonov--Bohm modulation of the gap by an axial flux, with period $\Phi_0$ (Eq.~\ref{eq:ab_boundary}). (f) $H_{\mathrm{geometry}}$: tilting of the $p_z$ orbitals on a curved surface, which drives $\sigma$--$\pi$ rehybridisation and pyramidalisation. Uniform cylindrical rolling produces a negligible pseudomagnetic field, $B_{\mathrm{s}}\approx 0$, whereas non-uniform deformations can generate large fields; values exceeding 300~T were inferred for graphene nanobubbles.\cite{Levy2010Pseudomagnetic} All panels are schematic.}
    \label{fig:physics-dimensional-reduction}
\end{figure*}

The central physical question of this Review is not simply which carbon lattice is the most stable, most conductive or most reactive. It is why a given arrangement of carbon atoms produces a given behaviour, and why that behaviour changes when the same local bonding pattern is rolled, cut, bent, scrolled or decorated by non-hexagonal rings. A useful answer requires three ideas to be kept separate from the outset. The first is \emph{real-space structural topology}: the way atoms, bonds, rings, pores and defects are connected. The second is \emph{geometry}: bond lengths, bond angles, strain, curvature and the local orientation of the $\pi$ orbitals. The third is \emph{reciprocal-space topology}: Berry phases, Berry curvature and symmetry-protected electronic states in the band structure. These concepts can interact, but they are not the same object, and conflating them is one reason why the literature on emerging carbon lattices can appear fragmented.

This section develops the physical framework used in the rest of the Review, and Fig.~\ref{fig:physics-dimensional-reduction} summarises its main elements. Graphene serves as the reference Hamiltonian, not as the final subject. Nanotubes, nanoribbons and nanoscrolls are then treated as distinct one-dimensional limits of a parent sheet. Their differences can be expressed compactly: a nanotube imposes a closed periodic boundary condition around the circumference; a nanoribbon imposes finite-width boundary conditions at physical edges; a nanoscroll introduces curvature and interlayer overlap without closing the circumference. These boundary conditions select different allowed electronic modes, whereas curvature changes the local bonding and therefore the Hamiltonian itself. The key lesson is that dimensional reduction is not purely geometrical: it changes the quantum problem.

\subsection{Graphene as the reference Hamiltonian}

The conventional starting point is the $\pi$-electron model of a flat honeycomb lattice. In the nearest-neighbour approximation, one keeps one $p_z$ orbital per carbon atom and writes
\begin{equation}
H=-t\sum_{\langle i,j\rangle} c_i^{\dagger}c_j+\mathrm{h.c.},
\label{eq:tb_graphene}
\end{equation}
where $t$ is the nearest-neighbour hopping integral, $c_i^{\dagger}$ and $c_j$ create and annihilate an electron on neighbouring sites, and the sum runs over nearest-neighbour carbon pairs. In reciprocal space, the two atoms in the primitive cell lead to a two-component Hamiltonian,
\begin{equation}
H(\mathbf{k})=-t
\begin{pmatrix}
0 & f(\mathbf{k})\\
f^{*}(\mathbf{k}) & 0
\end{pmatrix},
\qquad
E_{\pm}(\mathbf{k})=\pm t|f(\mathbf{k})|,
\label{eq:graphene_band}
\end{equation}
with
\begin{equation}
f(\mathbf{k})=\sum_{j=1}^{3}\exp\!\left(i\mathbf{k}\cdot\boldsymbol{\delta}_j\right),
\label{eq:graphene_structure_factor}
\end{equation}
where the three vectors $\boldsymbol{\delta}_j$ connect an atom of one sublattice to its three nearest neighbours on the other. The band touching follows from $f(\mathbf{K})=f(\mathbf{K}')=0$. Expanding around either valley, $\mathbf{k}=\mathbf{K}_{\tau}+\mathbf{q}$ with $\tau=\pm1$, gives $|f|\simeq 3a_{\rm CC}|\mathbf{q}|/2$ to leading order, where $a_{\rm CC}$ is the C--C bond length. This picture originates in Wallace's tight-binding treatment of graphite; later work established quantitative tight-binding parametrisations for graphene and clarified the range over which the nearest-neighbour model remains useful.\cite{Wallace1947Band,Reich2002TightBinding,CastroNeto2009Graphene}

The corresponding low-energy Hamiltonian is
\begin{equation}
H_{\mathrm{D}}=\hbar v_{\mathrm{F}}\left(\tau \sigma_x q_x+\sigma_y q_y\right),
\qquad
E_{\pm}(\mathbf{q})=\pm \hbar v_{\mathrm{F}}|\mathbf{q}|,
\label{eq:dirac_graphene}
\end{equation}
with
\begin{equation}
v_{\mathrm{F}}=\frac{3ta_{\rm CC}}{2\hbar}.
\label{eq:fermi_velocity}
\end{equation}
Here $\sigma_x$ and $\sigma_y$ act on the two graphene sublattices, and the sublattice degree of freedom plays the role of a pseudospin (Fig.~\ref{fig:physics-dimensional-reduction}a). The linear dispersion immediately gives the low-energy density of states per unit area,
\begin{equation}
D(E)=\frac{g_s g_v |E|}{2\pi(\hbar v_{\mathrm{F}})^2},
\label{eq:graphene_dos}
\end{equation}
where $g_s=g_v=2$ are the spin and valley degeneracies. Thus $D(E)$ vanishes linearly at charge neutrality even though the valence and conduction bands touch. This is the sense in which ideal monolayer graphene is a zero-gap semimetal rather than an ordinary metal with a finite Fermi-surface density of states.\cite{CastroNeto2009Graphene}

The Dirac form also makes gap opening transparent. A perturbation that breaks the equivalence of the two sublattices enters at lowest order as a mass term $\Delta\sigma_z$,
\begin{equation}
H_{\Delta}=H_{\mathrm{D}}+\Delta\sigma_z,
\qquad
E_{\pm}(\mathbf{q})=\pm\sqrt{(\hbar v_{\mathrm{F}}q)^2+\Delta^2},
\label{eq:massive_dirac}
\end{equation}
so that the gap is $E_g=2|\Delta|$. This simple result is used throughout the Review. A gap can appear because a boundary condition prevents an allowed mode from reaching the Dirac point, because curvature shifts the effective Dirac point or the hopping amplitudes, because sublattice symmetry is broken, or because interactions generate an ordered state. These mechanisms can produce similar-looking spectra despite having very different physical origins.\cite{CastroNeto2009Graphene,Charlier2007CNTReview}

The same equations show why many carbon lattices cannot be understood by visual analogy alone. If the bond network remains bipartite and approximately honeycomb-like, a Dirac description may survive after suitable redefinition of the unit cell and hopping amplitudes. If odd-membered rings, fused non-hexagonal motifs, or acetylenic linkages alter the bond graph, then the phase sum $f(\mathbf{k})$ and the symmetry constraints behind Eq.~\ref{eq:dirac_graphene} change. Dirac-like cones can occur outside the ordinary hexagonal graphene lattice, as shown by first-principles calculations for graphyne-family materials and for lattices without graphene's full hexagonal symmetry.\cite{Malko2012Graphynes} This does not mean that every porous or non-hexagonal carbon network is a Dirac material. The relevant question is whether its connectivity, symmetry and orbital basis support a low-energy crossing and which perturbations are allowed to gap or move it.

This reference Hamiltonian is deliberately simple, which makes the action of later perturbations transparent. Changing real-space topology changes $f(\mathbf{k})$ by altering the network's connectivity. Changing geometry modifies the hopping integrals and orbital overlaps. Changing dimensionality restricts the allowed values of $\mathbf{k}$. Adding spin--orbit coupling, substrate potentials, disorder, edge passivation or magnetism adds further terms. The power of the model is not that it is complete, but that it separates these mechanisms before they become entangled in a real material.

\subsection{Real-space topology, geometry and reciprocal-space topology}

In this Review, \emph{structural topology} refers to connectivity in real space. It includes each atom's coordination, the distribution of ring sizes, ring adjacency, pore connectivity, sublattice balance, line defects, grain boundaries, and how finite domains connect to edges or caps. For example, a Stone--Wales rearrangement changes the ring topology of a hexagonal network by replacing four adjacent hexagons with two pentagon--heptagon pairs. A porous all-carbon lattice changes both ring statistics and medium-range connectivity. Such changes may preserve local threefold coordination, but not the graph of bonds.\cite{Cortijo2007CurvedGraphene}

For an ideal three-coordinated hexagonal network, replacing a six-membered ring by an $n$-membered polygon can be represented in continuum language as a wedge disclination with angular charge
\begin{equation}
\Omega_n=\frac{\pi}{3}(6-n).
\label{eq:disclination_angle}
\end{equation}
A pentagon therefore carries positive disclination charge $+\pi/3$, whereas a heptagon carries $-\pi/3$. The atomistic surface does not concentrate all curvature at a mathematical point, and bond relaxation redistributes the strain, but Eq.~\ref{eq:disclination_angle} explains why pentagons naturally promote positive curvature and heptagons negative or saddle-like curvature in $sp^2$ carbon. This connection underlies the continuum treatment of curved graphitic networks, negatively curved carbon and defect-induced geometry.\cite{Lenosky1992NegativeCurvature,Vanderbilt1992NegativeCurvature,Cortijo2007CurvedGraphene,Sabalot2020CurvaturePyramidalization}

Geometry, by contrast, concerns how the bond graph is embedded in space. A flat graphene sheet, a cylindrical nanotube and a bent sheet may share local threefold connectivity, but their $p_z$ orbitals are not oriented in the same way. At the continuum level, the bending energy of a thin sheet can be written in terms of the mean curvature $H$ and Gaussian curvature $K$ as
\begin{equation}
E_{\mathrm{bend}}=\int dA\left[\frac{\kappa}{2}(2H)^2+\bar{\kappa}K\right],
\label{eq:bending_energy}
\end{equation}
where $\kappa$ and $\bar{\kappa}$ are the mean and Gaussian bending rigidities. For an ideal cylinder, $H=1/(2R)$ and $K=0$, giving
\begin{equation}
\frac{E_{\mathrm{bend}}}{A}=\frac{\kappa}{2R^2}.
\label{eq:cylinder_bending_energy}
\end{equation}
This is the elastic origin of the familiar inverse-square curvature-energy scaling of sufficiently large nanotubes. At small radii, atomistic bond-angle changes and $\sigma$--$\pi$ rehybridisation generate corrections that a purely continuum model cannot capture.\cite{Gulseren2002Curvature,Lenosky1992NegativeCurvature}

Curvature induces pyramidalisation, changes bond angles, modifies $\pi$-orbital alignment and can redistribute strain over specific bonds or rings. A curved geometry can therefore change the electronic and chemical behaviour even when the underlying connectivity remains unchanged. Conversely, non-hexagonal topology can generate local curvature or strain even in a globally planar or substrate-supported sheet. Theoretical work on curved graphene and topological defects has treated such defects through effective Dirac descriptions coupled to curvature and defect-induced gauge fields, with predicted local-density-of-states modulations around pentagon--heptagon and Stone--Wales motifs.\cite{Cortijo2007CurvedGraphene}

A useful way to organise the problem is to regard the electronic Hamiltonian as a hierarchy of contributions,
\begin{equation}
H = H_{\mathrm{topology}} + H_{\mathrm{geometry}} + H_{\mathrm{boundary}} + H_{\mathrm{environment}} + H_{\mathrm{interaction}},
\label{eq:hamiltonian_hierarchy}
\end{equation}
where $H_{\mathrm{topology}}$ encodes the bond graph and orbital basis, $H_{\mathrm{geometry}}$ contains changes in hopping and hybridisation caused by strain or curvature, $H_{\mathrm{boundary}}$ imposes finite-width or circumferential quantisation, $H_{\mathrm{environment}}$ includes substrates, fields and dielectric screening, and $H_{\mathrm{interaction}}$ includes electron--electron, electron--phonon and many-body effects. Equation~\ref{eq:hamiltonian_hierarchy} is not a new formal model but a bookkeeping device, and the panels of Fig.~\ref{fig:physics-dimensional-reduction} are organised according to its terms. It guards against a common interpretative error: assigning an observed band gap, localised state or reactivity trend to ``topology'' when curvature, edges, substrate hybridisation or chemical termination may have generated it.

Reciprocal-space topology is a third, independent concept. For a Bloch state $|u_{n\mathbf{k}}\rangle$, the Berry connection and Berry curvature are
\begin{equation}
\boldsymbol{\mathcal{A}}_{n}(\mathbf{k})=i\langle u_{n\mathbf{k}}|\nabla_{\mathbf{k}}u_{n\mathbf{k}}\rangle,
\qquad
\boldsymbol{\Omega}_{n}(\mathbf{k})=\nabla_{\mathbf{k}}\times\boldsymbol{\mathcal{A}}_{n}(\mathbf{k}),
\label{eq:berry_connection}
\end{equation}
and the Berry phase accumulated along a closed path $C$ is
\begin{equation}
\gamma_n(C)=\oint_C \boldsymbol{\mathcal{A}}_n(\mathbf{k})\cdot d\mathbf{k}.
\label{eq:berry_phase}
\end{equation}
For an ideal graphene Dirac cone, a loop encircling one valley carries a Berry phase of $\pi$ modulo $2\pi$, a fact reflected experimentally in the anomalous quantum Hall sequence and magneto-oscillations. The modern geometric formulation of band theory makes clear that Berry phase and Berry curvature are properties of Bloch wavefunctions, not of ring statistics in real space.\cite{vanderbilt-book,Zhang2005BerryPhase,Cayssol2020BandTopology,Ando2009GrapheneCNT}

In one dimension, the analogous geometric quantity is the Zak phase,
\begin{equation}
\gamma_{\mathrm{Zak}}=\int_{\mathrm{BZ}} \mathcal{A}(k)\,dk \pmod{2\pi}.
\label{eq:zak_phase}
\end{equation}
A minimal model that illustrates how a one-dimensional topology can change is the Su--Schrieffer--Heeger-type dimerised chain,
\begin{equation}
H_{\mathrm{SSH}}=\sum_j\left(t_1 a_j^{\dagger}b_j+t_2 a_{j+1}^{\dagger}b_j+\mathrm{h.c.}\right).
\label{eq:ssh_hamiltonian}
\end{equation}
The band gap closes when the two effective couplings become equal, and exchanging the hierarchy of $t_1$ and $t_2$ changes the winding of the Bloch Hamiltonian when the protecting symmetries are present. Atomically precise graphene nanoribbons and heterojunctions provide a carbon realisation of this logic: width, edge shape and terminating unit cell can place ribbons in distinct one-dimensional topological classes and create boundary or junction states.\cite{Cao2017TopologicalPhases,Rizzo2018TopologicalBand,Groening2018TopologicalQuantum}

The distinction matters in practice. A lattice containing pentagons, heptagons or octagons is not automatically a topological electronic material. Likewise, a material may host Berry-phase effects even if its real-space lattice is chemically ordinary. Throughout the Review, we therefore use ``topology'' with an explicit qualifier whenever possible: structural topology for the real-space network, geometrical curvature for the embedding, and band topology for Berry-phase or invariant-based electronic phenomena. This precision is especially important when comparing non-benzenoid planar lattices with carbon nanotubes: both can be called topological in different senses, but the physical content is not interchangeable.

\subsection{From sheets to one-dimensional systems: boundary conditions and quantisation}
\label{section:sheets-to-1d}

Rolling a graphene sheet into a nanotube changes the allowed quantum states before considering any curvature correction. The usual construction defines the chiral vector
\begin{equation}
\mathbf{C}_{h}=n\mathbf{a}_{1}+m\mathbf{a}_{2},
\label{eq:chiral_vector}
\end{equation}
where $\mathbf{a}_{1}$ and $\mathbf{a}_{2}$ are graphene lattice vectors and $(n,m)$ are the chiral indices. If $a=\sqrt{3}a_{\rm CC}$ is the graphene lattice constant, the ideal diameter and chiral angle are
\begin{equation}
d=\frac{|\mathbf{C}_h|}{\pi}=\frac{a}{\pi}\sqrt{n^2+nm+m^2},
\qquad
\tan\theta=\frac{\sqrt{3}m}{2n+m}.
\label{eq:cnt_geometry}
\end{equation}
These relations show that diameter and rolling direction are not independent variables.\cite{Saito1992GrapheneTubules,Hamada1992New,Barros2006Symmetry}

The wavefunction must be single-valued after one circuit around the circumference, giving
\begin{equation}
\mathbf{k}\cdot\mathbf{C}_{h}=2\pi \nu,
\qquad \nu\in\mathbb{Z}.
\label{eq:circ_quantisation}
\end{equation}
The separation between neighbouring allowed transverse wavevectors is therefore
\begin{equation}
\Delta k_{\perp}=\frac{2\pi}{|\mathbf{C}_h|}=\frac{2}{d}.
\label{eq:cnt_line_spacing}
\end{equation}
In the simplest zone-folding picture, the one-dimensional subbands cut the graphene dispersion at the values allowed by Eq.~\ref{eq:circ_quantisation}. If one cutting line passes through a Dirac point, the tube is metallic in the ideal model; otherwise it is semiconducting (Fig.~\ref{fig:physics-dimensional-reduction}b). The resulting condition for nominal metallicity is
\begin{equation}
n-m=3\ell,
\qquad \ell\in\mathbb{Z}.
\label{eq:metallicity_condition}
\end{equation}
whereas the nearest cutting line in the semiconducting families misses a valley by approximately $2/(3d)$. Substitution into the Dirac dispersion yields the familiar leading-order zone-folding gap
\begin{equation}
E_g^{\mathrm{ZF}}\simeq \frac{4\hbar v_{\mathrm{F}}}{3d}
=\frac{2ta_{\rm CC}}{d}.
\label{eq:cnt_zonefold_gap}
\end{equation}
The inverse-diameter trend therefore reflects quantum confinement in momentum space rather than an intrinsic semiconductor gap in graphene (Fig.~\ref{fig:physics-dimensional-reduction}e, top). Early tight-binding studies established the sensitivity of the spectrum to diameter and helicity, while later work clarified the limitations of the zone-folding approximation.\cite{Saito1992GrapheneTubules,Hamada1992New,Kane1997SizeEffectsCNT,Charlier2007CNTReview}

Magnetic flux provides a clean way to see that circumferential quantisation is a phase condition, not merely a geometrical drawing. For a flux $\Phi$ threading the tube, the boundary condition becomes
\begin{equation}
\mathbf{k}\cdot\mathbf{C}_h=2\pi\left(\nu+\frac{\Phi}{\Phi_0}\right),
\qquad \Phi_0=\frac{h}{e},
\label{eq:ab_boundary}
\end{equation}
so that an axial field shifts every cutting line continuously in reciprocal space. Ajiki and Ando showed that this Aharonov--Bohm phase can close or open a nanotube gap, periodically in $\Phi_0$, without any change in the real-space lattice (Fig.~\ref{fig:physics-dimensional-reduction}e, bottom).\cite{Ajiki1993ElectronicStates,Ando2009GrapheneCNT}

The same quantisation logic explains why a flat graphene sheet can become semiconducting when it is cut into an armchair graphene nanoribbon, even without rolling. In a continuum Dirac description, a confined subband can be written schematically as
\begin{equation}
E_n(k_{\parallel})=\pm\hbar v_{\mathrm{F}}\sqrt{k_{\parallel}^2+q_n^2},
\label{eq:gnr_subband}
\end{equation}
where $q_n$ is the transverse momentum measured from the nearest valley and is fixed by the edge boundary conditions. The fundamental gap is therefore
\begin{equation}
E_g=2\hbar v_{\mathrm{F}}\min_n |q_n|.
\label{eq:nanoribbon_gap}
\end{equation}
For armchair edges, the boundary condition mixes $K$ and $K'$ valleys, producing width-family-dependent gaps; first-principles calculations further show that edge relaxation and interactions modify the simple continuum classification and open finite gaps in ribbons that would be metallic in the most idealised nearest-neighbour picture.\cite{Brey2006Nanoribbons,Son2006NanoribbonGaps}

Zigzag ribbons illustrate a different mechanism. In tight-binding models, zigzag edges support nearly flat bands near the Fermi level whose states are exponentially localised at the physical boundary, whereas armchair edges do not host an equivalent zero-energy edge manifold (Fig.~\ref{fig:physics-dimensional-reduction}c). These edge states are strongly affected by electron--electron interactions and can become spin polarised in mean-field descriptions. Nakada, Fujita and co-workers established the dependence of the edge-state contribution on width and edge shape, and later atomically precise synthesis and spectroscopy provided direct routes to test these edge-state concepts.\cite{Nakada1996EdgeState,Ruffieux2016ZGNR}

Dimensional reduction also changes the density of states. For a Dirac-like one-dimensional subband with threshold $E_n$, the singular part has the form
\begin{equation}
D_{1\mathrm{D}}(E)\propto
\sum_n\frac{|E|\,\Theta(|E|-E_n)}{\sqrt{E^2-E_n^2}},
\label{eq:1d_dos}
\end{equation}
which produces van Hove singularities at the subband edges. This is the fundamental reason why optical and tunnelling spectra of nanotubes and nanoribbons contain sharp one-dimensional features absent from the linear low-energy density of states of an infinite graphene sheet.\cite{Charlier2007CNTReview,Ando2009GrapheneCNT}

The boundary-condition viewpoint therefore explains precisely why graphene-derived systems change from gapless to semiconducting when rolled or cut. In a semiconducting nanotube, circumferential quantisation prevents any allowed $k_{\perp}$ from crossing a Dirac point. In an armchair nanoribbon, finite-width confinement and valley-mixing boundary conditions quantise the transverse momentum. In a small-radius tube, curvature additionally changes the hopping matrix elements and shifts the low-energy crossing itself. Mode quantisation, edge boundary conditions and curvature-induced rehybridisation are entangled in experiments, but they are physically distinct mechanisms.

\subsection{Curvature-induced rehybridisation, strain fields and band-gap modification}

A nanotube is not simply graphene with one coordinate made periodic. Curvature changes the local orientation of the $p_z$ orbitals and therefore the overlap integrals: in a flat sheet neighbouring $p_z$ orbitals are approximately parallel, whereas in a tube they are tilted relative to one another (Fig.~\ref{fig:physics-dimensional-reduction}f). This tilting generates $\sigma$--$\pi$ rehybridisation, changes bond lengths and modifies hopping integrals. For small-radius tubes, first-principles calculations showed that $\sigma^*$--$\pi^*$ hybridisation can be as important as zone folding in determining metallicity and can reduce or even close gaps predicted from a flat graphene band structure.\cite{Blase1994Hybridization,Charlier2007CNTReview}

For nominally metallic tubes, curvature breaks the equivalence of the three graphene bond directions and shifts the effective Dirac point relative to the circumferential quantisation line. To leading order, this gives a gap with the characteristic symmetry and diameter dependence
\begin{equation}
E_g^{\mathrm{curv}}\simeq C\,t\left(\frac{a_{\rm CC}}{d}\right)^2 |\cos 3\theta|,
\label{eq:curvature_gap}
\end{equation}
where $C$ is a model-dependent coefficient of order unity whose precise value depends on how curvature, relaxation and hopping anisotropy are parameterised. The important physics is the $d^{-2}$ scaling and the $\cos3\theta$ symmetry: armchair tubes are protected against this leading curvature gap, whereas nominally metallic non-armchair tubes can acquire gaps in the meV range (Fig.~\ref{fig:physics-dimensional-reduction}e, middle). Analytic tight-binding treatments and low-temperature tunnelling spectroscopy support this curvature-induced symmetry-breaking picture.\cite{Kane1997SizeEffectsCNT,Kleiner2000BandGaps,Ouyang2001MetallicCNTGaps}

Curvature energy itself follows a related but not identical logic. Equation~\ref{eq:cylinder_bending_energy} predicts the mechanical $R^{-2}$ scaling of the bending cost, and first-principles calculations recover this broad trend while showing that the electronic gaps of narrow tubes deviate strongly from simple zone-folding rules.\cite{Gulseren2002Curvature} The mechanical and electronic radius dependences should therefore not be conflated: the former comes from elastic curvature energy, whereas the latter comes from changes in orbital overlap, symmetry and quantisation.

Strain provides a complementary perturbation because bond elongation changes the hopping amplitudes. A widely used local parametrisation is
\begin{equation}
t_i=t_0\exp\!\left[-\beta\left(\frac{l_i}{a_{\rm CC}}-1\right)\right]
\simeq t_0\left(1-\beta\frac{\delta l_i}{a_{\rm CC}}\right),
\label{eq:hopping_strain}
\end{equation}
where $l_i=a_{\rm CC}+\delta l_i$ and $\beta=-\partial\ln t/\partial\ln a$ is the dimensionless hopping-strain coupling. This relation is the microscopic origin of the effective gauge-field description of smoothly strained graphene.\cite{Vozmediano2010GaugeFields}

For in-plane displacement $\mathbf{u}(x,y)$ and out-of-plane height $h(x,y)$, the membrane strain tensor is
\begin{equation}
u_{ij}=\frac{1}{2}\left(\partial_i u_j+\partial_j u_i+\partial_i h\,\partial_j h\right).
\label{eq:strain_tensor}
\end{equation}
In a coordinate convention with a fixed crystalline axis, the strain-induced shift of the Dirac point can be represented by a valley-odd vector potential of the schematic form
\begin{equation}
\mathbf{A}_{\mathrm{s}}=\frac{\beta}{2a_{\rm CC}}
\left(u_{xx}-u_{yy},-2u_{xy}\right),
\label{eq:strain_vector_potential}
\end{equation}
so that
\begin{equation}
H_{\tau}=\hbar v_{\mathrm{F}}\,\boldsymbol{\sigma}\cdot\left(\mathbf{q}+\tau\mathbf{A}_{\mathrm{s}}\right),
\qquad
B_{\mathrm{s}}=\frac{\hbar}{e}\left(\partial_x A_{\mathrm{s},y}-\partial_y A_{\mathrm{s},x}\right).
\label{eq:pseudomagnetic_field}
\end{equation}
The exact prefactors and axis convention vary across the literature, but the symmetry is robust: the effective vector potential has opposite sign in the two valleys, so a strain-induced pseudomagnetic field preserves global time-reversal symmetry even though each valley experiences a magnetic-field-like orbital response.\cite{Vozmediano2010GaugeFields}

The experimental significance of this coupling was demonstrated by scanning tunnelling spectroscopy of graphene nanobubbles on Pt(111), where Levy and co-workers observed Landau-level-like spectra associated with pseudomagnetic fields exceeding 300 T.\cite{Levy2010Pseudomagnetic} This result should not be read as implying that every curved carbon lattice experiences an enormous pseudomagnetic field. A non-zero $B_{\mathrm{s}}$ requires spatial variation of the effective vector potential, not merely a finite mean curvature; uniform cylindrical rolling, for example, gives $B_{\mathrm{s}}\approx 0$ (Fig.~\ref{fig:physics-dimensional-reduction}f). Uniform cylindrical rolling, smooth bending, a local nanobubble, a pore neck and a Stone--Wales defect can therefore have very different low-energy consequences even if they all involve geometrical deformation.

The same caution applies to non-hexagonal and porous lattices. A non-hexagonal ring can create local strain even in an apparently flat structure; rolling a porous lattice can concentrate curvature at narrow ligaments rather than distribute it uniformly around the circumference; and nanoscrolls can combine bending, edge effects and interlayer interactions in a single object. The physics of curvature in emerging carbon lattices is therefore not captured by the radius of an ideal cylinder alone; it requires local descriptors such as bond-length dispersion, pyramidalisation angle, pore-neck curvature, ring strain and the spatial distribution of hopping perturbations.

\subsection{Curvature, pyramidalisation and chemical activation}

Curvature modifies not only electronic bands but also chemical reactivity. In planar $sp^2$ carbon, the $p_z$ orbital is perpendicular to the local plane and the carbon centre is close to trigonal planar. Curvature pyramidalises the carbon centre and increases the mismatch between neighbouring $\pi$ orbitals. Both effects lower the structural penalty for forming more $sp^3$-like bonds during addition reactions. This principle was developed extensively in fullerene and nanotube chemistry, where curvature was connected to pyramidalisation and to the difference between convex and concave reactivity.\cite{Haddon1993Chemistry,Niyogi2002Chemistry,Chen2003ConvexConcave,Sabalot2020CurvaturePyramidalization}

For nanotubes, simulations of strained structures predicted enhanced local chemical reactivity at highly deformed regions, associated with large pyramidalisation angles and radical-like $p$-orbital character.\cite{Srivastava1999KinkyChemistry} Calculations and chemical analysis of addition reactions further support the idea that convex and concave surfaces, caps, sidewalls and defect regions can have different reactivities because their local curvature and pyramidalisation differ.\cite{Chen2003ConvexConcave} The strongest statement supported by this literature is not that curvature always makes carbon reactive, but that curvature and local strain can shift the energetic balance between preserving $sp^2$ conjugation and forming new covalent bonds.

Curvature can also redistribute charge even in the absence of a chemical adsorbate. First-principles calculations of curved $sp^2$ carbon have found an approximately linear relation between local curvature and curvature-induced atomic dipoles. Schematically, one may write
\begin{equation}
p_{\perp}\simeq f_{\mathrm{flex}} H,
\label{eq:flexoelectric_curvature}
\end{equation}
where $p_{\perp}$ is the local dipole component normal to the surface, $H$ is the local mean curvature and $f_{\mathrm{flex}}$ is an effective flexoelectric coefficient. The numerical coefficient depends on the nanostructure and electronic-structure method, but the result is conceptually important: bending can couple geometry directly to charge redistribution before any external functional group is introduced.\cite{Kvashnin2015Flexoelectricity}

The coupling between curvature and chemistry is especially important for the lattices discussed in this Review. In a porous sheet, a narrow pore neck may have high bond-angle strain even when the lattice is globally flat. In a tube derived from that sheet, the same neck may become either more reactive or less accessible depending on whether it lies on the outer convex surface, the inner concave surface or a flattened contact region. In a nanoscroll, the chemistry of the exposed outer surface can differ from that of the interlayer gallery, where confinement, van der Waals contact and partial charge transfer may all contribute. For graphyne- or graphdiyne-derived systems, acetylenic linkages add another layer: curvature can bend the conjugated segment, change local bond alternation and alter the accessibility of triple-bond-rich channels.

These electronic and chemical effects are coupled. Curvature modifies orbital overlap and local density of states; chemical addition changes local hybridisation and therefore the electronic structure. For one-dimensional carbon systems, the most reactive sites are often not those that would be identified from the flat parent lattice alone; they can instead be produced by tube diameter, local bending, non-hexagonal rings, pore-neck strain, edge termination, charge transfer or contact with a substrate. This is why curvature must be treated both as a physical perturbation to the Hamiltonian and as a chemical descriptor of local bonding.

A practical consequence follows for applications. Curvature-induced reactivity can be useful for controlled functionalisation, sensing, catalysis or anchoring active species, but it can also create degradation pathways. A highly curved or strained site that binds an intermediate strongly may improve one catalytic step while poisoning the surface or breaking the lattice during cycling. Later sections therefore treat curvature as a tunable variable with trade-offs rather than as an intrinsic advantage.

\subsection{Nanotubes, nanoribbons and nanoscrolls as distinct one-dimensional limits}

Nanotubes, nanoribbons and nanoscrolls are often grouped together as one-dimensional carbon systems, but they impose different constraints on electrons, phonons, adsorbates and reacting species (Fig.~\ref{fig:physics-dimensional-reduction}d). A nanotube is closed in the circumferential direction, so its electronic spectrum is set first by periodic circumferential quantisation and then corrected by curvature, chirality, strain, magnetic flux and environment. In the ideal model there is no lateral edge; instead, the wall creates inner and outer surfaces of opposite curvature, a diameter-dependent strain and, at sufficiently large diameter or under external loading, the possibility of ovalisation or collapse. A nanoribbon is finite across its width and therefore retains physical edges. Its subbands, valley mixing and possible edge states depend on edge orientation, width and termination, while edge passivation, reconstruction and disorder can dominate its chemistry. A nanoscroll is an open spiral with partial interlayer overlap: it is curved without exact circumferential periodicity, retains exposed edges and contains internal galleries whose spacing, registry and accessibility can respond to adsorption and mechanical loading. Controlled fabrication of carbon nanoscrolls from monolayer graphene has produced tube-like structures with hollow cores and graphitic interwall spacing; transport measurements on such devices indicate weak gate dependence, strong temperature dependence and a high sustainable current density.\cite{Xie2009CarbonNanoscrolls}

This comparison is physically useful because nanoscrolls decouple three effects that are bundled together in an ideal nanotube: curvature, circumferential closure and the absence of edges. Comparing a sheet, ribbon, tube and scroll derived from the same parent topology would therefore provide a stringent test of which properties are inherited from the parent lattice, which arise from quantum confinement, and which are produced by curvature or interlayer coupling. Electronic devices often depend on the gap and contact geometry; chemical and sensing applications depend on accessible reactive sites; molecular transport depends on pore or channel continuity; and mechanical applications depend on bending, twisting, sliding and collapse modes. The relevant descriptor is therefore not dimensionality as such, but the specific boundary condition and curvature field imposed on the parent lattice.

For nanoribbons in particular, the bridge from structural to electronic topology rests on an extensive body of work. Early predictions of zigzag edge states and half-metallicity were followed by lithographic, chemical and unzipping routes to narrow ribbons, and then by on-surface synthesis of atomically precise ribbons, junctions and open-shell nanographenes. Across this literature, edge termination, sublattice imbalance, junction design and open-shell character have been connected directly to band gaps, boundary states, spin centres and magnetic correlations.\cite{Fujita1996ZigzagEdges,Wakabayashi1999EdgeStates,Son2006HalfMetallic,Han2007GNRGap,Li2008GNRRoomTemp,Wang2008GNRFET,Kosynkin2009Unzipping,Jiao2009Unzipping,Yazyev2010EmergenceMagnetism,Wassmann2008EdgeTermination,Narita2015Nanographenes,Grill2007CovalentAssembly,Bieri2009PorousGraphenes,Talirz2017OnSurfaceGNR,Bennett2013ChevronGNR,Wang2009GrapheneNanoflakeMagnetism,Friedrich2020BoronGNRMagnetism,Li2021ChiralGNRTopology,Song2024PolyradicalNanographene,Rizzo2020InducingMetallicity,Rizzo2018TopologicalBand,Ruffieux2012ElectronicStructureGNR,Chen2015GNRWidth}

\subsection{Minimal models as interpretative bridges}

The physical arguments above can be condensed into a set of minimal models, which are useful precisely because their failures are instructive. For graphene, the nearest-neighbour $p_z$ tight-binding Hamiltonian explains the Dirac cones, sublattice pseudospin and vanishing density of states at the neutrality point, but quantitative work may require longer-range hopping, strain, substrate coupling, disorder and many-body corrections.\cite{Wallace1947Band,Reich2002TightBinding,CastroNeto2009Graphene} For nanotubes, the periodic circumferential boundary condition gives the first metallic/semiconducting classification and the $1/d$ confinement gap, while realistic spectra require curvature-dependent hopping, $\sigma$--$\pi$ mixing, strain, flux, cross-sectional deformation and dielectric environment.\cite{Hamada1992New,Kane1997SizeEffectsCNT,Blase1994Hybridization,Charlier2007CNTReview}

Armchair nanoribbons are described at first level by a finite-width Dirac problem with valley-mixing boundary conditions; this captures width-dependent subbands, but edge relaxation, passivation, interactions and screening determine quantitative gaps. Zigzag nanoribbons require explicit edge-localised states and electron--electron interactions to discuss spin polarisation.\cite{Brey2006Nanoribbons,Son2006NanoribbonGaps,Nakada1996EdgeState,Ruffieux2016ZGNR} Topological GNR junctions require a one-dimensional band-topology description in addition to confinement, because junction states depend on the topological class and termination of the connected segments.\cite{Cao2017TopologicalPhases,Rizzo2018TopologicalBand,Groening2018TopologicalQuantum}

Nanoscrolls cannot be reduced to nanotube zone folding: their minimal picture is a bent finite sheet with open spiral geometry, exposed edges and interlayer self-contact. Quantitative treatment must then add registry, friction, solvent or ion intercalation, variable curvature and environmental effects.\cite{Xie2009CarbonNanoscrolls} 
Although van der Waals forces are generally considered weak, the cumulative interlayer interaction between the walls of the rolled sheet can be strong enough to stabilize the nanoscroll mechanically, since, over a sufficiently large contact area, these forces can even drive carbon-carbon bond rupture.~\cite{Annett2016Nature,Fonseca2019Carbon}
Non-Kekul\'e nanographenes provide a different limiting model, in which the real-space $\pi$-network topology prevents complete closed-shell pairing and can produce local magnetic moments; realistic interpretation requires many-body treatment, substrate decoupling and chemical-stability analysis.\cite{Mishra2019TopologicalFrustration} These examples show why no single ``graphene-derived'' model is sufficient: the minimal Hamiltonian must follow the operation applied to the parent lattice.

The same logic applies beyond graphene. In graphynes, the low-energy bands depend on acetylenic linkers and on the symmetry of the carbon net, so Dirac cones can appear in structures that are not simply honeycomb graphene.\cite{Malko2012Graphynes} In heptagon-containing nanographenes, ring topology imposes negative curvature and changes photophysical and host--guest behaviour.\cite{Borrisov2024DeepSaddle} Topology, geometry and electronic structure must therefore be read together; none of them alone is a sufficient descriptor.

\subsection{Stability, strain and transferable descriptors}

The same structural descriptor can be favourable for one property and unfavourable for another. Curvature may open useful gaps, enhance adsorption or create chemically active regions, but it also costs elastic energy and can trigger reconstruction. Porosity may provide ion or molecular access, but it reduces load-bearing cross-section and may concentrate stress at pore necks. Non-hexagonal rings may create electronic states or local reactivity, but they can also introduce strain and kinetic fragility. A useful topology--curvature framework must therefore connect descriptors to mechanisms and to failure modes.

For an ideal cylindrical descendant of a flat sheet, Eq.~\ref{eq:cylinder_bending_energy} predicts an elastic cost proportional to $R^{-2}$. In porous or non-hexagonal lattices, however, the curvature need not be distributed uniformly around the circumference. It may localise at short bonds, narrow pore necks, fused non-hexagonal rings or edge-like motifs; the critical diameter for stable rolling can therefore be topology dependent. First-principles calculations on conventional nanotubes illustrate both sides of the problem: the curvature energy follows the broad continuum $R^{-2}$ trend, whereas the electronic structure of narrow tubes can deviate strongly from flat-sheet zone folding.\cite{Gulseren2002Curvature}

The term ``stability'' also needs to be made precise. In the harmonic approximation, a relaxed structure is dynamically stable only if the mass-weighted dynamical matrix has non-negative eigenvalues,
\begin{equation}
D(\mathbf{q})\,\mathbf{e}_{\mathbf{q}\nu}=\omega_{\mathbf{q}\nu}^2\mathbf{e}_{\mathbf{q}\nu},
\qquad \omega_{\mathbf{q}\nu}^2\ge 0,
\label{eq:dynamical_stability}
\end{equation}
for all wavevectors and branches. A geometry-optimised local minimum can therefore still fail a phonon test if a collective mode lowers the energy. Conversely, the absence of imaginary phonons at 0 K does not prove finite-temperature persistence, because anharmonic fluctuations can access reconstruction pathways. For an activated process with barrier $E_b$, the characteristic lifetime scales schematically as
\begin{equation}
\tau\sim \nu_0^{-1}\exp\!\left(\frac{E_b}{k_{\mathrm{B}}T}\right),
\label{eq:arrhenius_lifetime}
\end{equation}
showing why kinetic stability depends exponentially on a barrier that is not determined by cohesive energy alone. A material can therefore be energetically metastable yet experimentally persistent, or low in energy yet inaccessible because no realistic pathway reaches it.

The distinction among energetic stability, dynamical stability, finite-temperature persistence, kinetic accessibility and experimental realisation is especially important for hypothetical carbon allotropes. A structure may survive a short molecular-dynamics trajectory and still lack a plausible precursor; a substrate may stabilise a network that reconstructs when isolated; and pressure or chemical termination may change which topology is metastable. Later sections therefore treat ``stable'' as an incomplete statement unless the relevant level of stability is specified (Section~\ref{sec:prediction-synthesis-validation}).

Chemical activation should be interpreted with the same caution. Curvature and pyramidalisation can enhance local addition chemistry, but they do not automatically guarantee useful catalytic activity or selective functionalisation. Reactivity depends on the local electronic density of states, the adsorbate, the reaction pathway, the environment and whether the carbon lattice remains intact after reaction. For this reason, the discussions of adsorption, energy storage, catalysis and molecular transport in Section~\ref{sec:properties-applications} do not treat curvature as a universal benefit. Instead, curvature is considered a tunable perturbation that can create active sites, alter charge distribution and change confinement, while also increasing the risk of irreversible reconstruction or degradation.

The descriptors used throughout the Review are intentionally transferable: they can be applied to graphene, graphyne-family sheets, non-hexagonal networks, nanotubes, nanoribbons and nanoscrolls. They are not a substitute for full atomistic modelling; their purpose is to keep the discussion organised around physical causes rather than material names. They can be grouped into two sets, summarised below.

The transferable descriptors used throughout this Review can be stated directly in physical terms. Ring-size distributions encode local and medium-range topology and help rationalise strain distribution, sublattice balance, defect motifs and pore architectures. However, identical ring statistics need not specify a unique disordered or finite structure. Connectivity and sublattice balance determine whether graphene-like Dirac descriptions, localised states or imbalance-driven magnetism are plausible, but reconstructed and strongly non-hexagonal networks may not admit a simple two-sublattice representation. Curvature, often measured through an inverse radius or a local geometrical descriptor, generates pyramidalisation, $\pi$-orbital misalignment, curvature energy and band-structure corrections; in porous lattices and nanoscrolls it is generally non-uniform. Boundary conditions distinguish periodic circumferences, finite edges, and open scroll geometries and therefore select the allowed one-dimensional modes, including whether valleys are mixed, preserved, or phase shifted; for narrow systems, however, edge passivation, disorder, and substrate interactions can dominate this idealised picture.

A second group of descriptors links geometry to fields, transport and chemistry. Spatially varying hopping perturbations act as strain-induced gauge fields in Dirac materials and can generate valley-dependent pseudomagnetic fields and pseudo-Landau-level physics. Large effects, however, require non-uniform strain with the appropriate symmetry and do not follow from curvature alone. Pore fraction and neck width control molecular access, ion diffusion and adsorption while simultaneously weakening the load-bearing network; under curvature or chemical loading, pores may distort, close or reconstruct. Local pyramidalisation and orbital misalignment quantify departures from planar $sp^2$ bonding and help rationalise reactivity, $\sigma$--$\pi$ mixing, spin--orbit effects and functionalisation. They nevertheless remain local descriptors that must be connected to a specific reaction pathway. Finally, the evidence class used in this Review is itself a confidence descriptor rather than a structural one: it is intended to prevent predicted, partially validated and realised lattices from being discussed on an equal footing, and it must be revised as new synthesis and characterisation evidence emerges. With this physical vocabulary in place, Section~\ref{sec:lattice-families} turns to the principal families of planar carbon lattices and asks how each of them transmits its topology to nanotubes, nanoribbons and nanoscrolls.

\section{Families of planar carbon lattices and their one-dimensional descendants}
\label{sec:lattice-families}
The preceding section established the physical operations that convert a two-dimensional carbon lattice into a one-dimensional or quasi-one-dimensional object: imposing a periodic boundary condition around a circumference, terminating the lattice with edges, or bending it into an open scroll. This section uses that framework to organise the principal structural families discussed throughout the Review. Its scope is deliberately selective. A comprehensive list of all predicted carbon nets would obscure the main message, because many structures differ only by local decoration or by choices of unit cell. We therefore emphasise those families for which the topology--curvature relation changes the physics in a transferable way: dense hexagonal networks, acetylenic lattices, non-hexagonal and porous $sp^2$ networks, fullerene-derived monolayers, and amorphous or partially ordered monolayers.

The organising rule is the same for each class. We first identify the parent topology: coordination, ring pattern, bonding type, pore architecture and degree of periodicity. We then ask what kind of one-dimensional descendant is natural for that topology: a nanotube, nanoribbon, nanoscroll, finite molecular ribbon, polymeric chain, or statistically defined curved membrane. Finally, we separate experimental realisation from theoretical prediction. This separation is not merely a matter of caution; it is scientifically necessary. Carbon offers an unusually large combinatorial design space, and many networks are well defined as graphs, stable as local minima in electronic-structure calculations, and even dynamically stable in short simulations. Only a much smaller subset has been made, isolated and structurally assigned as an extended material. Throughout this Review, predicted structures are valuable when they clarify mechanisms, but calculated stability is not treated as evidence of synthesis.

\begin{figure*}[!tp]
    \centering
    \includegraphics[width=1\linewidth]{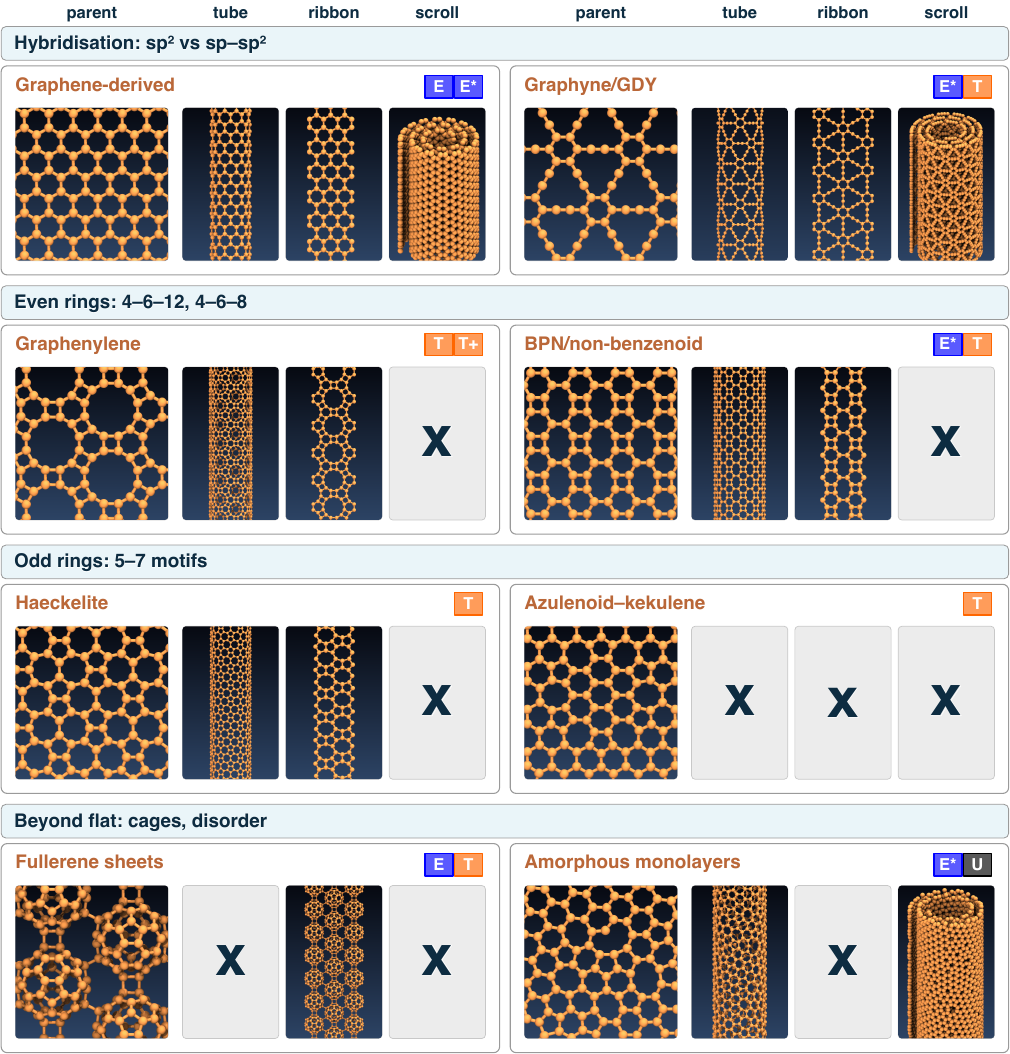}
    \caption{Atlas of planar carbon lattices and their one-dimensional descendants, grouped by structural descriptor rather than by name: hybridisation (sp$^2$ \textit{vs.} sp--sp$^2$), even-membered rings (4--6--12, 4--6--8), odd-membered rings (5--7 motifs) and departures from planarity (cages, disorder). Each tile shows the parent sheet followed by its nanotube, nanoribbon and nanoscroll, drawn as idealised models in a common style. Badges give the evidence class of the parent sheet (left) and of its one-dimensional descendants (right): blue, experimental (E, E*); orange, theoretical (T+, T); grey, structurally uncertain (U); classes as defined in Section~\ref{sec:scope} and Table~\ref{tab:evidence-status}. Crossed cells mark descendants for which no experimental or theoretical report was found.}
    \label{fig:lattice-atlas}
\end{figure*}

A second organising distinction is realted to the structural evidence. Graphene and conventional carbon nanotubes are extended materials whose synthesis, spectroscopy and microscopy have been studied extensively. By contrast, several emerging planar carbon lattices exist as substrate-supported domains, multilayer crystals, finite molecular networks, or materials whose crystallinity and defect density vary from sample to sample. This does not make them less important; indeed, these imperfect realisations often teach useful lessons about synthesis. We therefore avoid placing an ideal primitive-cell drawing, a finite on-surface domain and a scalable free-standing membrane on the same evidential footing. Fig.~\ref{fig:lattice-atlas} and Table~\ref{tab:evidence-status}, use the evidence classes of Section~\ref{sec:scope} as a compact guide rather than as a rigid taxonomy.

\begin{table*}[!tp]
\caption{Representative carbon-lattice families and one-dimensional analogues. The evidence classes follow the author-defined framework of Section~\ref{sec:scope}: E, experimentally realised with strong structural evidence; E*, experimentally observed but substrate-supported, finite-domain, multilayer or otherwise incomplete relative to an ideal monolayer; T+, predicted with multiple stability checks; T, predicted with limited validation; and U, structurally uncertain. The assignments reflect the evidence available at the time of writing and are expected to evolve as new structural data appear.}
\label{tab:evidence-status}
\footnotesize
\begin{tabularx}{\textwidth}{L{2.05cm}Y Y Y L{1.15cm}}
\toprule
Family & Parent topology & One-dimensional analogue & Main unresolved issue & Class \\
\midrule
Graphene-derived & Dense all-hexagonal $sp^2$ network & CNTs, graphene nanoribbons and carbon nanoscrolls & Scalable control of chirality, edge structure, scroll geometry and defect density & E/E* \\
Graphyne/GDY & Mixed $sp/sp^2$ networks with acetylenic links and intrinsic pores & Predicted graphyne nanotubes and ribbons; graphdiyne-derived finite or assembled structures & Layer control, crystallinity, phase assignment and transfer to controlled 1D forms & E*/T \\
Graphenylene & Periodic 4--6--12 or related pore-forming ring motifs & Predicted porous nanotubes and ribbons with pore distortion under curvature & Experimental realisation of extended monolayers and preservation of pores in 1D forms & T/T+ \\
BPN/non-benzenoid & Periodic 4--6--8 and related non-hexagonal $sp^2$ rings & Predicted biphenylene-derived tubes/ribbons; finite on-surface analogues & General synthesis beyond supported domains and defect-tolerant property control & E*/T \\
Haeckelite/negative curvature & 5--6--7, heptagon-rich or octagon-rich networks & Predicted corrugated, helical, toroidal or schwarzite-like descendants & Pathway-aware synthesis and unambiguous structural validation & T \\
Azulenoid--kekulene & Azulene-derived 5--7 motifs and macrocyclic pore units embedded in carbon lattices & Predicted ribbons, flakes or tubes depending on lattice geometry & Experimental realisation of extended 2D and 1D lattices & T \\
Fullerene sheets & Covalently connected molecular C$_{60}$ cages forming a 2D network & Possible chains, ribbons, curved membranes or scrolled/tubular descendants & Controlled conversion from cluster-based monolayers to defined 1D forms & E/T \\
Amorphous monolayers & Statistical threefold networks with broad ring distributions & Curved strips, defective scrolls or statistically defined tube-like forms & Descriptor definitions without translational symmetry & E*/U \\
\bottomrule
\end{tabularx}
\normalsize
\end{table*}

\subsection{Dense hexagonal and near-hexagonal networks}

Graphene is the limiting case of a dense, three-coordinated, all-hexagonal carbon lattice. Its role here is not to be reviewed as a mature field in its own right, but to serve as the reference topology against which departures can be understood. In the honeycomb lattice, all rings are six-membered, the two carbon sublattices are equivalent in the ideal sheet, and the primitive cell contains two atoms. This combination produces the low-energy Dirac description discussed in Section~\ref{sec:physical-foundations}, and makes graphene the natural parent for conventional single-walled carbon nanotubes, armchair and zigzag graphene nanoribbons, and graphene nanoscrolls. The experimental isolation of graphene and the subsequent development of graphene physics therefore provide a benchmark for analysing how dimensional confinement, edge termination and curvature change an initially gapless two-dimensional system.\cite{Novoselov2004Electric,Geim2007Rise,CastroNeto2009Graphene}

The one-dimensional descendants of the hexagonal network are unusually well understood because their construction can be expressed directly in terms of the parent lattice vectors. In the ideal construction, carbon nanotubes are formed by identifying equivalent points of graphene through a chiral vector,\cite{saito1998physical} following the mapping described in Section~\ref{section:sheets-to-1d}. Carbon nanoribbons are finite strips whose electronic states depend on edge orientation, width and passivation. Nanoscrolls are open spiral forms (Fig.~\ref{fig:lattice-atlas}) in which curvature is present but the circumferential wavefunction is not periodically closed.

The scrolling operation can be described geometrically by rolling a rectangular sheet onto a template curve. A convenient template is the Archimedean spiral,
\begin{equation}
r(\theta) = \frac{s}{2\pi}\theta,
\label{eq:archimedean-spiral}
\end{equation}
where $s$ is the interlayer spacing between adjacent turns and $\theta$ is the winding angle in radians. In Cartesian coordinates, the spiral is parametrised as
\begin{equation}
    \theta\mapsto (x,y)=\left(\frac{s}{2\pi}\,\theta\cos\theta,\;\frac{s}{2\pi}\,\theta\sin\theta\right),
\end{equation}
and the arc length of the curve between the angles $\theta_1$ and $\theta_2$ is
\begin{equation}
\label{eq:spiral-length}
    L = \frac{s}{4\pi}\left[\theta\sqrt{1+\theta^2}+\ln{\left(\theta + \sqrt{1+\theta^2}\right)}\right]^{\theta_2}_{\theta_1}.
\end{equation}
An atom located at a distance $L$ from the inner edge of the flat sheet, measured along the rolling direction, is therefore placed on the spiral at the angle $\theta_2$ obtained by solving Eq.~\ref{eq:spiral-length} numerically, with $\theta_1$ fixed by the inner radius of the scroll, $r_{\mathrm{in}}=s\theta_1/2\pi$; the coordinate of the atom along the scroll axis is unchanged.

These constructions make the topological differences explicit. In the ideal infinite case a nanotube has no lateral edge, a narrow nanoribbon is dominated by its edges, and a nanoscroll combines curved regions, exposed edges and interlayer van der Waals coupling. Even within the graphene family, therefore, rolling, cutting and scrolling are distinct physical operations rather than interchangeable ways of producing a one-dimensional material.\cite{Hamada1992New,Ando2009GrapheneCNT,Brey2006Nanoribbons,Son2006NanoribbonGaps,Xie2009CarbonNanoscrolls}

Dense near-hexagonal networks include graphene with isolated defects, reconstructed vacancies, grain boundaries, periodic Stone--Wales motifs, and finite nanographene domains. These systems preserve much of graphene's local $sp^2$ bonding while modifying the real-space topology through non-hexagonal rings, broken sublattice balance or edge termination. They are best regarded as a continuum between defect physics and new-lattice physics. A dilute Stone--Wales defect is best described as a perturbation of graphene; a periodic array of non-hexagonal rings may instead define a distinct allotrope. The boundary between these limits is not universal, but it has practical consequences: the first perspective asks how local defects scatter carriers, seed chemical reactivity or relax strain; the second asks whether a different periodic network has its own collective band structure, phonon spectrum and mechanical response.

This continuum is also important for nanoribbons. A ribbon cut from graphene is often drawn as an ideal strip, but real ribbons have roughness, reconstructed edges, residual functional groups and substrate interactions. Conversely, bottom-up synthesis can produce atomically precise ribbon segments whose edges and widths are chemically programmed. Such systems are not simply small pieces of graphene; they are finite-width carbon lattices with boundary conditions that can open gaps, localise states or create spin-polarised edge channels. For the present Review, graphene-derived ribbons provide the simplest reference for a broader question: when a planar lattice is reduced to one dimension, which properties follow from the parent topology and which are generated by termination?

\subsection{Acetylenic and mixed-$sp/sp^2$ lattices}

A second major route away from graphene is to retain planarity and conjugation while inserting acetylenic linkages into the carbon skeleton. Graphyne was originally proposed as a planar carbon phase containing both $sp^2$ and $sp$ carbon atoms, formally related to graphene by replacing selected C--C bonds with $-$C$\equiv$C$-$ linkages. The importance of this idea is as much conceptual as structural. Acetylenic linkers expand the lattice, lower the areal carbon density, introduce intrinsic pores, and change the balance between local aromatic units and extended conjugation. The same motif is chemically meaningful because different graphyne and graphdiyne families correspond to different distributions and lengths of acetylenic bridges.\cite{Baughman1987Structure}

The term ``graphyne family'' should therefore be used with care: it refers not to a single material but to a broad class of $sp/sp^2$ carbon networks whose properties can vary strongly with linker arrangement. Some graphynes preserve Dirac-like crossings in calculated band structures, but these crossings do not necessarily arise from the same symmetry environment as graphene's Dirac cones. Other members are semiconducting, anisotropic, porous, or mechanically softer than graphene. The transferable descriptor is not the name ``graphyne'', but the coexistence of stiff acetylenic segments, $sp^2$ nodes, and pores with a defined orientation. This is the structural ingredient that controls band dispersion, phonon transport, membrane flexibility and molecular access. To distinguish among members of the family, Ivanovskii, for example, numbered the seven original graphyne models proposed by Baughman, Eckhardt and Kertesz,\cite{Ivanovskii2013GraphynesReview,Baughman1987Structure} and this scheme has since been adopted by several authors to classify graphyne structures according to their connectivity or the number of acetylenic linkages.\cite{Ge2015ChemPhys,Sergio2017DRM,Trepalin2019JMGM,
Guilherme2022CarbonTrends,Guilherme2023MRSAdv,Ghosh2023RSAdv,Guilherme2025MRSAdv}

Graphdiyne is the most experimentally visible member of this family. Large-area graphdiyne films were reported on copper using cross-coupling chemistry from hexaethynylbenzene, with electrical measurements indicating semiconducting behaviour.\cite{Li2010Architecture} Later work emphasised that synthesis, crystallinity, layer number and defect density remain central challenges, even when spectroscopic and microscopic signatures are consistent with an acetylenic carbon network.\cite{Gao2019Graphdiyne} More recently, multilayer $\gamma$-graphyne was synthesised and characterised as a crystalline carbon phase with a small direct band gap, showing that the acetylenic design space is no longer purely hypothetical.\cite{Desyatkin2022GammaGraphyne} At the same time, this example illustrates why the evidence classes are needed: multilayer $\gamma$-graphyne with aperiodic stacking is not identical to an isolated, defect-free monolayer used in many theoretical models.

The one-dimensional descendants of acetylenic lattices are especially instructive because they show where graphene intuition fails. Graphyne-based nanotubes can be constructed by rolling mixed-$sp/sp^2$ parent sheets, but their band gaps need not follow the same diameter and chirality trends as ordinary carbon nanotubes. Early theoretical studies of graphyne-based nanotubes predicted metallic, semiconducting and comparatively chirality-insensitive behaviours depending on which acetylenic network was rolled.\cite{Coluci2003GraphyneNanotubes} The physical reason follows from Section~\ref{sec:physical-foundations}: the parent band structure is not simply the graphene Dirac cone, and the pore and linker topology modifies both the allowed $k$-space cuts and the curvature-induced orbital mixing.

Graphyne and graphdiyne nanoribbons add edge termination to this already complex problem. A ribbon edge may cut through aromatic nodes, acetylenic linkers, or pore boundaries, and these terminations are chemically inequivalent. This means that the edge is not merely a hard-wall boundary condition; it may change the local hybridisation, introduce dangling-bond states, or reconstruct the linker network. Graphyne and graphdiyne nanoscrolls introduce yet another variable, since acetylenic pores on neighbouring turns can align, misalign or partially collapse under van der Waals attraction.\cite{Solis2019ACSAMI} To the best of our knowledge, graphyne-based tubes, ribbons and scrolls remain far less established experimentally than their graphene analogues. They are therefore treated here mainly as theoretical descendants that clarify how mixed hybridisation and porosity modify the effects of dimensional reduction.

\subsection{Non-hexagonal, porous and non-benzenoid $sp^2$ networks}

Non-hexagonal $sp^2$ networks replace graphene's all-hexagon tiling by periodic or quasi-periodic arrangements of squares, pentagons, heptagons, octagons and larger rings. This class includes several physically distinct situations that should not be merged uncritically. Four--six--eight networks such as biphenylene-type lattices introduce even-membered non-benzenoid rings while preserving a fully three-coordinated $sp^2$ framework. Five--seven networks, often discussed in the context of Haeckelite-like structures, introduce odd-membered rings that break bipartite symmetry and redistribute strain. Porous networks with larger rings reduce areal density and may create molecular or ionic pathways. Azulenoid and kekulene-inspired networks belong to this broader non-benzenoid design space because azulene-derived five--seven motifs and macrocyclic pore units alter both connectivity and electronic structure.\cite{Zhang2024AzulenoidKekulene}

The clearest experimentally realised two-dimensional example in this category is the biphenylene network. Its bottom-up growth on a gold surface through an interpolymer dehydrofluorination reaction produced an ultraflat network containing periodically arranged four-, six- and eight-membered rings, and scanning probe characterisation indicated metallic behaviour.\cite{Fan2021Biphenylene} Biphenylene is therefore an important test case for this Review. It is not merely defective graphene, because its non-hexagonal rings are periodic and define the lattice; yet it is not a generic non-hexagonal material either, because its electronic and mechanical response depends on the specific way in which four-, six- and eight-membered rings share bonds.

Graphenylene occupies a neighbouring but conceptually distinct position. It is a predicted porous $sp^2$ carbon network containing four-, six- and twelve-membered rings, with cyclohexatriene-like units, unequal C--C bonds and intrinsic pores of molecular dimensions. It is predicted to be an intrinsic semiconductor, with a band gap of about 0.8~eV and low carrier effective masses.\cite{brunetto2012nonzero,Fabris2018} The theoretical proposal is significant because it challenges the simple expectation that every planar all-$sp^2$ carbon network must behave as a fully delocalised, graphene-like aromatic sheet.\cite{Song2012Graphenylene} A graphenylene-type crystal has also been reported from a bottom-up route based on 1,3,5-trihydroxybenzene;\cite{du2017} because an atomically resolved assignment of an extended monolayer is not yet available, we treat the family here as predominantly theoretical (Table~\ref{tab:evidence-status}). When rolled into nanotubes, graphenylene provides a particularly useful test of topology transfer. Calculations indicate that graphenylene nanotubes inherit 4--6--12 ring motifs and pores, but the dodecagonal pores become distorted in small-diameter tubes and the electronic behaviour differs from the ordinary carbon-nanotube metallicity rule.\cite{Koch2015GraphenyleneNanotubes,Fabris2017} Graphenylene is thus a good example of a family whose physical value lies in the rule it reveals: pore topology and local bond alternation can dominate over simple chirality arguments.

Haeckelite-like networks occupy a different region of the same structural map. They are three-coordinated carbon networks generated by periodic arrangements of pentagons, hexagons and heptagons, and their tubular descendants have been predicted to adopt coiled, screw-like, corrugated and pearl-necklace-like morphologies.\cite{Lambin2003HaeckeliteNanotubes} This is a useful warning against treating rolling as a purely cylindrical operation. In a lattice that already contains positive- and negative-curvature motifs, the tube can redistribute strain by protruding certain rings inward or outward, producing a strongly nonuniform curvature field. The structural topology of the sheet can thus determine whether a tube behaves as a smooth cylinder, a faceted object, a corrugated tube or a helix-like form.

Networks containing only, or predominantly, pentagons are another instructive theoretical limit. Penta-graphene was proposed as a metastable two-dimensional carbon allotrope based on the Cairo pentagonal tiling, with calculations predicting dynamic and mechanical stability, an intrinsic band gap and pentagon-based nanotubes that are semiconducting independent of chirality.\cite{Zhang2015PentaGraphene} The point here is not to endorse any single predicted allotrope as experimentally realised, but to use such examples to show how changing the ring set can decouple electronic behaviour from graphene-derived rules. If the parent lattice has no graphene-like Dirac cone, the one-dimensional descendant cannot be expected to obey graphene's nanotube classification.

Porosity introduces an additional structural dimension. In a dense lattice, curvature primarily changes bond orientation and orbital overlap. In a porous lattice, curvature also changes the shape, accessibility and connectivity of voids. A circular pore in a flat sheet may become elliptical, saddle-shaped, slit-like or partially closed after rolling, depending on tube diameter and rolling direction. This matters for molecular sieving, ion storage and chemical functionalisation, because the active length scale is no longer only the C--C bond but also the pore neck. The distinction between an intrinsic porous allotrope and a defect-etched graphene membrane\cite{Bai2010NatNano} is therefore central: both contain holes, but only the former has pores as part of its periodic bonding topology.

Negatively curved carbon structures provide a wider conceptual context. Embedding heptagons or octagons into graphitic networks can generate negative curvature, in contrast to the positive curvature induced by pentagons in fullerenes. Such motifs underpin theoretical carbon schwarzites, Mackay crystals and toroidal nanotubes, while molecular negatively curved nanographenes provide experimentally accessible fragments of these broader structures.\cite{Pun2018NegativelyCurvedCarbons} These systems are not all planar carbon lattices, and many remain hypothetical as extended allotropes. Nevertheless, they are valuable because they complete the curvature vocabulary: non-hexagonal rings can be used not only to define planar topology, but also to pre-program positive, negative or mixed curvature into the descendants.

\subsection{Fullerene-derived and molecularly assembled monolayers}

Fullerene-derived monolayers differ fundamentally from graphene, graphyne, biphenylene and other flat networks: their building block is not a single carbon atom, a small aromatic node or another planar repeating unit, but a pre-curved molecular cage. The synthesis of a monolayer fullerene network showed that covalently connected C$_{60}$ cages can form a regular two-dimensional carbon topology distinct from conventional atomic sheets. The reported quasi-hexagonal monolayer polymeric C$_{60}$ is crystalline, has a transport band gap of about 1.6 eV, and exhibits anisotropic phonon and conductivity behaviour arising from its asymmetric lattice.\cite{Hou2022Fullerene} This material therefore expands the meaning of a two-dimensional carbon allotrope, because the lattice nodes are themselves finite carbon clusters.

This class of materials reverses the usual logic of ``flat parent first, curved object later''. In graphene-derived systems, curvature is often introduced by rolling, bending or defect incorporation. In polymeric fullerene monolayers, by contrast, local curvature is inherited from the molecular precursor. A hypothetical tubular derivative of such a sheet would combine curvature on two levels: cage-scale curvature and tube-scale curvature. This makes the mapping to nanotubes less straightforward than for graphene or graphyne. A closed tube based on a polymeric fullerene sheet would not simply be a rolled atomic membrane; it would contain a hierarchy of covalently linked molecular cages whose bridge bonds, cage distortions and inter-cage angles control the mechanical and electronic response.

The fullerene case also clarifies why molecular precursors are not merely synthetic conveniences: they can encode topology before the lattice forms. A precursor molecule may contain the ring sequence, curvature, reactive positions and stereochemical constraints that determine the final network. Bottom-up synthesis of planar carbon lattices can therefore be viewed as a problem of information transfer from the precursor, in which the central question is how much of the molecular topology survives coupling, annealing, polymerisation, interlayer cleavage or surface confinement. This viewpoint connects fullerene networks with on-surface nanographene chemistry, graphdiyne cross-coupling and azulenoid-kekulene design. 

Molecularly assembled nanographenes, non-benzenoid molecular carbons and surface-synthesised ribbons belong near this discussion, but with an important boundary condition. Finite molecules and finite ribbons can provide atomically precise models of ring topology, local aromaticity, edge states and defect motifs. They are powerful precursors and spectroscopic references. However, a finite nanographene does not automatically establish an extended two-dimensional allotrope. In this Review, molecular systems are used to explain and validate motifs, whereas the term \emph{lattice} is reserved for extended networks with periodic or statistically defined connectivity.

\subsection{Amorphous, defective and partially ordered monolayers}

Amorphous monolayer carbon occupies the opposite limit from an ideal crystal, and its description requires statistical descriptors rather than a primitive cell. Free-standing monolayer amorphous carbon was synthesised by laser-assisted chemical vapour deposition and characterised as a continuous, stable, threefold-coordinated carbon monolayer with no long-range periodicity and with five-, six-, seven- and eight-membered rings.\cite{Toh2020Synthesis} The reported structure was described as topologically distinct from disordered graphene, and its insulating behaviour demonstrates that disorder in a two-dimensional carbon network can qualitatively change the electronic response.

This family is crucial because it forces a change in language. Terms such as armchair, zigzag, chiral vector and Brillouin-zone path are well defined for periodic graphene and nanotubes, but they do not transfer directly to an amorphous monolayer. Instead, one must use statistical descriptors such as ring distributions, correlation lengths, nanocrystallite content, local density of states, percolating paths and the spatial distribution of strained bonds. The one-dimensional analogue is therefore not a unique ``amorphous nanotube'' obtained by rolling a primitive cell; it may be a curved amorphous strip, a defective scroll, a finite-width membrane, or a tube-like network with a statistically defined circumference (see Fig.~\ref{fig:lattice-atlas}). This makes amorphous monolayers a useful endpoint of the topology--curvature framework, because they show which descriptors survive when translational symmetry is removed.

Recent work on amorphous monolayer carbon also points to a more general principle: disorder is not merely damage. In an atomically thin material, every atom can in principle be imaged, so disorder can be converted from a nuisance into a measurable descriptor. Growth conditions can tune medium-range order, nanocrystallite density and electrical conductivity, while heteroatom incorporation can introduce additional bonding motifs and electronic states. Statistically defined networks can therefore still be described by transferable descriptors, despite the absence of a primitive cell or a well-defined Brillouin zone. These developments suggest that the future of carbon-lattice design will include not only perfectly periodic nets, but also deliberately disordered two-dimensional networks with controlled statistical topology.

Defect-engineered graphene lies between the crystalline and amorphous limits. A low density of isolated defects can often be treated as perturbations of the graphene Hamiltonian or elastic sheet. A high density of reconstructed defects, however, can generate new ring statistics, local curvature, electronic localisation and chemical heterogeneity. The key question is not whether a structure has defects, but whether the defects are dilute perturbations, correlated motifs or the defining topology of the material.

\subsection{Mapping planar families to nanotubes, nanoribbons and nanoscrolls}

The structural families discussed above can now be mapped onto their one-dimensional descendants in a unified way. Dense hexagonal networks produce the familiar hierarchy of carbon nanotubes, graphene nanoribbons and carbon nanoscrolls. Acetylenic lattices produce more open tubes and ribbons in which pore orientation, linker strain and mixed hybridisation compete with ordinary zone folding. Non-hexagonal $sp^2$ networks can yield tubular descendants with nonuniform curvature because pentagons, heptagons, squares and octagons localise strain differently. Fullerene-derived sheets may carry molecular curvature into larger-scale curved objects. Amorphous sheets require statistical rather than crystallographic mapping.

A useful working classification is therefore not based on the name of the parent allotrope, but on what the one-dimensional operation does to the descriptors. Some descriptors are preserved: coordination, ring sequence along a chosen direction, pore connectivity, and the identity of non-hexagonal motifs. Others are modified quantitatively: bond angles, pore shapes, local hopping parameters, curvature energy and reactivity. Still others can be created by the one-dimensional operation itself: edge states in ribbons, circumferential quantum numbers in tubes, interturn coupling in scrolls, and inner--outer surface asymmetry in closed or scrolled objects. Conversely, some nominal parent properties may be destroyed by curvature, reconstruction or edge chemistry.

This mapping also explains why one-dimensional systems require a separate, application-oriented discussion. A graphene nanotube, a graphyne nanotube, a biphenylene-derived tube and a polymeric-fullerene chain are all carbon-rich one-dimensional systems, but they are not interchangeable conductors. They differ in pore architecture, radial stiffness, charge-carrier pathways, chemical accessibility, local curvature and likely synthesis route. For nanoelectronics, the relevant descriptors are band gap, carrier mobility, scattering and contact compatibility. For membranes and molecular transport, they are pore size, inner-surface chemistry and mechanical stability. For energy storage and catalysis, they are accessible surface area, adsorption-site distribution, electronic conductivity and resistance to reconstruction. The structural mapping therefore anticipates the property-by-property discussion of Section~\ref{sec:properties-applications}.

The mapping also clarifies evidence status. Conventional carbon nanotubes, graphene nanoribbons, graphene nanoscrolls, graphdiyne films, multilayer $\gamma$-graphyne, biphenylene networks, monolayer amorphous carbon and monolayer fullerene networks all have experimental support, although the degree of structural precision and the extent of the material differ substantially from case to case.\cite{Iijima1991Helical,Li2010Architecture,Desyatkin2022GammaGraphyne,Fan2021Biphenylene,Toh2020Synthesis,Hou2022Fullerene,Xie2009CarbonNanoscrolls} By contrast, many nanotubes derived from graphyne, graphenylene, Haeckelite, penta-graphene or other predicted planar lattices remain theoretical constructs.\cite{Coluci2003GraphyneNanotubes,Lambin2003HaeckeliteNanotubes,Koch2015GraphenyleneNanotubes,Zhang2015PentaGraphene,Fabris2017,Moreira2021ChemPhys,Zhang2024AzulenoidKekulene} They are nevertheless scientifically useful, provided that they are clearly labelled as predictions, because they can reveal transferable rules.

A more detailed comparison of representative families shows why evidence status should be separated from conceptual importance. Graphdiyne and related acetylenic networks occupy a special position because their synthesis has been reported in extended film or multilayer forms, whereas many graphyne polymorphs and their nanotubes remain theoretical.\cite{Li2010Architecture,Gao2019Graphdiyne,Guilherme2022CarbonTrends,Guilherme2023MRSAdv,Guilherme2025MRSAdv,Desyatkin2022GammaGraphyne,Coluci2003GraphyneNanotubes} Their value for the present discussion is not only that they add pores: they also change the effective hopping network by inserting linear carbon linkers between $sp^2$ nodes, thereby reducing density, increasing internal free volume and creating direction-dependent electronic and mechanical responses. The same feature that makes them attractive for transport and storage also raises a validation problem: a Raman or diffraction signature compatible with acetylenic carbon does not by itself determine the exact lattice topology, layer sequence or defect density.

Biphenylene and related non-benzenoid networks illustrate the opposite situation. The biphenylene network has been realised as a substrate-supported two-dimensional carbon network with a periodic four--six--eight ring motif, which makes it an important experimental milestone for non-hexagonal $sp^2$ carbon.\cite{Fan2021Biphenylene} Its broader implication is that non-hexagonal periodicity should no longer be treated as a purely hypothetical device for band engineering. At the same time, this evidence is not equivalent to a large-area, free-standing, device-ready monolayer. For nanotubes and ribbons derived from such motifs, the level of evidence falls again unless the one-dimensional structure itself is fabricated and characterised. A realised parent motif therefore does not automatically validate all of its descendants.

Nanographenes and graphene nanoribbons provide a third model: they demonstrate how molecular precision can validate local topology even before a corresponding extended allotrope exists. Atomically precise bottom-up synthesis has made it possible to select ribbon width and edge geometry, while scanning probe methods can directly test the designed backbone.\cite{Cai2010GNR,Ruffieux2016ZGNR} In this regime, the word ``topology'' becomes twofold. The real-space topology of the $\pi$ network controls sublattice imbalance, non-Kekul\'e character and edge localisation; the reciprocal-space topology of a ribbon band can generate junction or end states.\cite{Cao2017TopologicalPhases,Groening2018TopologicalQuantum} We therefore treat finite nanographenes and graphene nanoribbon (GNR) heterostructures not as peripheral molecules but as chemically precise laboratories for testing topology--property rules.

Negative curvature is currently best understood through a combination of theoretical extended nets and experimentally realised molecular fragments. Heptagons and octagons embedded in graphenic frameworks generate saddle-like curvature rather than the positive curvature associated with pentagons in fullerenes.\cite{Pun2018NegativelyCurvedCarbons} Recent saddle-shaped nanographenes with multiple heptagons show that synthetic chemistry can impose strong non-planarity and reveal consequences for optical response, self-assembly and host--guest interactions.\cite{Borrisov2024DeepSaddle} Such molecules do not prove that a macroscopic carbon schwarzite has been made, but they supply structurally verified fragments of the curvature language that extended lattices would use.

Amorphous monolayer carbon is a final test of the descriptor-based approach. Once translational symmetry is lost, terms such as ``unit cell'', ``chiral vector'' or ``Brillouin-zone path'' cease to be the natural language. The appropriate descriptors become ring statistics, correlation lengths, density fluctuations, local coordination, bond-angle distribution and localisation of electronic or vibrational states.\cite{Toh2020Synthesis} This does not make the material less relevant; rather, it makes it a bridge between ideal allotropes and scalable disordered carbon films. For applications, such statistical materials may be more realistic than perfect hypothetical lattices, provided that the distribution of descriptors is reproducible.

The distinction between a validated motif and a broader materials claim is especially important across the principal families considered here. Extended graphdiyne films and reported multilayer $\gamma$-graphyne structures demonstrate that acetylenic carbon networks can be synthesised in extended or layered forms, but they do not by themselves establish the experimental realisation of a specific ideal monolayer graphyne polymorph or a graphyne nanotube. Atomically resolved substrate-supported biphenylene networks establish that periodic 4--6--8 $sp^2$ connectivity can be created on surfaces, while free-standing large-area sheets and controlled nanotubes of the same topology remain separate claims. Bottom-up atomically precise graphene nanoribbons demonstrate chemical control over width, edge and junction topology, but such atomic precision should not be assumed to survive automatically in macroscopic processable materials. Likewise, directly observed open-shell states and spin excitations in non-Kekul\'e nanographenes show that real-space $\pi$ topology can generate magnetic ground states without proving long-range magnetic order in an extended all-carbon lattice. Heptagon-rich nanographenes establish experimentally that non-hexagonal rings can impose negative curvature and modify photophysical or assembly behaviour, but not that extended schwarzite-like carbon has been synthesised by the same chemistry. Finally, atomically resolved amorphous monolayer carbon demonstrates that a stable two-dimensional carbon network need not be crystalline, while also showing that a disordered network cannot be assigned as a unique named allotrope without statistical structural descriptors.

The practical message of this section is that the field should move from a vocabulary of names to a vocabulary of operations and descriptors. A material should be described by its structural make-up, the way in which it is transformed dimensionally, the evidence that supports it and the physical mechanisms that follow from these facts. Fig.~\ref{fig:lattice-atlas} and Table~\ref{tab:evidence-status} implement this discipline. The atlas in Fig.~\ref{fig:lattice-atlas} groups the parent sheets by structural descriptor---hybridisation, even- or odd-membered rings and departures from planarity---rather than by name, and places each sheet next to its nanotube, nanoribbon and nanoscroll descendants, with separate evidence badges for the sheet and for its descendants. Read row by row, the atlas makes a central asymmetry of the field visible: experimental support is concentrated on the parent sheets and on graphene-derived descendants, whereas most tubes, ribbons and scrolls derived from other families are theoretical, and several have not been reported at all. Table~\ref{tab:evidence-status} condenses the same information into the parent topology, the one-dimensional analogues, the main unresolved issue and the evidence class of each family.

A useful maturity scale emerges from this survey. At one end are extended systems such as graphene and conventional carbon nanotubes, for which structural models, synthesis routes, Raman fingerprints, electron microscopy and transport measurements form a mature evidence network. At the other end are purely hypothetical periodic nets, whose value lies in revealing possible structure--property mechanisms but whose existence as materials remains open. Between these limits lies the most active part of the field: finite molecular fragments, on-surface networks, multilayer acetylenic crystals, substrate-supported monolayers, disordered monolayer carbon and atomically precise nanoribbons. These systems are neither ideal infinite sheets nor merely theoretical drawings, but experimentally accessible embodiments of selected topological motifs.

This intermediate regime is particularly important for chemists, because it is where synthetic chemistry can most directly change the physics. A molecular precursor can select a ribbon width, an edge sequence, a non-Kekul\'e motif or a periodic defect array before the material is formed. A surface can stabilise reactive intermediates, template coupling reactions and allow bond-resolved imaging. A pressure- or temperature-induced polymerisation can convert a molecular crystal into an extended carbon network while preserving some memory of the precursor. None of these routes guarantees a free-standing monolayer or nanotube, but each can validate a specific local topology and reveal how it affects spectra, spin states, electronic gaps or reactivity.

For this reason, we treat the relation between planar lattices and their one-dimensional descendants as a hierarchy of inheritance. The strongest inheritance occurs when the parent lattice is periodic, the rolling or cutting direction is unambiguous, and the resulting tube or ribbon preserves the parent ring sequence without reconstruction. Weaker inheritance occurs when curvature changes pore shape, when edges reconstruct, or when finite molecular terminals dominate the frontier orbitals. In amorphous and partially ordered materials, the inheritance is statistical rather than crystallographic: one can compare ring distributions, curvature distributions and localisation lengths, but not a unique rolling vector. Recognising these levels avoids a common error in the literature, namely to treat every idealised tube drawn from a hypothetical sheet as though it had the same status as a synthesised carbon nanotube.

Structural families also differ in how naturally they support applications. Dense hexagonal networks are outstanding for transport and mechanics but offer little intrinsic porosity. Acetylenic networks introduce pores and lower density, making them attractive for adsorption, ion access and molecular transport, but they can be more chemically and mechanically fragile. Non-hexagonal networks can create anisotropy, local strain and unusual electronic states, but often face synthetic and stability challenges. Fullerene-derived monolayers inherit curvature and molecular-recognition motifs, yet their electronic properties are highly sensitive to inter-cage bonding and stacking. Amorphous monolayers may be scalable and defect tolerant, but their properties are characterised by statistical distributions rather than single crystallographic values. Throughout the Review, we therefore use each family not only as an object of classification but also as a test case for a different design compromise.

Structural maturity and one-dimensional inheritance also differ sharply among the families. Graphene provides the most mature reference case: isolated, epitaxial and CVD sheets coexist with conventional CNTs, GNRs and carbon nanoscrolls, so the inherited honeycomb sublattice, Dirac-like parent bands and high stiffness can be followed directly, although chirality, edge roughness, disorder and substrate effects remain decisive. Graphdiyne/graphyne-like systems inherit mixed $sp/sp^2$ bonding, lower atomic density and directional pores into proposed nanotubes, ribbons and porous scrolls, but monolayer crystallinity, defect density and linker stability are not yet comparably controlled. Biphenylene and related non-hexagonal networks transfer a periodic four-, six- and eight-membered-ring topology to proposed ribbons and tubes, whereas scalability, substrate dependence and free-standing stability remain unresolved. Haeckelite and other negative-curvature motifs carry heptagon- or octagon-induced curvature and strain redistribution into theoretical tubes, schwarzite-like networks and saddle fragments, but extended synthesis and unambiguous long-range order remain open challenges.

For finite nanographenes and GNR heterostructures, the most mature experimental forms are atomically precise molecules and ribbons on surfaces, and the natural descendants are finite ribbons, junction arrays and molecular spin chains in which edge topology, sublattice imbalance and topological boundary states can be inherited. The principal open question is whether these finite surface systems can be translated into processable materials. Fullerene-derived monolayers inherit molecular cage curvature and inter-cage bonding motifs into conceivable ribbons, tubes or curved sheets, with stacking, interlayer coupling and the distinction from molecular crystals as persistent uncertainties. Amorphous monolayer carbon instead has no single periodic parent cell: atomically resolved disordered domains are best described through ring distributions and medium-range disorder, so any ribbon-, tube- or scroll-like descendant must remain statistical, with reproducibility, domain size and descriptor standardisation becoming the key measures of maturity.

Finally, the effect of each dimensional operation on the structural descriptors can be summarised as follows. Rolling a sheet into a nanotube usually preserves the local coordination, the ring sequence selected by the rolling direction, and the chemical identity of linkers and intrinsic pores, but it modifies bond angles, pyramidalisation, pore shape, local hopping amplitudes and the strain distribution. The operation also creates descriptors that do not exist in the flat parent: a circumferential quantum number, an inner--outer surface asymmetry and a curvature energy that depends on diameter. Cutting the same parent into a nanoribbon retains the local bonding motifs and longitudinal periodicity, but it changes edge bond lengths, passivation, sublattice balance and local spin density; physical edges then generate width-dependent confinement, valley mixing, edge or end states and termination-dependent chemistry.

Scrolling preserves the sheet topology and local pore network as long as reconstruction does not occur, while changing the interlayer spacing, registry between turns, exposed-edge fraction and bending strain. The resulting object combines open-boundary electronic structure with interlayer coupling and accessible internal galleries.

Periodically introducing non-hexagonal rings can preserve threefold $sp^2$ coordination while modifying sublattice symmetry, local strain, aromaticity and the phonon spectrum; the consequences can include anisotropic transport, pre-programmed curvature and, in selected systems, non-trivial band topology. Statistical disorder represents a more radical limit: average coordination and ring-count constraints may remain meaningful, but the primitive cell is lost, bond and angle distributions broaden, and local electronic states become heterogeneous. Transport and mechanics must then be described through medium-range order, percolation pathways and disorder-controlled localisation rather than through a unique crystallographic direction. These inherited, modified and newly created descriptors are the starting point for the property-by-property analysis of Section~\ref{sec:properties-applications}.

\section{Emergent properties and applications of one-dimensional carbon lattices}
\label{sec:properties-applications}

The preceding sections established the central structural message of this Review: converting a planar carbon lattice into a one-dimensional object is not a passive change of shape. Rolling imposes curvature and a periodic boundary condition; cutting imposes edges and finite-width confinement; scrolling introduces curvature and internal overlap without closing the circumference. In each case, the same carbon network is forced to satisfy a different mechanical, electronic and chemical problem. The relevant descriptors are therefore hierarchical. Ring topology and bond connectivity determine which bonds carry load and which orbitals couple; curvature and confinement determine which electronic, phononic and elastic modes are allowed; defects, edges, dopants, functional groups and substrates determine which of these idealised features remain visible in experimentally useful samples.

\begin{figure*}[!tp]
    \centering
    \includegraphics[width=1\linewidth]{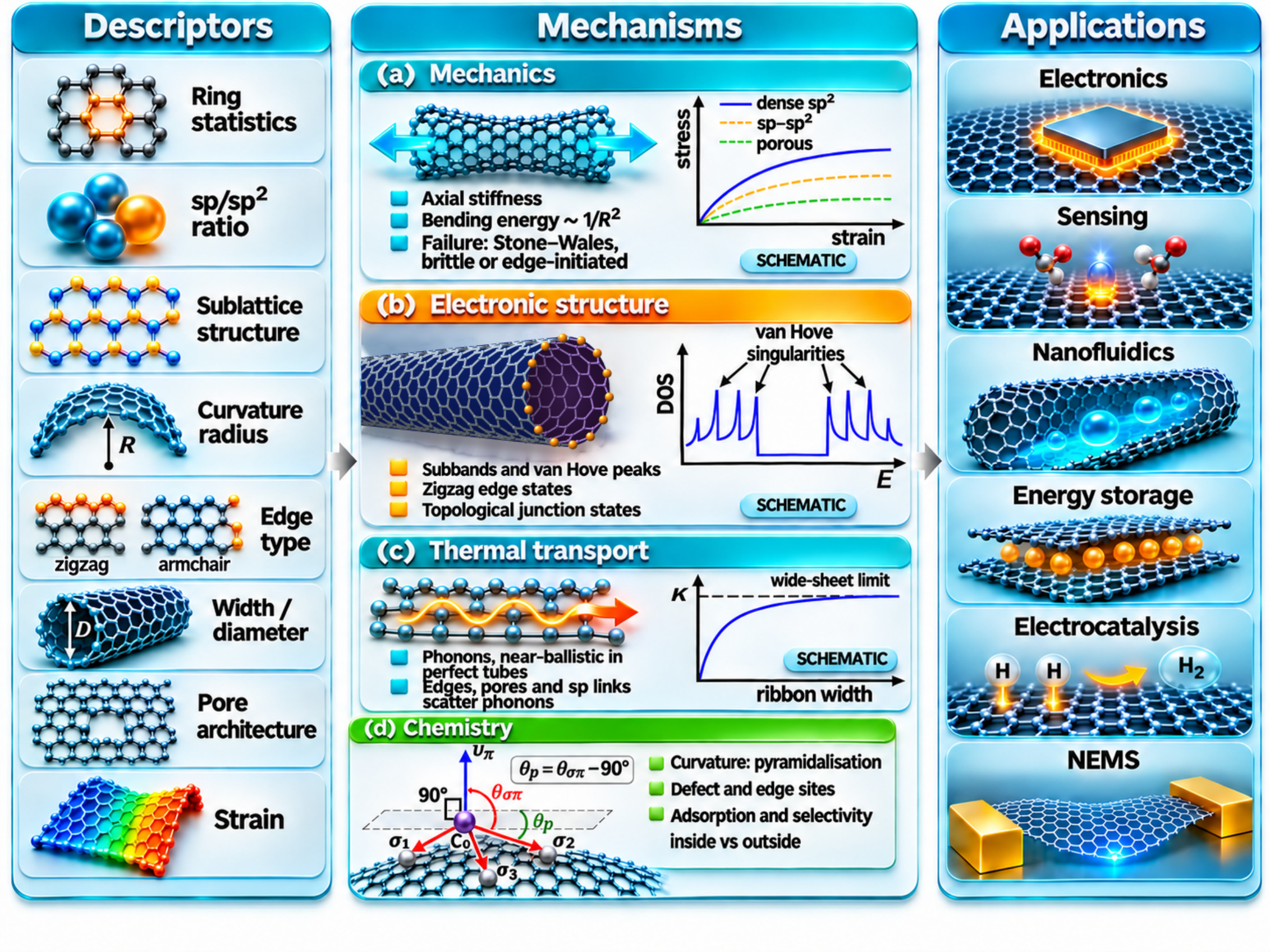}
    \caption{Descriptor--mechanism--application map for one-dimensional carbon lattices. Left: structural descriptors---ring statistics, $sp/sp^2$ ratio, sublattice structure, curvature radius, edge type, width or diameter, pore architecture and strain. Centre: the mechanisms through which these descriptors act. (a) Mechanics: axial stiffness, bending energy scaling as $1/R^2$, and failure through Stone--Wales, brittle or edge-initiated pathways, with schematic stress--strain curves for dense $sp^2$, mixed $sp$--$sp^2$ and porous networks. (b) Electronic structure: one-dimensional subbands and the associated van Hove peaks in the density of states ($E_{11}$, $E_{22}$, \ldots), zigzag edge states and topological junction states. (c) Thermal transport: phonons, which propagate nearly ballistically in perfect tubes but are scattered by edges, pores and $sp$ linkers, with a ribbon thermal conductivity that approaches the wide-sheet limit as the width increases. (d) Chemistry: curvature-induced pyramidalisation, defect and edge sites, and differences in adsorption and selectivity between inner and outer surfaces. (e) Applications discussed in Section~\ref{sec:applications}: electronics, sensing, nanofluidics, energy storage, electrocatalysis and nanoelectromechanical systems (NEMS). The plots are schematic and indicate qualitative trends only.}
    \label{fig:descriptor-mechanism-application}
\end{figure*}

This section translates that hierarchy into property--function relationships, with the emphasis deliberately placed on mechanisms rather than on isolated performance records. Fig.~\ref{fig:descriptor-mechanism-application} maps the logic of the section: structural descriptors (left) act through mechanical, electronic, thermal and chemical mechanisms (centre, panels a--d) to enable or limit applications (right, panel e). The subsections follow the central column of this map, and each closes with a transferable rule and its limit. Conventional carbon nanotubes (CNTs) and graphene nanoribbons (GNRs) provide experimentally mature reference systems, whereas graphyne-, graphenylene-, Haeckelite-, biphenylene- or fullerene-derived one-dimensional analogues are discussed more cautiously, usually as predicted or partially explored families. This distinction is essential because a topology that is useful in a calculation is not automatically available as a purified, processable and device-compatible material.

\subsection{Mechanical response, flexibility and failure}

The mechanical properties of one-dimensional carbon lattices begin with the strength of the carbon--carbon covalent network, but they are not determined by bond strength alone. In a narrow tube or ribbon, the load-bearing path depends on the orientation of bonds relative to the loading direction, the distribution of non-hexagonal rings, the presence of pores or acetylenic linkages, and the way curvature localises strain. For a uniaxially strained object it is useful to write the elastic energy in the schematic form
\begin{equation}
\label{U1termo}
  U(\varepsilon) \simeq U_0 + \frac{1}{2}K_{\mathrm{1D}}L\varepsilon^2,
\end{equation}
where \(\varepsilon\) is the axial strain, \(L\) is the length and \(K_{\mathrm{1D}}\) is a one-dimensional stiffness. When an effective Young's modulus is reported, the value necessarily depends on the adopted cross-sectional area or wall thickness. Comparisons between nanotubes, nanoribbons and porous lattice-derived tubes must therefore state the convention used to convert a one-dimensional stiffness into a three-dimensional modulus.

For a curved one-dimensional shell, axial stretching is only one part of the energy balance. A minimal continuum expression may be written as
\begin{equation}
\label{U3termos}
  U \simeq U_{0}+\frac{1}{2}K_{\mathrm{1D}}L\varepsilon^{2}
      +\frac{1}{2}D\int \left(\Delta \kappa\right)^2\,\mathrm{d}A
      +\frac{1}{2}C_{\mathrm{t}}\int \tau^{2}\,\mathrm{d}x,
\end{equation}
where \(D\) is an effective bending rigidity, \(\Delta\kappa\) is the curvature change from the relaxed state, \(C_{\mathrm{t}}\) is a torsional stiffness and \(\tau\) is the twist density. This expression is not intended as a universal constitutive law for atomically thin carbon; rather, it is a reminder that the energy landscape of a tube or scroll includes axial stretch, bending, torsion, radial deformation and, in open structures, interlayer sliding. Atomistic simulations and experiments become difficult to compare when one of these channels is hidden by the geometry of the measurement.

CNTs provide the benchmark for axial mechanics. Direct tensile measurements on individual multiwalled nanotubes found outer-wall strengths in the range 11--63~GPa and Young's moduli between 270 and 950~GPa, with failure occurring through an outer-shell ``sword-in-sheath'' mechanism rather than by simultaneous rupture of all walls.\cite{Yu2000MWCNTStrength} Tensile tests on ropes of single-walled nanotubes gave average perimeter-tube breaking strengths in the range 13--52~GPa and Young's moduli from 320 to 1470~GPa.\cite{Yu2000SWCNTRopes} This wide spread is itself informative. Although every one of these tubes is, ideally, a rolled-up version of the same graphene lattice, which has a well-defined breaking strength and Young's modulus, the measured values are not universal constants of CNTs: they depend on diameter, wall number, load transfer, defects and the assumed effective cross-sectional area.\cite{Fonseca2010PRB,FonsecaTammie2013JIF} The conceptual lesson is that a one-dimensional carbon lattice can combine high axial stiffness with low mass while remaining extremely sensitive to local structural imperfections and to the way in which load is transferred into the nanoscale object.

Topology becomes more visible when the lattice departs from the all-hexagonal case. Non-hexagonal rings can weaken a structure by concentrating stress, but they can also increase deformability by allowing bond rotation, ring distortion and local reconstruction before fracture. In biphenylene-like, Haeckelite-like and graphyne-derived nanotubes, this distinction is expected to be especially important because the parent sheets already contain non-equivalent bonds and anisotropic load paths. Graphyne-based nanotubes, for example, were predicted to inherit properties from the acetylenic linkages that elongate selected connections of the parent graphyne motif.\cite{Coluci2003GraphyneNanotubes} Graphenylene nanotubes provide another example: rolling a porous \(4\)-\(6\)-\(12\) sheet creates tubes in which the pore geometry, bond-length alternation and curvature evolve together.\cite{Koch2015GraphenyleneNanotubes} Haeckelite nanotubes, by contrast, can convert the intrinsic strain of pentagon--heptagon networks into coiled, corrugated or pearl-necklace-like tube shapes.\cite{Lambin2003HaeckeliteNanotubes} These cases are valuable because they reveal how topology changes the deformation and failure pathways, even though the corresponding one-dimensional families have not yet been synthesised.

Curvature adds a further level of mechanical selectivity. A small-diameter tube carries axial load while storing bending strain in the circumference. Under compression or transverse loading, the circular cross-section can ovalise, buckle or collapse, and the threshold for these instabilities depends on tube diameter, wall number, interwall coupling and defects. For sufficiently large diameters, for example, the energy barrier for collapsing the walls of a carbon nanotube becomes small enough for thermal fluctuations alone to induce collapse.\cite{Fonseca2020Carbon} Nanoscrolls add another feature: because they are open spirals rather than closed cylinders, deformation can involve interlayer sliding and changes in overlap area.\cite{Perim2014EPL,Osguei2017Materials,Cristiano2018PCCP,Kleuton2023JMM} In a scroll, the competition between bending energy and van der Waals adhesion sets the equilibrium overlap, whereas in a seamless tube the circumferential topology fixes the cross-section once the structure has relaxed.\cite{Zaeri2014RSCAdv,Savin2015PRB,Siahlo2018PRMat} The relevant mechanical descriptor is not simply stiffness, but the full pathway by which strain is accommodated.

Coiled carbon nanotubes (CCNTs) provide a particularly clear example of topology-encoded mechanics.\cite{Lau2006Composite,Csato2012Catalysis} Following seminal theoretical studies of toroidal configurations of tubular carbon,\cite{Dunlap1992ToroidalFullerenes,Itoh1993aPRB} Ihara, Itoh and Kitakami showed that stable coiled nanotubes can arise from the topological effect of replacing selected six-membered rings by five- and seven-membered rings.\cite{Itoh1993bPRB} The first experimental synthesis of CCNTs was reported shortly afterwards,\cite{Zhang1994EPL} followed by the production of CCNTs with different coil diameters and pitches,\cite{Lau2006Composite,Csato2012Catalysis} including forests of coiled nanotubes.\cite{Bajpai2004JACS,Chiara2006JAP} Because the predicted spring constant of a CCNT depends on its coil diameter and pitch,\cite{Wu2018Carbon,Chen2021PSSRRL} one might expect these helical parameters to be the primary descriptors of its mechanical response. However, the observation that CCNT forests do not behave simply as independent coils acting in parallel\cite{Fonseca2008PRL} shows that the mechanical properties relevant to practical applications cannot be understood solely in terms of the intrinsic helical geometry of individual CCNTs: interactions with the surrounding nanotubes and the resulting collective environment must also be considered. Moreover, the relatively rare observation of single-walled CCNTs\cite{Csato2012Catalysis} points to a complex interplay among the energetic contributions that govern their formation and stability, as captured by Eq.~\ref{U3termos}.

Fracture also differs qualitatively between dense tubes, porous tubes and ribbons. In an ideal CNT, crack propagation is usually discussed in terms of bond rupture and defect growth in a continuous network. In a graphyne- or graphenylene-derived tube, however, the most vulnerable bond may be an acetylenic linker or a narrow pore neck. In a GNR, edge termination and passivation can dominate the initiation of failure.\cite{Rafael2017Carbon,Moreira2026SciRep} In a non-hexagonal tube, failure may begin at rings that are already strained in the relaxed geometry. A telling example is the contrasting fracture behaviour of one- and two-dimensional pentahexoctite carbon. Using the same computational methods and interatomic potential, Brand\~{a}o \textit{et al.} showed that the one-dimensional structure undergoes brittle fracture without a plastic regime,\cite{Brandao2023MechMat} whereas fracture of the corresponding two-dimensional sheet is followed by the rapid formation of a few carbon chains.\cite{Brandao2022ChemPhys} The dimensional operation thus changes not only the strength but also the failure mechanism. A useful design question is therefore not ``which allotrope has the largest modulus?'', but ``which structural motif fails first under the deformation relevant to the intended application?''

\noindent\textit{Transferable rule.} Dense, well-ordered \(sp^2\) lattices maximise axial stiffness, whereas non-hexagonal rings, pores and acetylenic linkages redistribute strain and can increase anisotropy or compliance. Curvature can either stabilise a topology by releasing planar strain or destabilise it by concentrating deformation at specific bonds. \textit{Limit of the rule.} Mechanical measurements on real samples are often dominated by defects, interfaces and load-transfer geometry; ideal lattice predictions are therefore most useful when compared through common definitions of thickness, area, strain rate and boundary condition.

\subsection{Thermomechanical response}

Mechanical deformation and temperature are closely coupled in low-dimensional carbon. The thermal response of these lattices is governed not only by the anharmonicity of their covalent bonds, but also by the dimensionality, boundary conditions and vibrational modes permitted by the structure. Graphene provides a useful reference: although C--C bond lengths increase with temperature, its in-plane thermal expansion coefficient is negative over a broad temperature range, a behaviour associated primarily with low-frequency out-of-plane acoustic modes\cite{Mounet2005PRB,JiangPRB2009,Andres2012PRB} that can produce thermal rippling when adhesion to the substrate is weak.\cite{Bao2009NatNano,Pozzo2011PRL} The room-temperature thermal expansion coefficient of suspended graphene has been measured by different methods to lie between $-7$ and $-8\times10^{-6}$~K$^{-1}$,\cite{Bao2009NatNano,Singh2010Nanotech,Yoon2011NL} and substrate interactions have been shown to modify the observed response substantially.\cite{Yoon2011NL} The effect is even more pronounced in other two-dimensional carbon allotropes. Molecular-dynamics and first-principles calculations predict negative thermal expansion coefficients in graphynes and graphdiynes that can exceed the magnitude found in graphene by approximately one order of magnitude, reflecting the additional flexibility introduced by $sp$--$sp^2$ connectivity.\cite{Sergio2017DRM,Kim2015PRB} In particular, rigid-unit modes associated with the motion of the $sp^2$-bonded units provide an additional mechanism for thermal contraction beyond the flexural modes responsible for the corresponding response in graphene.\cite{Kim2015PRB} Raman measurements on graphdiyne films have recently confirmed negative thermal expansion experimentally, with a room-temperature coefficient of approximately $-7.18\times 10^{-6}$~K$^{-1}$.\cite{Kong2023Nanotoday}

Transforming these two-dimensional lattices into one-dimensional structures changes this balance, because rolling, cutting or scrolling modifies both the accessible phonon modes and the coupling between in-plane and out-of-plane deformation. In contrast to graphene, the coefficient of thermal expansion (CTE) of carbon nanotubes remains unsettled, and the discrepancies identify a line of research that warrants further work. Schelling and Keblinski\cite{Schelling2003PRB} and Jiang, Wang and Li,\cite{JiangPRB2009} for example, agreed that nanotubes exhibit strongly anisotropic thermal expansion along the axial and radial directions, but obtained opposite signs for the axial and radial responses. Classical molecular dynamics (MD) simulations also disagree among themselves: some indicate a positive axial CTE,\cite{Schelling2003PRB} whereas others report negative values.\cite{Alamusi2012CMS,Tomanek2004PRL} Experimentally, one study found a positive axial thermal expansion,\cite{Deng2014APL} whereas others, using different methods, reported negative axial coefficients;\cite{Shirasu2015Carbon,Shirasu2017CompPartA} the radial thermal expansion, in turn, has been measured to be negative by Yosida\cite{Yosida2000JAP} and by Maniwa \textit{et al.}\cite{Maniwa2001PRB} Vacancies have also been shown to strongly affect the axial thermal expansion of large-diameter nanotubes.\cite{Kothari2018ActaMech} Converting graphene into a nanotube therefore does not simply preserve the thermal response of the parent sheet: curvature introduces a distinct set of radial modes and couples thermal fluctuations to changes in tube diameter and cross-sectional shape. Given the conflicting signs reported, theoretical predictions of nanotube thermal expansion should be accompanied by a clear statement of the method, potential and boundary conditions used.

Nanoscrolls provide yet another boundary condition, because the sheet remains open and the number of turns, the interlayer overlap and the van der Waals interactions can evolve with temperature. Their thermomechanical response should therefore depend not only on the parent lattice but also on the degree of scrolling and the interlayer coupling. Temperature-dependent Raman measurements on carbon nanoscrolls indicate a vibrational response similar to that of monolayer graphene but different from that of carbon nanotubes,\cite{Zhou2011CPL} and simulations have predicted a radial thermal expansion of carbon nanoscrolls of the order of $10^{-4}$~K$^{-1}$.\cite{Savin2015PRB}

Mechanical deformation provides a complementary route for controlling temperature and entropy, giving rise to elastocaloric and related mechanocaloric responses. Atomistic simulations and thermodynamic analysis predict a substantial elastocaloric effect in both graphene and carbon nanotubes, with temperature changes in CNTs reaching tens of kelvin under moderate mechanical loads.\cite{Lisenkov2016NL} The one-dimensional geometry is particularly relevant because CNTs can sustain large reversible strains while maintaining a large ratio between mechanical work and thermal response. Fully atomistic simulations further indicate that CNT-based elastocaloric refrigerators may reach efficiencies comparable to those of vapour-compression refrigerators\cite{Fonseca2019AnnPhys} and can operate over a broad temperature range.\cite{Fonseca2022PRB}

The effect is not restricted to seamless sheets and tubes: introducing cuts and finite-width deformation pathways can strongly modify the entropy change associated with mechanical loading. For graphene kirigami, MD simulations predict temperature changes of approximately $+9.3$~K upon loading and $-3.5$~K upon unloading, showing how geometric compliance can turn the relatively stiff response of pristine graphene into a pronounced elastocaloric response.\cite{Fonseca2023NL} This geometric tunability also creates a high-dimensional design space. A recent study combining MD and machine learning systematically evaluated 16,807 graphene-kirigami configurations and showed that machine learning can identify architectures with high elastocaloric coefficients substantially faster than random search, illustrating how computational design can explore mechanothermal responses beyond manually selected cut patterns.\cite{Pereira2026NL} More recently, $\gamma$-graphyne nanoribbons were predicted to exhibit an even stronger elastocaloric response, particularly when prestrained, with calculated temperature changes reaching 224~K under selected conditions.\cite{Guilherme2025ACSAMI} The substrate and pre-strain have also been shown to affect the elastocaloric response of graphene sheets.\cite{Li2019SciChina} These results illustrate a broader principle: once a 2D carbon allotrope is converted into a 1D or quasi-1D architecture, thermal response becomes an additional design variable coupled to topology, curvature, edge structure and mechanical compliance.

\noindent\textit{Transferable rule.} Reducing the dimensionality of a carbon lattice can qualitatively modify its thermal expansion and caloric response by changing the available vibrational modes and the pathways through which mechanical work is converted into configurational and vibrational entropy. Rolling tends to introduce anisotropic axial--radial responses, whereas cutting and finite-width confinement alter the phonon spectrum and can substantially modify the temperature changes induced by mechanical deformation. \textit{Limit of the rule.} Thermal expansion and caloric coefficients are sensitive to boundary conditions, substrate interactions, chirality, defects, interlayer adhesion, and even the thermodynamic protocol used to extract them; consequently, values obtained for ideal isolated lattices should not be transferred directly to supported, bundled, or experimentally processed structures.

\subsection{Electronic, magnetic and topological electronic behaviour}

The electronic properties of one-dimensional carbon lattices are governed by a simple physical idea with many consequences: the electronic states are restricted by boundary conditions. For a tube, the circumferential wavevector is quantised by periodicity around the circumference; for a nanoribbon, the transverse wavefunction is confined by edges; for a nanoscroll, curvature is present but the circumference is not a closed periodic boundary. Close to the Dirac points of graphene, the subbands can be represented schematically as
\begin{equation}
  E_{i,\pm}(k_{\parallel}) \simeq \pm \hbar v_{\mathrm{F}}
  \sqrt{k_{\parallel}^{2}+\Delta k_i^{2}},
\end{equation}
where \(k_{\parallel}\) is the wavevector along the one-dimensional axis and \(\Delta k_i\) measures how far the closest allowed transverse mode lies from a Dirac point. In the simplest picture, the gap is therefore
\begin{equation}
  E_g \simeq 2\hbar v_{\mathrm{F}}\min_i |\Delta k_i|.
\end{equation}
This expression, which restates Eq.~\ref{eq:nanoribbon_gap} for a general one-dimensional descendant, is pedagogically useful because it shows why the same graphene sheet can give metallic or semiconducting descendants (Fig.~\ref{fig:descriptor-mechanism-application}b). It should not, however, be mistaken for a quantitative theory of every nanotube or nanoribbon. Curvature, edge relaxation, electron--electron interactions, dielectric screening, substrate coupling and chemical functionalisation all modify the ideal subband picture.

The corresponding density of states (DOS) explains why optical and transport measurements are so sensitive to one-dimensional structure. For a one-dimensional subband,
\begin{equation}
  g(E)=\sum_i\int \frac{\mathrm{d}k}{2\pi}\,\delta \! \left[E-E_i(k)\right]
  =\sum_i\frac{1}{2\pi}\left|\frac{\partial E_i}{\partial k}\right|^{-1}_{E_i=E}.
\end{equation}
Band extrema therefore generate van Hove singularities, which are much sharper than the smooth DOS of a two-dimensional metal. In CNTs, this produces a family of structure-dependent optical transitions; in GNRs, it makes width, edge topology and end termination directly visible in scanning tunnelling spectroscopy when the substrate and tip resolution are adequate.

The classic example is the CNT. Early theoretical work showed that graphitic microtubules can range from metallic to semiconducting depending on diameter and helical arrangement, and explained this variation from the two-dimensional band structure of graphite/graphene.\cite{Hamada1992New} The same logic underlies room-temperature nanotube transistors: a semiconducting single-walled nanotube connected between metal contacts can be switched between conducting and insulating states by a gate voltage.\cite{Tans1998CNTFET} Later demonstrations of CNT logic circuits and aligned, high-density semiconducting nanotube arrays show how the fundamental one-dimensional band structure can be translated into increasingly complex device architectures, although sorting, alignment, contact resistance and reproducibility remain central constraints.\cite{Bachtold2001CNTLogic,Liu2020CNTArrays,Franklin2022CNTTransistors}

For a short, phase-coherent one-dimensional channel, the conductance is often expressed in Landauer form,
\begin{equation}
  G=\frac{2e^2}{h}\sum_n T_n,
\end{equation}
where \(T_n\) is the transmission probability of subband \(n\). This expression is helpful for CNT and GNR devices because it separates the number of available modes from scattering and contact losses. A material with an excellent band structure can still perform poorly if the contacts inject carriers inefficiently, if metallic and semiconducting tubes are mixed, or if edge disorder introduces backscattering. Conversely, a device demonstration can sometimes reflect contact engineering or array processing as much as the intrinsic electronic structure of the carbon lattice.

Nanoribbons illustrate a different route to electronic control. Cutting a sheet creates edges, and edges impose boundary conditions that mix valleys, localise states or break sublattice balance. Atomically precise bottom-up synthesis made it possible to control nanoribbon width and edge topology through precursor design rather than relying on lithographic cutting.\cite{Cai2010GNR} In armchair ribbons, confinement opens width-dependent gaps; in zigzag ribbons, edge-localised states are central to the expected magnetic and spin-dependent behaviour. The on-surface synthesis of atomically precise zigzag GNRs and the observation of edge-localised states gave experimental access to this edge-topology physics.\cite{Ruffieux2016ZGNR} Topological band engineering in bottom-up GNRs provides an additional route: interfaces between nanoribbon segments with distinct one-dimensional topological indices can support localised junction or end states, creating bands that are not simply inherited from a parent graphene sheet.\cite{Rizzo2018TopologicalBand}

Magnetism in one-dimensional carbon systems must be discussed with particular caution. Ideal zigzag GNRs are predicted to host edge-localised states that become spin-polarised when electron--electron interactions are taken into account.\cite{Fujita1996ZigzagEdges,Son2006HalfMetallic} However, the experimental observation of robust magnetic order remains challenging because the chemically reactive edges are highly sensitive to passivation, substrates, disorder, and other environmental effects. More generally, edge topology, sublattice imbalance and localised \(\pi\) states can provide a basis for magnetic or spin-dependent behaviour, but whether such effects translate into a technologically relevant, room-temperature material property depends on passivation, electronic decoupling, disorder, exchange interactions and measurement geometry. These considerations underscore the need for atomically precise synthesis and spatially resolved spectroscopic characterisation to establish and control spin-dependent phenomena in GNRs.

The word topology also requires particular care here. A real-space non-hexagonal network is topological in the chemical sense that its rings and bonds are connected differently. A topological electronic phase is a reciprocal-space or Hamiltonian property associated with symmetry and invariants. These meanings can meet in GNRs, because edge geometry and unit-cell termination determine the effective Hamiltonian, but they should not be confused. A 4--6--8 or 5--7 carbon lattice is not automatically an electronic topological material; it must be shown to possess the required band inversion, symmetry protection or topological invariant.

\noindent\textit{Transferable rule.} One-dimensional electronic behaviour is controlled by the mismatch between allowed transverse modes and the relevant band extrema or Dirac points, then corrected by curvature, edge relaxation, interactions and environment. \textit{Limit of the rule.} The graphene-derived zone-folding picture becomes only qualitative for porous, acetylenic, non-hexagonal or molecularly assembled lattices, where the parent band structure is no longer the simple graphene Dirac cone.

\subsection{Thermal and optical response}

Thermal transport in one-dimensional carbon systems is dominated by phonons, because the stiff covalent network supports high-frequency vibrational modes, while the reduced dimensionality makes scattering unusually sensitive to length, defects and environment (Fig.~\ref{fig:descriptor-mechanism-application}c). A common kinetic expression is
\begin{equation}
  \kappa_{\alpha}\simeq \frac{1}{V}\sum_{\lambda} C_{\lambda}v_{\lambda,\alpha}^{2}\tau_{\lambda},
\end{equation}
where \(C_{\lambda}\), \(v_{\lambda,\alpha}\) and \(\tau_{\lambda}\) are the heat capacity, group velocity and lifetime of phonon mode \(\lambda\) along direction \(\alpha\). For an atomically thin object, however, the volume \(V\) and effective cross-section are conventional quantities, not directly measured geometrical volumes. As in mechanics, reported thermal conductivities must therefore be compared with attention to length, diameter, number of walls, wall-thickness convention and contact resistance.

CNTs again supply the reference case. Measurements on individual multiwalled nanotubes using suspended microfabricated devices reported thermal conductivity above 3000~W~m\(^{-1}\)~K\(^{-1}\) near room temperature, with a temperature dependence associated with phonon scattering.\cite{Kim2001ThermalTransport} Electrical self-heating measurements on an individual suspended single-walled nanotube gave a room-temperature thermal conductivity of approximately 3500~W~m\(^{-1}\)~K\(^{-1}\) for the measured sample, while also highlighting uncertainty associated with length and temperature-dependent scattering.\cite{Pop2005ThermalConductance} Later reviews emphasised that length, diameter, chirality, contact resistance and sample morphology strongly affect whether transport appears ballistic, quasi-ballistic or diffusive.\cite{Marconnet2013ThermalReview} The length dependence itself is dimension specific: measurements on suspended single-layer graphene revealed a thermal conductivity that grows logarithmically with sample length,\cite{Pereira2014NatComm} whereas theory predicts a power-law length dependence for nanotubes.\cite{Mingo2005NL} The lesson for topology-derived tubes is direct: a calculated intrinsic conductivity is only one component of thermal performance; processing, bundling, defects, substrate coupling and tube--tube junctions often determine the device-scale value.

Topology modifies phonon transport in several ways. Pores reduce mass density but also interrupt load-bearing and heat-carrying pathways.\cite{Ruan2016Carbon,Yarifard2016CMS,Cui2021IJHM} Acetylenic linkages introduce bonds with different stiffness and vibrational frequencies, which can scatter phonons and create anisotropic heat flow.\cite{Zhang2015RSCadv} Non-hexagonal rings reduce symmetry and can mix modes that would otherwise be weakly coupled. In a nanotube, curvature shifts the relationship between in-plane and out-of-plane vibrations;\cite{Hu2015PRB,Chen2017JPhysD} in a ribbon, edges introduce additional scattering channels,\cite{Keblinski2010APL,Knezevic2011APL} while twisting adds a new design variable to control thermal conductance;\cite{Fonseca2024PRM} in a scroll, interlayer contact adds low-frequency shear and breathing modes.\cite{Podila2012ACSNano,Savin2015PRB} 
Although harder to control, isotopic doping is another design variable for tuning thermal conductance: carbon isotopes have been shown to strongly suppress thermal transport in graphene with little effect on its electronic properties.\cite{Hengji2010Nanomat,Hengji2012NatMat,Ray2014CPL,Eric2020ACSANM}  
For applications, low thermal conductivity can be beneficial in thermoelectrics, while high thermal conductivity is desirable for heat spreading and interconnects. Thus, there is no universally ``best'' thermal topology.

Optical response is similarly structured by one-dimensional quantisation. The sharp van Hove singularities in CNTs give rise to structure-dependent interband transitions. Structure-assigned absorption and fluorescence maps provided a practical method for connecting nanotube optical spectra to chirality.\cite{Bachilo2002OpticalCNT} Band-gap fluorescence from individual semiconducting nanotubes established that isolated semiconducting tubes can emit in the near-infrared once bundling and non-radiative quenching are controlled.\cite{OConnell2002Fluorescence} Exciton effects are especially important in one-dimensional systems because reduced dielectric screening and confinement increase electron--hole interactions; quantitative optical gaps therefore cannot generally be equated with independent-particle DFT gaps.\cite{Wang2005CNTExcitons}

For emerging topology-rich one-dimensional lattices, optical spectroscopy has two roles. The first is functional: a band gap, polarised absorption or strong excitonic resonance may support optoelectronic or photonic applications. The second is diagnostic: Raman, infrared, absorption and photoluminescence spectra can become fingerprints of topology, diameter, edge structure or defect density. In porous or non-hexagonal nanotubes, a unique optical transition would be particularly valuable because direct atom-by-atom structural imaging of long, free-standing one-dimensional objects is often difficult. We therefore treat spectroscopy not only as a property measurement but also as part of the validation workflow developed in Section~\ref{sec:prediction-synthesis-validation}.

\noindent\textit{Transferable rule.} One-dimensional quantisation sharpens electronic and vibrational features, making spectroscopy highly structure-sensitive. \textit{Limit of the rule.} Optical and thermal measurements are strongly modified by environment, bundling, contacts, defects and excitonic effects, so they rarely provide a unique structural assignment by themselves.

\subsection{Chemistry, adsorption and molecular transport}

Curvature, edges, pores and defects convert an inert graphitic surface into a chemically differentiated landscape (Fig.~\ref{fig:descriptor-mechanism-application}d). In a flat ideal graphene sheet, \(sp^2\) carbon atoms are nearly trigonal planar and the \(p_z\) orbitals form a delocalised \(\pi\) system. Curvature tilts those orbitals, increases pyramidalisation and changes the balance between \(sp^2\)-like and more \(sp^3\)-like character. A simple descriptor is the pyramidalisation angle \(\theta_{\mathrm{p}}\), which measures how far the local bonding environment departs from planarity. The reaction energy of an addition process can then be written schematically as
\begin{equation}
  \Delta E_{\mathrm{add}} \simeq \Delta E_{0} + A\theta_{\mathrm{p}} + B\theta_{\mathrm{p}}^{2}+\cdots,
\end{equation}
with coefficients that depend on the addend, local electronic structure and environment. The equation should be understood as a local descriptor relation, not as a universal chemical law.

The curvature--reactivity relationship is well illustrated by CNTs and fullerenes. Simulations predicted enhanced chemical reactivity at locally deformed regions of CNTs, where conformational strain introduces radical-like \(p\)-orbital character.\cite{Srivastava1999KinkyChemistry} Comparative studies of convex and concave CNT surfaces connected addition reactivity to carbon-atom pyramidalisation and showed why outer and inner surfaces need not be chemically equivalent.\cite{Chen2003ConvexConcave} This distinction becomes more general for one-dimensional carbon lattices: a tube has an outer surface, an inner surface and sometimes a strained cap or defect; a scroll has external layers, internal galleries and exposed edges; a porous tube has pore rims and channel walls. Each region can have a different adsorption energy, electron transfer and kinetic accessibility.

A descriptor-led reactivity model is preferable to a material-name-led one. Local pyramidalisation, $\pi$-orbital misalignment, angular defect, bond-length dispersion and local charge redistribution are closer to the chemical event than labels such as CNT, graphene or graphyne. In curved $sp^2$ carbon, addition chemistry often requires partial conversion from planar trigonal bonding towards a more tetrahedral local geometry. Curvature lowers part of this geometric penalty at convex sites and can raise or redirect it at concave sites. Pore rims and heptagon-rich saddle regions introduce an additional effect: they can combine curvature with non-benzenoid aromaticity and local strain. The recent synthesis of strongly saddle-shaped heptagon-containing nanographenes illustrates how negative curvature can alter photophysics and molecular recognition, suggesting a chemically realistic path towards curvature-programmed adsorption sites.\cite{Borrisov2024DeepSaddle} Interlayer registry offers a further handle: the chemical reactivity of bilayer graphene has recently been shown to depend on the twist angle between the layers.\cite{Matsunaga2026ACSAMI} Because the stacking between successive turns of a nanoscroll is set by its rolling direction, this result raises an intriguing question: could the reactivity of carbon nanoscrolls be tuned through the direction in which they are rolled?

For applications, this means that curvature is not simply beneficial or detrimental. It can enhance adsorption, functionalisation or catalytic activation, but the same activation may reduce chemical durability or disrupt electronic transport. The outer wall of a small tube may bind more strongly than a flatter surface, but strong covalent binding can also scatter carriers and degrade mobility. A scroll may provide ion-accessible galleries, but interlayer collapse or solvent trapping can change the accessible volume. A porous tube may combine molecular sieving with high surface area, yet the pore rims that create selectivity can become chemically fragile. The correct design question is therefore not ``which carbon allotrope is most reactive?'', but which local sites have the desired balance between adsorption energy, activation barrier, reversibility and structural recovery.

Molecular adsorption therefore cannot be reduced to surface area alone. In a dense CNT bundle, adsorption may occur on the external wall, in the hollow core or at defect sites.\cite{Zhao2002Nanotech,Tsareva2015Adsorption} In a graphyne- or graphenylene-derived tube, intrinsic pores can provide entrance windows or adsorption pockets.\cite{DeSousa2019CMS,Pari2016JPCC,Fabris2017} In a GNR, edge functional groups can dominate binding.\cite{Xiang2016AdvMat,Byun2017Macro,Cho2018ACSAMI} In a fullerene-derived chain or tube, the relevant sites may be inter-cage bonds, cage interiors or strained bridge regions. The descriptors most relevant to adsorption are pore size, pore-neck chemistry, local curvature, charge redistribution, defect density and the distinction between physisorption and chemisorption.

Nanofluidic transport shows how one-dimensional topology can affect a process usually described by continuum physics. In aligned CNT membranes with sub-2-nm tubes as pores, measured gas and water transport exceeded simple Knudsen and no-slip continuum estimates by large factors.\cite{Holt2006FastTransport} Later single-tube measurements and theory highlighted radius-dependent slip, entrance effects and the atomic-scale details of the water--carbon interface.\cite{Secchi2016Slippage} In macroscopic form, a no-slip cylindrical channel would have a volumetric flow rate
\begin{equation}
  Q_{0}=\frac{\pi R^{4}}{8\eta L}\Delta P,
\end{equation}
where \(R\) is the radius, \(L\) the length, \(\eta\) the viscosity and \(\Delta P\) the pressure drop. With a slip length \(b\), the continuum correction is often written as
\begin{equation}
  Q=Q_{0}\left(1+\frac{4b}{R}\right).
\end{equation}
At nanometre diameters this expression is a bridge rather than a final theory: entrance barriers, hydration structure, charge at pore mouths and surface chemistry can dominate. For topology-derived porous tubes, this means that pore geometry must be treated together with chemical termination and membrane architecture.

These ideas connect molecular transport to sensing and catalysis. A chemiresistive sensor measures how adsorption modifies conductance, often reported as \(\Delta R/R_{0}\) or \(\Delta G/G_{0}\). The first CNT molecular sensors showed large resistance changes upon exposure to gases such as \(\mathrm{NO_2}\) and \(\mathrm{NH_3}\).\cite{Kong2000Sensors} Subsequent work made clear that high sensitivity alone is not enough: selectivity, recovery, humidity tolerance, functionalisation strategy and mechanistic understanding are the persistent challenges.\cite{Schroeder2018CNTSensors} In topology-rich carbon, these challenges become opportunities. Edge states, pore rims, dopants and high-curvature sites can be used as recognition elements, but only if their density and location are controlled.

\noindent\textit{Transferable rule.} Curvature, defects and edges create local chemical contrast in otherwise carbon-only lattices. \textit{Limit of the rule.} Enhanced reactivity can improve sensing, catalysis or functionalisation, but it can also reduce stability, broaden sample heterogeneity and make structural assignment more difficult.

\subsection{Applications of one-dimensional carbon systems}
\label{sec:applications}

The properties discussed above now allow applications to be examined as tests of the topology--curvature framework rather than as a separate catalogue. The discussion builds on representative work on nanotube and graphene electronics, chemical functionalisation, molecular sensing, nanofluidic transport, electrochemical capacitors, carbon electrocatalysis and mechanically active carbon assemblies,\cite{Schroeder2018CNTSensors,Franklin2012CNTScaling,Shulaker2013CNTComputer,Baughman2002CNTActuators,Tasis2006CNTChemistry,Chen1998SolutionCNT,Noy2012CarbonNanotubeTransport,Simon2008Supercapacitors,Stoller2008GrapheneSupercapacitor,Qu2010NDopedGrapheneORR} and Table~\ref{tab:applications} summarises, for each application area, the principal one-dimensional platform, the descriptors that control performance and the current evidence status. In electronics, the key requirement is a controllable band structure. Semiconducting CNTs enable field-effect transistors because a finite gap allows gate-controlled switching, while metallic CNTs and CNT bundles are attractive for interconnects because of their high current-carrying capability and resistance to electromigration. Room-temperature single-nanotube transistors, nanotube logic circuits and wafer-scale aligned nanotube arrays illustrate a progression from proof-of-principle devices to more integrated architectures.\cite{Tans1998CNTFET,Bachtold2001CNTLogic,Liu2020CNTArrays} Contemporary assessments of CNT transistors emphasise that the platform has evolved from single-molecule devices to aligned arrays and thin films, while still facing materials, processing, contact and reproducibility challenges.\cite{Franklin2022CNTTransistors} For interconnects, copper/CNT composites have been reviewed as lighter copper substitutes with promising electrical, thermal and mechanical performance, but with major remaining challenges in fabrication, industrialisation and achieving overall properties that consistently exceed copper.\cite{Sundaram2018CuCNT}

GNRs address a different electronic need: band-gap opening by width and edge control without changing elemental composition. Bottom-up synthesis provides the structural precision required to test this idea experimentally.\cite{Cai2010GNR} Zigzag and topologically engineered ribbons add the possibility of spin- and boundary-state functionality, but the pathway from on-surface demonstration to scalable devices remains less mature than for conventional semiconducting CNT arrays.\cite{Ruffieux2016ZGNR,Rizzo2018TopologicalBand} The application logic is therefore different: CNT electronics is already a wafer-scale processing problem, whereas GNR electronics is still largely a problem of structural precision and transfer.

In optoelectronics and spectroscopy, structure dependence is both a tool and an opportunity. Structure-assigned fluorescence and absorption provide a way to quantify CNT composition, while band-gap fluorescence from individual semiconducting CNTs established that selected structures can emit in the near-infrared once bundles and metallic-tube quenching are suppressed.\cite{OConnell2002Fluorescence,Bachilo2002OpticalCNT} For emerging topology-rich lattices, a near-term application may be metrology: if a predicted topology has a distinctive Raman, infrared or optical fingerprint, spectroscopy can accelerate validation even before device performance is optimised.

In sensing, the one-dimensional geometry is advantageous because every atom lies near the surface and the conductance path is exposed to the environment. The first nanotube chemical sensors demonstrated conductance changes upon gas exposure, but modern sensor design requires selective molecular recognition, controlled functionalisation and reproducible device architectures.\cite{Kong2000Sensors,Schroeder2018CNTSensors} This makes sensing a natural arena for topology--curvature design. Defects, dopants and pore edges can be harmful for high-mobility electronics but beneficial for adsorption-based sensing, provided that the active site is deliberately created rather than randomly accumulated.

In nanofluidics and membranes, the central function is selective transport. CNT pores are attractive because their inner walls are atomically smooth and hydrophobic, enabling high water and gas flow in carefully prepared membranes.\cite{Holt2006FastTransport,Secchi2016Slippage} Porous lattice-derived nanotubes could extend this idea by adding periodically placed windows, pore-neck selectivity or chemically addressable channels. This remains largely prospective: the key unresolved questions are whether such tubes can be synthesised with controlled diameter and length, whether their pores remain open after rolling, and whether membrane fabrication preserves the designed topology.

In energy storage, one-dimensional carbon lattices may act as conductive scaffolds, active storage media or ion-transport channels. CNT electrodes were reported early as high-power electrochemical capacitors because entangled nanotube mats provide open porosity and conductive networks.\cite{Niu1997CNTCapacitors} More broadly, carbon-based supercapacitors rely on the balance between accessible surface area, electronic conductivity, ion mobility and packing density. Porous tubes and graphyne-derived networks could increase ion access or reduce tortuosity, but they must also maintain conductivity and mechanical integrity under cycling. For batteries, the same descriptors appear with different weights: adsorption energy, diffusion barriers, volume change and chemical stability become central.

In electrocatalysis, curvature and heteroatom doping can convert a carbon scaffold into an active surface. Nitrogen-doped vertically aligned CNT arrays were reported as metal-free oxygen-reduction electrodes in alkaline fuel-cell conditions, with the nitrogen atoms modifying the charge density of neighbouring carbon sites.\cite{Gong2009NCNTORR} The broader lesson is not that every doped carbon nanotube is a good catalyst, but that electronic structure, defect topology, dopant configuration and mass transport must be optimised together. This point is especially important for claims about metal-free catalysis, where residual metal impurities, surface oxygen groups and uncontrolled defects can complicate the interpretation.

In nanoelectromechanical systems (NEMS), CNTs offer low mass, high stiffness and electrical readout. A tunable carbon-nanotube electromechanical oscillator demonstrated electrical actuation and detection of suspended nanotube vibration modes, with frequency tuning and force transduction.\cite{Sazonova2004CNTNEMS} Such systems connect mechanics and electronics at a scale where single charges, adsorbates or small forces can shift the mechanical response. Nanoscrolls and non-hexagonal tubes may eventually broaden this design space by adding sliding, bistability or topology-controlled compliance, but this is presently a design opportunity rather than an established technology.

\begin{table*}[!tp]
\caption{Application areas for one-dimensional carbon systems and the structural descriptors that most strongly control performance. The evidence column distinguishes mature experimental platforms from emerging or primarily theoretical topology-derived systems.}
\label{tab:applications}
\footnotesize
\begin{tabularx}{\textwidth}{p{0.17\textwidth}p{0.24\textwidth}p{0.31\textwidth}p{0.20\textwidth}}
\toprule
Application area & Principal one-dimensional platform & Key controlling descriptors & Evidence status and caveat \\
\midrule
Field-effect transistors and logic & Semiconducting CNTs; armchair GNRs & Band gap, chirality, width, edge topology, contact resistance, dielectric screening, array density & Strong experimental basis for CNTs and bottom-up GNRs; scalable integration remains challenging \\
Interconnects and thermal management & Metallic CNTs; CNT/Cu composites; aligned CNT films & Current density, contact resistance, tube alignment, packing density, thermal conductance, junction resistance & Promising but manufacturing and contact issues remain central \\
Spin and boundary-state devices & Zigzag or topologically engineered GNRs & Sublattice balance, edge precision, magnetic exchange, substrate coupling, topological junction design & Atomically precise model systems exist; device-level spin functionality remains less mature \\
Chemical and biological sensing & Semiconducting CNTs; functionalised CNT networks; prospective porous tubes & Surface exposure, defect density, receptor chemistry, charge transfer, humidity tolerance, recovery & Strong sensing demonstrations; selectivity and reproducibility are persistent issues \\
Nanofluidics and membranes & Aligned CNT pores; predicted porous tubes and scrolls & Diameter, entrance charge, wall smoothness, pore topology, hydrophobicity, slip length & Fast transport shown for CNT membranes; topology-derived porous tubes remain mostly conceptual \\
Supercapacitors and electrochemical storage & CNT mats, aligned CNTs, porous one-dimensional networks & Accessible surface, ion pathways, conductivity, pore-size distribution, packing density, mechanical integrity & Established CNT electrode literature; emerging lattices require synthesis and validation \\
Electrocatalysis & Doped/defective CNTs; curved carbon networks & Dopant type, curvature, defect topology, active-site stability, conductivity, residual-metal control & Demonstrated for doped CNTs; intrinsic roles of topology and curvature require careful controls \\
NEMS and force sensing & Suspended CNTs; possible scroll/tube variants & Mass, stiffness, tension, damping, electromechanical coupling, adsorption-induced frequency shift & Strong CNT demonstrations; topology-rich variants are prospective \\
\bottomrule
\end{tabularx}
\end{table*}

Beyond individual application areas, several compact design rules connect one-dimensional carbon topology to electronic and magnetic functionality. In armchair ribbons, width and termination control valley mixing, quantum confinement and the effective dimerisation of frontier states, thereby tuning band gaps and enabling end or junction states; the principal caveat is that edge disorder or an uncertain termination can invalidate the intended topological classification. Zigzag edge sequences instead support localised frontier states whose electron--electron interactions can drive spin polarisation, making spin chains, filters and magnetic transport channels conceivable, although metallic substrates and passivation may screen or quench these states. In an approximately bipartite $\pi$ network, sublattice imbalance---unequal numbers of $A$ and $B$ sites---provides a useful first indicator of local moments in idealised Hubbard-like descriptions, but Lieb-type counting can be altered by non-bipartite defects, charge transfer and finite-size effects. Non-Kekul\'e or otherwise frustrated motifs provide another route to incomplete $\pi$-electron pairing and hence to open-shell nanographenes or molecular spin centres; evidence for an isolated molecular radical, however, is not by itself evidence for an extended magnetic lattice. Finally, a heterojunction between ribbon segments belonging to distinct electronic topological classes can support localised junction states, superlattice bands or quantum-dot arrays, but such assignments require atomically precise synthesis together with spectroscopy of the actual junction geometry.

A second useful synthesis is to ask which properties are inherited, which are renormalised and which are created by the one-dimensional operation. Inherited properties include the parent network's dominant orbital connectivity, ring sequence and approximate pore topology. Renormalised properties include band gaps, elastic constants, phonon velocities, adsorption energies and optical transition energies; these usually change continuously with width, diameter, strain or environment. Created properties include edge states in ribbons, circumferential quantisation in tubes, interlayer galleries in scrolls and topological junction states in ribbon heterostructures. This distinction is practical. A proposed graphyne nanotube may inherit pores from its parent sheet, but its electronic gap and mechanical stiffness may be controlled by curvature-induced distortion of acetylenic linkers. A graphene nanoribbon may inherit the honeycomb network, but its most important frontier states may be produced by termination rather than by the two-dimensional sheet.

The same distinction helps to interpret applications. Nanoelectronic devices exploit quantisation, controlled gaps and high mobility, but they require structural uniformity over device length scales. Sensors exploit charge transfer, local binding and conductance modulation, but the most reactive sites are often also defect-sensitive and chemically unstable. Membranes and nanofluidic channels exploit smooth hydrophobic walls, confinement and high aspect ratio, but real samples include entrance barriers, tortuosity and defects. Supercapacitors and batteries benefit from accessible surface area and ion transport, but excessive porosity or functionalisation can reduce conductivity and mechanical integrity. Electrocatalysis benefits from active sites, curvature and heterogeneity, but the active carbon configuration must survive under operating potentials. These trade-offs show why a single ranking of carbon lattices by one property is rarely meaningful.

For one-dimensional systems, length scale also changes the relevant metric. At the atomic scale, a band gap, adsorption energy or phonon velocity may be well defined for an ideal unit cell. At the device scale, contact resistance, junction density, bundling, solvent access, domain boundaries and environmental doping can dominate. This is why CNT transistors, nanoribbon topological states and CNT membranes have developed along different validation pathways even though all are carbon-based one-dimensional systems. Each application should therefore be assessed at the level at which its controlling descriptor is still meaningful: chirality and diameter for CNT electronics; width and edge chemistry for GNRs; pore radius and surface chemistry for transport channels; curvature, defect density and dopant configuration for catalysis; and tension, mass and clamping for NEMS.

The inheritance--renormalisation--creation distinction also depends on the type of one-dimensional object. A nanotube largely inherits the parent lattice's ring sequence, circumferential pore pattern and orbital network, while curvature renormalises its band gap, strain distribution, radial stiffness and the adsorption asymmetry between inner and outer surfaces; the closure operation itself creates periodic circumferential quantisation, an Aharonov--Bohm response and a hollow internal channel. A nanoribbon retains the local bond graph, sublattice structure and any pore rows that survive the cut, but its gap, edge relaxation, magnetic coupling and phonon scattering are strongly width- and termination-dependent; physical edges additionally create valley mixing, edge/end states and termination-dependent electronic topology. A nanoscroll retains the chemistry and flexibility of the parent sheet and, where not blocked by overlap, its pore accessibility, while scrolling changes interlayer spacing, curvature distribution, gallery accessibility and charge redistribution; the open spiral boundary creates simultaneous exposed edges, internal galleries and spatially varying confinement. Molecular nanographenes inherit local ring topology and non-Kekul\'e or frustrated motifs, whereas finite size renormalises frontier-state splitting, aromaticity, adsorption and spin coupling and permits discrete molecular spin states to be studied with atomic precision. In amorphous one-dimensional membranes or tubes, the quantities most clearly inherited are statistical---ring distributions and density---while localisation, thermal scattering, fracture and adsorption become spatially heterogeneous; transport and mechanics must therefore be described with statistical rather than crystallographic descriptors.

\subsection{Application case studies: matching descriptors to functions}

The case studies below revisit the main application areas from a complementary angle, asking which descriptor limits performance rather than which material is used. Carbon nanotube field-effect transistors use the fact that a semiconducting tube can provide a narrow, high-aspect-ratio channel whose gap is set primarily by chirality and diameter, but their performance at scale depends on sorting, alignment, contact resistance and the elimination of metallic tubes.\cite{Tans1998CNTFET,Bachtold2001CNTLogic,Liu2020CNTArrays} Graphene nanoribbon electronics use a different descriptor: width and edge structure determine the gap and the character of frontier states. Bottom-up synthesis is therefore attractive not merely because it makes narrow ribbons, but because it encodes the electronic structure into the molecular precursor.\cite{Cai2010GNR,Ruffieux2016ZGNR}

Topological and magnetic GNR devices are even more descriptor-specific. In these systems, the desired function may be a junction state, end state or spin centre rather than a high-mobility channel. The relevant design variables are the terminating unit cell, ribbon width, sublattice imbalance, heterojunction sequence and coupling between localised states.\cite{Cao2017TopologicalPhases,Groening2018TopologicalQuantum,Mishra2019TopologicalFrustration,Song2025JanusGNR} This is a qualitatively different design problem from conventional semiconductor scaling. Disorder is not merely a mobility-reducing imperfection; it can change the topological class or quench a designed spin state.

Membrane, nanofluidic and molecular-transport applications highlight another descriptor set. Carbon nanotube membranes exploit smooth hydrophobic channels, high aspect ratio and low-friction transport, but experimentally measured fluxes also depend on entrance effects, tube alignment, open-end fraction, tube diameter distribution and defects in the supporting membrane.\cite{Holt2006FastTransport} A porous graphyne- or graphdiyne-derived one-dimensional system would add intrinsic lattice pores, but that would only be useful if the pores remain open under curvature, stacking, swelling and chemical exposure. The appropriate comparison is therefore not simply surface area, but continuous accessible pathways under operating conditions.

Energy-storage applications require a different balance. For supercapacitors, carbon nanotubes can provide conductive networks and accessible surfaces, but capacitance depends on electrolyte access, pore size distribution, quantum capacitance, packing density and contact resistance.\cite{Niu1997CNTCapacitors} For batteries and ion storage, high binding energy can be beneficial only if ion transport remains fast and structural deformation is reversible. For electrocatalysis, curved or doped carbon can create active sites, yet the relevant active configuration must be identified under reaction conditions. Nitrogen-doped carbon nanotubes, for example, have been reported as metal-free oxygen-reduction electrocatalysts, but the broader design principle is not ``nitrogen plus nanotube''; it is the coupling among dopant configuration, local curvature, conductivity and site stability.\cite{Gong2009NCNTORR}

Sensing and optoelectronic applications occupy a middle ground between electronic transport and chemistry. Carbon nanotube sensors exploit conductance changes caused by adsorption or charge transfer, making them sensitive but also vulnerable to humidity, contamination and non-specific binding.\cite{Kong2000Sensors} Photoluminescent single-wall nanotubes exploit one-dimensional excitonic transitions that are strongly diameter- and chirality-dependent.\cite{Bachilo2002OpticalCNT,OConnell2002Fluorescence} In both cases, the property of interest is not an intrinsic scalar of a generic nanotube. It is selected by structure, environment, bundling, dielectric screening and chemical functionalisation.

The common lesson is that one-dimensional carbon applications require a chain of descriptor preservation. A theoretical descriptor must survive synthesis; the synthesised structure must survive processing; the processed material must preserve the property inside a device or operating environment. If any link fails, the initial topology--curvature argument may remain scientifically valid but become technologically irrelevant.

Application claims become more convincing when the relevant structural descriptors are paired with the measurements that can falsify an over-simplified interpretation. For FETs and logic, chirality, diameter, band gap, band alignment, contact resistance and the metallic-tube fraction should be reported together with device statistics, contact analysis, on/off ratios, mobility and structural sorting; a single exceptional device is not evidence of scalable electronics. Topological GNR devices additionally require width, edge termination, unit-cell choice, junction geometry and sublattice pattern to be connected to bond-resolved imaging and STS or transport of the designed states, because an edge-localised state is not automatically a protected topological state. Spin and quantum proposals must relate sublattice imbalance, non-Kekul\'e motifs, magnetic coupling and substrate decoupling to spin-excitation spectroscopy, transport through spin states and many-body modelling rather than infer robust room-temperature device magnetism from molecular magnetism alone.

The same discipline applies to transport, electrochemistry and optical applications. Membranes and nanofluidic channels depend on channel diameter, pore continuity, entrance resistance, wall chemistry and defect density, which should be tested through flux/selectivity measurements, quantification of open channels and stability measurements so that macroscopic flux is not attributed solely to ideal inner-tube transport. Supercapacitors and batteries require accessible surface, pore distribution, conductivity, ion-solvation constraints and mechanical reversibility to be checked against rate capability, cycling stability, electrolyte-dependent capacitance and post-mortem structure; geometric area is not synonymous with electrochemically usable area. Electrocatalytic claims should identify dopant type, curvature, local charge density, conductivity and active-site durability and be supported by operando or post-operando characterisation, turnover metrics and control catalysts, avoiding assignment of activity to a named material without identifying the active site. Sensors require adsorption selectivity, charge-transfer pathways, recovery and environmental stability to be tested through calibration, selectivity panels, cycling, humidity controls and device-to-device statistics, because sensitivity and selectivity are distinct metrics. Optoelectronics similarly demands explicit control of chirality, exciton energy, dielectric environment, bundling and defect emission, with absorption/photoluminescence maps and species-specific assignment before optical transitions from different tubes or dielectric environments are compared.

\subsection{Cross-property trade-offs}

The same descriptor often improves one property while degrading another. Curvature can open or modify electronic gaps, increase chemical reactivity and enable radial confinement, but excessive curvature can destabilise small tubes, enhance unwanted functionalisation or increase scattering. Porosity increases molecular accessibility and reduces mass, but it also lowers the number of load-bearing bonds and usually reduces thermal conductivity. Edges are essential for nanoribbon band-gap and spin physics, yet they introduce chemical sensitivity and require atomic precision. Defects can create catalytic or sensing sites, but they disrupt electrical and thermal transport when uncontrolled.

These trade-offs are especially important for emerging lattice-derived one-dimensional systems. A graphyne-based tube may offer lower density and intrinsic pores, but its acetylenic linkages may change stiffness, reactivity and thermal stability. A graphenylene nanotube may combine periodic pores with a semiconducting electronic structure, but the same pores introduce non-uniform curvature after rolling. A Haeckelite tube may use non-hexagonal topology to generate curvature or unusual shapes, but the ring pattern can produce strain localisation and complex reconstruction pathways. A nanoscroll may combine accessible surfaces with internal confinement, but its open geometry introduces friction, registry and solvent-dependent stability. The most useful material will therefore rarely be the one that maximises a single descriptor.

A practical design strategy should begin by identifying the application-limiting process. For a transistor, the priorities are gap control, contact resistance and electrostatic integrity. For a sensor, they are selectivity, response, recovery and stability. For a membrane, they are flux, selectivity, fouling resistance and processability. For a supercapacitor, they are accessible surface area, ion mobility, electronic conductivity and packing density. For a catalyst, they are active-site identity, turnover, conductivity and durability.
For an elastocaloric cooling device, they are the magnitude of the elastocaloric effect, the mechanical work input, the maximum reversible elastic strain, cycling stability and thermal coupling to the heat-transfer medium. Topology and curvature matter because they tune these processes simultaneously; they should not be invoked as isolated descriptors.

The trade-off problem can be represented as a multi-objective optimisation rather than a single ranking. If \(P_j\) are the application-relevant performance metrics and \(d_i\) are the structural descriptors, then a useful materials map should seek Pareto-optimal regions in
\begin{equation}
  \{P_j\}=\mathcal{F}\left(\{d_i\},\,\mathrm{synthesis},\,\mathrm{environment},\,\mathrm{defects}\right),
\end{equation}
rather than a single maximum value of stiffness, conductivity, capacitance or adsorption energy. This framing prevents isolated record values from being mistaken for transferable design rules.

The central conclusion of this section is therefore conditional rather than absolute. One-dimensional carbon lattices are powerful because the same atomic framework can act as a mechanical element, electronic channel, optical emitter, molecular pore or catalytic scaffold. Their weakness is the same coupling: changing the structure to improve one function almost always perturbs the others. The next stage of the field should move from reporting isolated properties of ideal structures to constructing multi-objective maps that connect topology, curvature, synthesis pathway, experimental evidence and application-specific failure modes. Building such maps, however, presupposes that the structures being compared have been correctly identified, which is the subject of Section~\ref{sec:prediction-synthesis-validation}.

\section{Prediction, synthesis, characterisation and validation}
\label{sec:prediction-synthesis-validation}

The previous sections treated topology and curvature as design variables. This section asks a stricter question: how can a proposed carbon lattice be moved from a drawing or optimised geometry to an experimentally defensible material? For planar carbon lattices and their one-dimensional descendants, this question cannot be answered by computation alone, by synthesis alone, or by a single spectrum alone. A reliable assignment requires a closed loop in which theory proposes structures and observables, synthesis tests plausible pathways, and characterisation rules out competing explanations.

The need for this loop is particularly acute in carbon. Many distinct networks can have the same composition, similar projected densities in microscopy and related broad Raman features. Conversely, small changes in ring topology, edge termination, curvature, registry or residual chemistry can produce large changes in electronic structure and reactivity. We therefore distinguish three levels of evidence. A structure is \emph{predicted} when it is a local minimum or a low-energy candidate in a chosen model. It is \emph{synthetically plausible} when a chemically reasonable pathway and competing products have been considered. It is \emph{experimentally validated} only when local structure, ensemble composition and functional observables are mutually consistent. This hierarchy is not bureaucratic; it is the practical safeguard that prevents visually attractive carbon networks from being overinterpreted, and it maps directly onto the evidence classes of Section~\ref{sec:scope}.

The argument below is deliberately methodological, because a review is most useful when it provides transferable judgement rather than a list of examples. For emerging carbon lattices, this means asking not only whether a structure can be drawn, relaxed or imaged, but also what evidence would convince a reader that the intended connectivity has really been made at the relevant length scale. In that sense, prediction, synthesis and characterisation are not separate stages of the field but different projections of the same inverse problem: identifying a carbon network from incomplete information.

\begin{figure*}[!tp]
    \centering
    \includegraphics[width=1\linewidth]{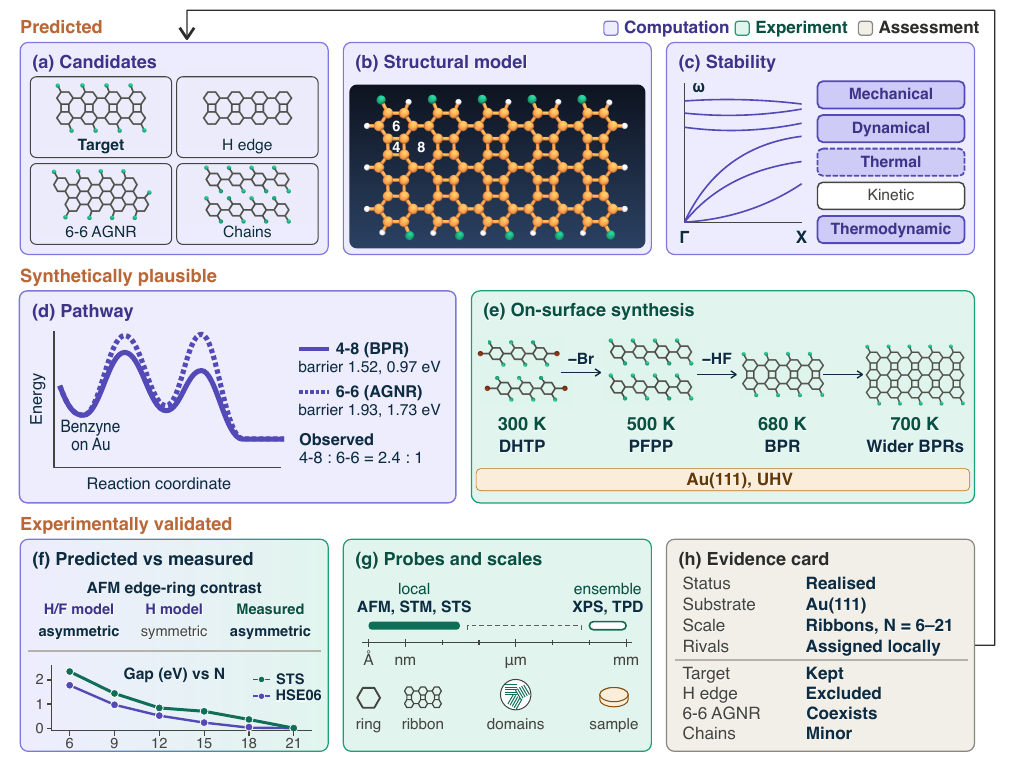}
    \caption{Prediction-to-validation workflow, illustrated with biphenylene ribbons (BPRs) grown on Au(111).\cite{Fan2021Biphenylene} Rows correspond to evidence levels; frame colours denote computation, experiment and assessment. (a) Hypothesis set: the target BPR with alternating H/F edges and alternatives arising from the same precursor chemistry. (b) Structural model of a 9-BPR (C, copper; F, teal; H, white). (c) Stability qualifiers with a schematic phonon dispersion; highlighted rungs have been reported for the free-standing biphenylene network (dashed: AIMD snapshots only, simulation length not reported),\cite{Luo2021, Bafekry2022, Shen2022} none for the ribbons. (d) Energy profiles (to scale) from the chemisorbed benzyne intermediate on Au(111): both paths lead to products of equal energy, but four-membered ring formation has lower barriers.\cite{Niu2023} (e) Debrominative coupling of DHTP into PFPP chains, followed by inter-chain HF elimination into BPRs, which widen on further annealing.\cite{Fan2021Biphenylene} (f) Only the H/F model reproduces the measured AFM edge contrast; calculated (HSE06) and measured (STS) gaps follow the same trend with ribbon width $N$, the number of carbon atoms across the ribbon (data extracted from Fig.~4 of ref.~\citenum{Fan2021Biphenylene}). (g) Length scales covered by local probes and by ensemble probes (open bar), which average over the whole sample; the dashed line marks the intermediate range. (h) Evidence statement and verdict for each candidate; excluded candidates feed back into (a). F is teal, Br (in e) red-brown and H omitted in (a) and (e). Models are illustrative and not optimised.}
    \label{fig:prediction-validation}
\end{figure*}

Fig.~\ref{fig:prediction-validation} makes this inverse problem concrete for one of the best-documented non-hexagonal systems, biphenylene ribbons grown on Au(111).\cite{Fan2021Biphenylene} Its three rows follow the three evidence levels defined above. At the predicted level, the target ribbon is considered together with alternatives generated by the same precursor chemistry (panel a), and the stability hierarchy shows that several stability qualifiers have been reported for the free-standing biphenylene network but none for the ribbons themselves (panel c).\cite{Luo2021,Bafekry2022,Shen2022} At the synthetically plausible level, calculated reaction profiles indicate that the formation of four-membered rings is kinetically favoured over the competing six-membered-ring pathway (panel d),\cite{Niu2023} consistent with the observed on-surface reaction sequence (panel e). At the experimentally validated level, only the model with alternating H/F edges reproduces the measured AFM edge contrast, and the calculated and measured gaps follow the same trend with ribbon width (panel f). The resulting evidence card (panel h) is instructive precisely because it is qualified: the target is realised locally, on a specific substrate and over a specific range of widths, while a competing armchair ribbon coexists and chain-like by-products are present in minor amounts. Even a landmark realisation is therefore validated at a stated scale and in a stated environment, not in general.

\subsection{Computational prediction and stability hierarchy}

Computational screening of carbon lattices usually begins with an atomistic graph: atoms are connected into rings, pores, edges and one-dimensional motifs, then embedded in a geometry and relaxed. This graph-to-geometry step is not trivial. A chemically reasonable graph may relax to a different topology, reconstruct into a lower-energy phase, buckle out of plane, break an acetylenic linkage, close a pore, or become dynamically unstable. The most useful computational output is therefore not the relaxed energy alone but the full stability hierarchy, which begins with the energy per atom relative to a specified carbon reference,
\begin{equation}
  E_{\mathrm{rel}} = \frac{E_{\mathrm{candidate}}-N\mu_{\mathrm{C}}^{\mathrm{ref}}}{N},
\end{equation}
where \(E_{\mathrm{candidate}}\) is the total energy of the candidate containing \(N\) carbon atoms and \(\mu_{\mathrm{C}}^{\mathrm{ref}}\) is a specified carbon reference, such as graphene, graphite or another competing phase. For a single-element system this quantity is not a conventional multicomponent convex-hull distance, but it is still a useful way to rank candidates provided the reference is stated. A low value of \(E_{\mathrm{rel}}\) indicates thermodynamic competitiveness; it does not prove synthesisability.

A minimum prediction package should include at least four tests. First, geometry optimisation must preserve the intended bonding topology. Second, the force-constant matrix should be checked for imaginary phonon modes:
\begin{equation}
  \sum_{j\beta}D_{i\alpha,j\beta}(\mathbf{q})e_{j\beta}^{(s)}(\mathbf{q})
  = \omega_s^2(\mathbf{q}) e_{i\alpha}^{(s)}(\mathbf{q}),
\end{equation}
where \(D\) is the dynamical matrix and \(\omega_s\) is the phonon frequency of branch \(s\). Third, finite-temperature molecular dynamics should test whether thermal motion induces bond rotation, Stone--Wales transformations, chain cleavage, pore collapse, edge reconstruction or scroll/tube distortion. Fourth, the candidate should be compared with likely alternative products generated by the same precursor chemistry or growth environment.

The timescale limitation of molecular dynamics must be stated explicitly. A trajectory that remains intact for tens of picoseconds or a few nanoseconds at a chosen temperature demonstrates persistence on that timescale only. It does not exclude slower reconstructions. When a transformation is activated, the relevant timescale is approximately
\begin{equation}
  \tau^{-1}\simeq \nu_0\exp\left(-\frac{E_{\mathrm{a}}}{k_{\mathrm{B}}T}\right),
\end{equation}
where \(E_{\mathrm{a}}\) is an activation barrier and \(\nu_0\) is an attempt frequency. The equation is simple, but its implication is important: two structures with similar cohesive energies can have very different experimental lifetimes if their reconstruction barriers differ. For carbon lattices, kinetic persistence is often more relevant than absolute thermodynamic stability, because metastable carbon phases may be accessible when bond rearrangement is slow.

Graphyne and graphdiyne families illustrate both the power and the limitation of prediction. The early graphyne proposal established that mixed \(sp/sp^2\) carbon networks could be chemically meaningful targets rather than arbitrary drawings.\cite{Baughman1987Structure} Later first-principles calculations showed that several graphynes can host Dirac cones, including cases in which the cones are direction-dependent or occur without graphene's hexagonal symmetry.\cite{Malko2012Graphynes} These calculations are valuable because they identify physical mechanisms and design principles. They do not, by themselves, establish that the corresponding single-layer material has been synthesised with the assumed long-range order.

For this reason, high-throughput searches for new lattices should report more than a ranked list of energies and band gaps. They should include ring statistics, density, strain energy, bond-length distributions, bond-angle distributions, phonon spectra, finite-temperature trajectories, defect formation energies and simulated experimental signatures. In topology-rich carbon, the descriptor set should also include quantities that connect directly to the physics developed in Section~\ref{sec:physical-foundations}: curvature radius, pyramidalisation angle, \(p_z\)-orbital misalignment, edge type, valley-mixing boundary conditions, pore-neck size and the density of non-hexagonal rings.

Machine-learning interatomic potentials are increasingly important for this task because they can bridge the gap between short, high-accuracy electronic-structure calculations and the large cells or long trajectories needed to study amorphisation, reconstruction, fracture and finite-temperature stability. The GAP-20 potential, for example, was trained and tested across crystalline, amorphous, surface and defect-containing carbon structures, including formation energies and phonon dispersions of numerous allotropes.\cite{Rowe2020GAP20} Such models can greatly expand the scale of screening, but they should not be treated as black-box arbiters of stability. Comparative assessments of carbon potentials show that force fields and machine-learning models can differ significantly in their treatment of defect energies, van der Waals interactions, thermal stability and mechanical response.\cite{Qian2021CarbonPotentials,Cristiano2025JPCC} The relevant question is therefore not whether a model is modern, but whether its training domain contains the local environments being tested: acetylenic chains, high curvature, charged or radical edges, dangling bonds, adsorbates and substrates.

The transferability issue is most severe when the intended application involves bond making or breaking. A model trained primarily on relaxed crystalline structures may describe small vibrations accurately but fail during fracture, cross-linking or edge reconstruction. A model trained on amorphous carbon may capture coordination changes but distort the energetics of specific ordered phases. A universal model trained across many elements may provide useful initial geometries, but it should still be benchmarked against carbon-specific reference calculations before being used to rank subtle topological isomers. The standard should be simple: every machine-learning prediction that underpins a strong conclusion should be accompanied by a small but representative out-of-sample validation set.

\noindent\textit{Practical rule.} A predicted carbon lattice should be called stable only with the qualifier attached: mechanically stable under a chosen model, dynamically stable within harmonic phonons, thermally persistent over a stated time and temperature window, kinetically protected by a stated barrier, or thermodynamically competitive with a specified reference. The unqualified word ``stable'' is too ambiguous for this field.

\subsection{Electronic, optical and transport modelling}

The appropriate electronic-structure model depends on the question. Tight-binding and Dirac Hamiltonians are the clearest tools for explaining trends that arise from topology, boundary conditions and curvature. They show why rolling graphene produces quantised subbands, why armchair and zigzag edges behave differently, and why non-hexagonal rings can introduce localised or dispersive states. Their limitation is that they usually require fitted parameters and are sensitive to the choice of hopping model when bonds become inequivalent, distorted or chemically modified.

Density-functional theory (DFT) provides a more transferable atomistic description of bonding, relaxation, charge redistribution and total energies. It is therefore the standard starting point for comparing candidate lattices, defect structures and adsorption sites. However, semi-local exchange--correlation functionals are not designed to give quantitatively reliable quasiparticle gaps or exciton binding energies. For one-dimensional systems, this caveat is severe because reduced screening strengthens electron--electron and electron--hole interactions. Optical spectra of semiconducting nanotubes cannot be interpreted as simple independent-particle transitions: two-photon experiments demonstrated that optical resonances are excitonic and reported binding energies of about 400~meV for semiconducting single-walled nanotubes with diameters near 0.8~nm.\cite{Wang2005CNTExcitons}

A modelling hierarchy is therefore useful. Zone folding and Dirac theory explain the origin of subbands. Tight binding explores large cells, disorder and boundary conditions. DFT treats relaxation, bonding and charge transfer. Hybrid functionals, \(GW\) calculations and Bethe--Salpeter equation approaches are needed when the quantitative position of electronic and optical transitions is central. For devices, the Landauer formula provides the conceptual bridge from band structure to coherent conductance,
\begin{equation}
  G(E_F)=\frac{2e^2}{h}T(E_F),
\end{equation}
where \(T(E_F)\) is the transmission at the Fermi level. More realistic contacts, finite bias, disorder and electrostatic gating usually require non-equilibrium Green's function calculations, often coupled to DFT or tight-binding Hamiltonians. Reviews of nanotube transport have emphasised that curvature, tube--tube interactions, defects, impurities and inelastic scattering all move real devices beyond the simplest band-folding picture.\cite{Charlier2007CNTReview}

The same logic applies to topological electronic states. A ribbon or lattice can have a non-trivial real-space arrangement of rings without being an electronic topological phase. Conversely, a quasi-one-dimensional ribbon can host symmetry-protected end or interface states even if its carbon skeleton is made only from hexagons. Modelling must therefore identify the protecting symmetry, the invariant, the boundary or junction at which a state appears, and the perturbations that would destroy it. Atomically precise graphene-nanoribbon superlattices provide a useful benchmark because their electronic topology can be designed through the width, edge shape and terminating unit cell, then tested by scanning tunnelling spectroscopy and first-principles calculations.\cite{Rizzo2018TopologicalBand}

For validation, the decisive step is to simulate the observable measured experimentally, not only the property of theoretical interest. A calculated band structure is not directly an STM image; a density of states is not a transport curve; a normal-mode calculation is not a Raman spectrum unless resonance, selection rules and broadening are treated at the needed level. Likewise, the relaxed structure should be used to compute simulated diffraction, STM, AFM, Raman, IR, EELS or XPS signatures whenever these experiments are invoked to support a structural assignment. The goal is to replace qualitative resemblance with a direct comparison between candidate structures and measured observables. Raman spectroscopy illustrates why this matters: its use as a structural fingerprint of graphitic carbon, graphene and nanotubes rests on a well-developed theoretical and methodological foundation that relates band positions, intensities and line shapes to disorder, layer number, doping and diameter.\cite{Tuinstra1970RamanGraphite,Ferrari2006RamanGraphene,Ferrari2013RamanReview,Malard2009RamanGraphene,Jorio2003RamanCNT} Comparable foundations are still being built for most emerging carbon lattices.

\subsection{Synthesis routes and pathway awareness}

Synthesis determines which region of topology space is actually reachable. Top-down approaches begin with an existing carbon material and modify it by patterning, irradiation, etching, unzipping, strain, heat treatment or chemical functionalisation. These approaches are attractive because they can start from scalable materials, but they usually struggle to impose atomic precision over ring sequences and edge structures. They are therefore well matched to amorphous networks, vacancy-patterned sheets, nanoribbons produced by unzipping, nanoporous membranes and defect-engineered graphene. They are less suitable when the target requires a perfectly periodic arrangement of several different ring sizes.

Chemical vapour deposition illustrates the gap between ideal and real carbon growth. CVD is a scalable route to graphene, and it has enabled large-area films, but real CVD graphene commonly contains grain boundaries, wrinkles, contamination and transfer-related disorder.\cite{Lin2018CVDGraphene} From the perspective of this Review, these imperfections are not incidental: they are topological and geometrical features that affect transport, mechanics, Raman spectra and reactivity. A synthesis route that produces large area but uncontrolled grain structure is scientifically different from a route that produces small domains with atomically controlled connectivity.

Bottom-up on-surface synthesis attacks a complementary problem: it sacrifices immediate scalability in order to gain atomic precision. The surface-assisted polymerisation and cyclodehydrogenation strategy demonstrated that precursor design can define the width, topology and edge periphery of graphene nanoribbons.\cite{Cai2010GNR} Subsequent work extended this principle to zigzag-edged graphene nanoribbons and other edge topologies, enabling direct tests of electronic states that are inaccessible in lithographically rough ribbons.\cite{Ruffieux2016ZGNR} The key lesson for planar carbon lattices is that precursor chemistry can encode topology. The key limitation is that the product may be short, substrate-bound, metal-screened or difficult to transfer without altering its structure.

The chemical design of graphdiyne and related acetylenic networks provides a second bottom-up route. Researchers produced graphdiyne films on copper by cross-coupling hexaethynylbenzene, showing that molecular precursors can form an extended mixed \(sp/sp^2\) carbon film.\cite{Li2010Architecture} More recent work on multilayer \(\gamma\)-graphyne used crystallisation-assisted irreversible cross-coupling polymerisation and reported a small direct band gap together with structural information from several complementary techniques.\cite{Desyatkin2022GammaGraphyne} These examples are important milestones, but they also show the central difficulty: irreversible carbon--carbon bond formation provides robust covalent networks, yet it also reduces error correction. Defect control, layer control and long-range registry therefore become the central synthesis problems.

The relation between pathway and product can be written schematically as a competition among reaction channels,
\begin{equation}
  P_i \propto \exp\left[-\frac{\Delta G_i^{\ddagger}}{k_{\mathrm{B}}T}\right] \times A_i,
\end{equation}
where \(P_i\) is the probability of product channel \(i\), \(\Delta G_i^{\ddagger}\) is an effective activation free energy and \(A_i\) represents precursor availability, orientation, surface registry, diffusion and local concentration. This expression is not intended as a complete kinetic model; it simply emphasises that a low final energy is not enough: a lattice that is energetically favourable may not form if the pathway to it is blocked, while a metastable network may form if the precursor and surface steer the system into that basin.

Substrates play several roles at once. They catalyse bond formation, constrain diffusion, impose registry, screen charges, stabilise radicals, donate or withdraw electron density, and sometimes become part of the material's structural definition. The biphenylene network, for example, was grown by an on-surface route and characterised by scanning probe methods as an ultraflat nonbenzenoid carbon allotrope with periodically arranged four-, six- and eight-membered rings.\cite{Fan2021Biphenylene} This is a strong experimental realisation of a specific topology, but the material as measured is not simply a free-standing sheet in vacuum. Its synthesis and electronic character depend on the surface environment. The same caution applies broadly to on-surface nanoribbons and finite molecular networks.

Fullerene-derived monolayers show another kind of pathway awareness. The product inherits local cage curvature and molecular connectivity rather than arising from a flat graphene-like precursor. Monolayer polymeric \(\mathrm{C}_{60}\) was produced through an interlayer bonding cleavage strategy and exhibits a regular topology distinct from conventional two-dimensional materials.\cite{Hou2022Fullerene} Here, the precursor already contains curvature, and the synthesis problem is not to bend a sheet but to connect molecular units in a controlled plane. This distinction matters because the resulting electronic and vibrational properties depend on both intermolecular bonding and the inherited curvature of the cages.

For one-dimensional descendants, pathway awareness is even more restrictive. A nanotube derived from a hypothetical parent sheet can be generated computationally by rolling a lattice vector, but synthesis requires direct tubular growth, templated assembly, molecular macrocycles, controlled ribbon closure, or precursor transformation. A nanoribbon can be cut in a model, but experimental ribbons require edge control and passivation. A nanoscroll can be obtained by rolling or exfoliation processes, but its overlap, interlayer distance and open boundary are history-dependent. Thus, the 2D-to-1D mapping used in Sections~\ref{sec:physical-foundations} and \ref{sec:lattice-families} is a structural design map, not a guarantee of a synthetic route.

\subsection{Characterisation and structural assignment}

Characterisation is best planned as a set of complementary constraints rather than as a list of instruments. Scanning tunnelling microscopy (STM) is sensitive to electronic states and can resolve surface periodicity, defects and edge states. Non-contact atomic force microscopy (nc-AFM), particularly with functionalised tips, provides more direct access to the chemical skeleton of molecules and on-surface products. The landmark demonstration of molecular chemical-structure imaging by AFM used short-range chemical forces and CO-tip functionalisation, with DFT supporting the interpretation of atomic contrast.\cite{Gross2009AFM} This capability explains why nc-AFM has become central to the validation of on-surface carbon networks and nanoribbons.

Even nc-AFM must be interpreted carefully. CO-tip images are not photographs of bonds; they are force maps affected by Pauli repulsion, tip relaxation, adsorption height, local charge and imaging distance. The same technique can discriminate bond-order contrast in favourable molecular systems,\cite{Gross2012BondOrder} but such contrast should not be transferred uncritically to extended, buckled, charged or strongly substrate-coupled carbon networks. For an emerging lattice, the strongest practice is to simulate the image for the proposed structure and for plausible alternatives, then compare the whole contrast pattern rather than a single apparent bond.

Transmission electron microscopy (TEM), scanning TEM and electron diffraction provide complementary information on lattice order, grain size, defects and amorphous networks. Their strength is that they can probe extended areas and internal disorder; their limitation is that electron beams can modify delicate carbon structures. Diffraction can distinguish long-range periodicity from local motifs, but it often averages over domains, orientations and layer stacking. For porous or partially ordered carbon lattices, this averaging can hide the very heterogeneity that controls properties. This is why monolayer amorphous carbon required a combination of atomic-resolution imaging, Raman spectroscopy, X-ray spectroscopy and modelling to establish a structure that is topologically distinct from disordered graphene.\cite{Toh2020Synthesis}

Spectroscopies provide another set of constraints. Raman spectroscopy is particularly valuable for \(sp^2\) carbon because the D, G, 2D and radial-breathing-related features carry information about bonding, defects, layer number, strain, doping and nanotube diameter. It is also useful for distinguishing graphene-like and nanotube-like systems, although interpreting disorder and edge features requires care.\cite{Dresselhaus2010Raman} Infrared spectroscopy can detect functional groups and acetylenic linkages. X-ray photoelectron spectroscopy probes elemental composition and bonding environments. Electron energy-loss spectroscopy can separate \(\pi^*\) and \(\sigma^*\) features and reveal changes in hybridisation. Solid-state NMR is slower and less local, but it can provide powerful ensemble-level information on carbon bonding environments where sufficient material is available.

Electronic and optical measurements are indispensable, but they should not serve as structural proof on their own. A transport gap can arise from quantum confinement, disorder, substrate-induced charging, Coulomb blockade, contact barriers or chemical functionalisation. A Raman D band can indicate edges, vacancies, finite domain size or chemical defects. A photoluminescence peak can identify a semiconducting nanotube species only when the sample preparation, environment and spectral assignment are understood. Structure-assigned optical spectra of nanotubes are a strong example of how spectroscopy becomes powerful when combined with independent structural assignment: fluorescence and resonance Raman data were used to map transitions to more than 30 semiconducting \((n,m)\) species.\cite{Bachilo2002OpticalCNT}

For planar carbon lattices, the same philosophy should guide the use of transport and optical spectra. A measured band gap is a functional observable, not a unique structural fingerprint. A metallic signal from a substrate-supported lattice may reflect intrinsic bands, substrate hybridisation, charge transfer, domain boundaries or percolation through minority phases. Conversely, insulating behaviour can be produced by disorder, finite domains or barriers between otherwise conducting regions. This is why atomically resolved local probes and ensemble probes must be used together. Local images establish what exists in favourable regions; ensemble measurements establish how much of the sample actually has that structure.

\begin{figure*}[!tp]
    \centering
    \includegraphics[width=1\linewidth]{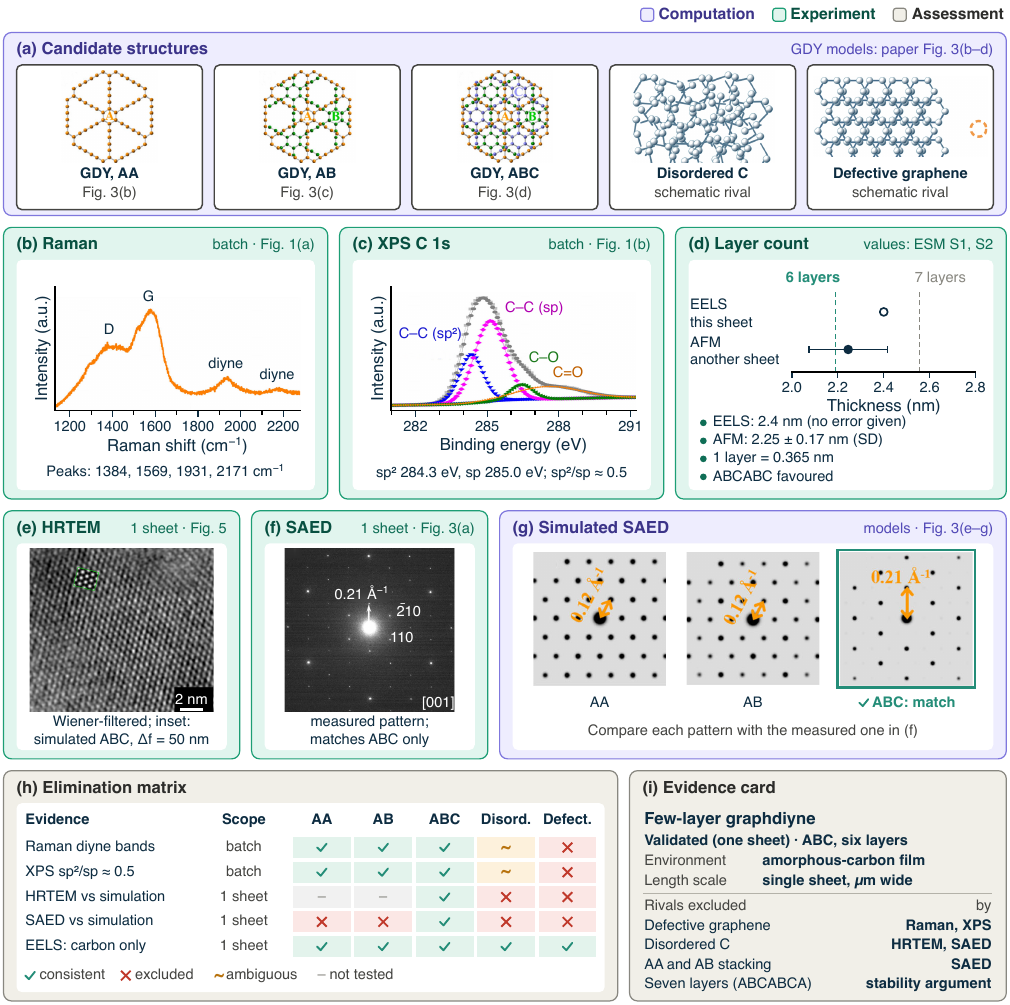}
    \caption{Multimodal fingerprinting and structural assignment by exclusion, illustrated for a few-layer graphdiyne (GDY) sheet. (a) Candidate models: GDY with AA, AB and ABC stacking, and two schematic rivals, a disordered carbon network and defective graphene without diyne linkers. (b) Batch Raman spectrum showing the D and G bands (1384 and 1569~cm$^{-1}$) and two diyne bands (1931 and 2171~cm$^{-1}$) characteristic of mixed $sp$/$sp^2$ bonding. (c) Batch C~1s XPS spectrum, fitted with $sp^2$ (284.3~eV) and $sp$ (285.0~eV) components ($sp^2/sp\approx 0.5$) and minor C--O and C=O components. (d) Sheet thickness from EELS on the sheet shown in (e) (2.4~nm; no uncertainty reported) and from AFM on another sheet (2.25~$\pm$~0.17~nm, mean $\pm$ s.d. of six height profiles). Dashed lines mark the thickness of six and seven ABC layers (0.365~nm per layer). (e) Wiener-filtered HRTEM image of the sheet; inset, simulated image of six-layer ABC GDY ($\Delta f = 50$~nm). (f) Measured Experimental selected-area electron diffraction (SAED) pattern of the sheet along [001] and (g) patterns simulated for AA, AB and ABC stacking; only the ABC model matches the experiment. (h) Elimination matrix: each observation is marked as consistent, excluded, ambiguous or not tested for every candidate, with its scope (batch or single sheet). Batch Raman and XPS data cannot distinguish the stacking variants, whereas single-sheet imaging and diffraction can. (i) Resulting evidence card: the assignment and its scope, the environment, the length scale and the observation that excludes each rival, including the seven-layer alternative. Labels at the top right of each panel give the scope and the source figure in ref.~\citenum{Li2018SixLayerGDY}; frame colours mark computation, experiment and assessment, as in Fig.~\ref{fig:prediction-validation}. GDY models in (a), spectra in (b, c) and images in (e--g) adapted from C.~Li \textit{et al.}, Direct imaging and determination of the crystal structure of six-layered graphdiyne, \href{https://link.springer.com/journal/12274}{\textit{Nano Res.}}, \textbf{2018}, \textit{11}, 1714--1721 (ref.~\citenum{Li2018SixLayerGDY}), with permission from Springer Nature; values in (d) from the same reference.}
    \label{fig:fingerprint}
\end{figure*}

Fig.~\ref{fig:fingerprint} illustrates this division of labour for a few-layer graphdiyne sheet, using the structural and spectroscopic data reported by Li \textit{et al.}\cite{Li2018SixLayerGDY} Batch-level Raman and XPS spectra (panels b and c) establish the presence of diyne linkages and the expected ratio of $sp^2$ to $sp$ carbon, and therefore exclude defective graphene, but they cannot discriminate between stacking variants. That discrimination comes only from single-sheet measurements: HRTEM images and the experimental electron-diffraction pattern (panels e and f), compared with patterns simulated for the AA, AB and ABC stackings (panel g), favour ABC stacking and exclude a disordered carbon network. The elimination matrix in panel (h) records, for every candidate, whether each observable is consistent, excluded, ambiguous or untested, together with the scope (batch or single sheet) of the evidence. The resulting assignment (panel i) is correspondingly specific: a six-layer, ABC-stacked graphdiyne sheet on an amorphous-carbon support, validated at the single-sheet, micrometre scale. No single technique in this example could have supported the assignment on its own.

A particularly strong strategy is to design the calculation around the experimental observables before synthesis or measurement begins. For a proposed on-surface lattice, simulated STM and nc-AFM images should be generated for the target structure and for likely incomplete-coupling products. For an acetylenic film, predicted Raman, infrared and XPS signatures should be compared with those of terminal alkynes, oxidised fragments and multilayer variants. For a nanoribbon heterojunction, calculated local density of states maps should indicate where topological end or junction states should appear and how they should change with length. For a nanotube or scroll, simulated radial breathing modes, diffraction features, adsorption profiles or transport channels should be tied to diameter, chirality and wall structure. Such predictions turn theory from post hoc explanation into a falsifiable partner of synthesis.

This approach also prevents a common overinterpretation of agreement. Matching a single spectral peak or a single apparent pore size is not enough when several chemically plausible structures can produce similar features. The correct standard is differential: does the proposed topology explain more independent observables than the alternatives? Does it explain both the presence and absence of key features? Does it predict how the signal should change with excitation energy, bias voltage, isotope substitution, strain, temperature or chemical treatment? These questions are more demanding than a conventional structure--property calculation, but they are essential for carbon lattices because the energy landscape contains many near-neighbour structures with similar composition and different connectivity.

The validation strategy should also be matched to the type of claim being made. A claim of a new periodic planar lattice requires, at minimum, a resolved local bond graph together with ensemble evidence for order; defective graphene, finite molecular islands, multilayer stacking and partial coupling must be tested as alternatives, ideally by comparing measured data with simulated nc-AFM/STM images, diffraction, Raman or IR spectra and the electronic density of states. For a graphdiyne- or graphyne-like network, evidence for acetylenic bonding must be accompanied by evidence for extended connectivity, because terminal alkynes, oxidised fragments, amorphous carbon and multilayer disorder can reproduce subsets of the expected signatures; useful computed discriminants include vibrational spectra, XPS chemical shifts, pore-resolved images and the electronic gap. A proposed non-hexagonal $sp^2$ network similarly requires both ring-level structural information and evidence for a periodic motif, with vacancy reconstruction, grain boundaries and substrate-induced distortions treated explicitly as competing explanations and tested through bond-resolved imaging, simulated STM, phonons and strain maps. A topological nanoribbon state should be spatially localised where the model predicts an edge, end, or junction state and should be distinguished from an ordinary defect state, impurity, substrate resonance, or charging artefact by LDOS maps, length dependence, junction spectra, and consistent tight-binding/topological invariant analysis. Claims of curvature-programmed chemistry require a reproducible, site-specific adsorption or functionalisation trend and controls against defect chemistry, dopants, solvent, or electrode effects; adsorption energies, charge transfer, activation barriers, and pyramidalisation maps are natural theoretical observables. Finally, a functional transport channel should show a systematic diameter- or pore-dependent response and must be distinguished from cracks, intertube gaps, entrance resistance and contamination using diffusion profiles, free-energy barriers and appropriate conductance or channel-flow models.

\subsection{Falsification-oriented workflows for proposed lattices}

The examples above point to a general principle. A mature validation workflow should not only ask whether the proposed structure is compatible with the data; it should also ask which plausible alternatives are excluded. This distinction matters for carbon, where many networks share broad Raman bands, similar $sp^2$ signatures, comparable lattice spacings, or closely related scanning-probe contrast. A graphdiyne-like film, a disordered acetylenic carbon, a defective graphene derivative and a multilayer molecular assembly may all contain conjugated carbon and triple-bond signatures, yet correspond to very different atomic topologies. Likewise, a non-hexagonal surface network may appear locally convincing while lacking long-range order or free-standing stability.

The first step is therefore to generate a set of hypotheses rather than a single favourite structure. For a reported lattice, the set should include the ideal target, likely defect variants, plausible substrate-stabilised reconstructions, multilayer or molecular alternatives and lower-symmetry distorted forms. For each candidate, theory should predict observables that are actually measured: simulated STM/nc-AFM images, Raman-active modes, diffraction peaks, core-level shifts, optical transitions, transport signatures or phonon instabilities. Validation becomes stronger when different observables eliminate different alternatives.

The second step is to match the length scale of the claim to the length scale of the evidence. Bond-resolved nc-AFM can confirm local connectivity in a molecular fragment or surface-supported domain, but it does not automatically prove macroscopic uniformity. Raman spectroscopy can diagnose disorder, strain, doping and resonance effects, but it rarely determines a unique lattice by itself. TEM can image extended morphology and defects, but beam damage and projection effects are serious for light carbon networks. Transport can show a device-relevant response, but contacts, the substrate, grain boundaries, or a small fraction of conductive pathways may control it.\cite{Gross2009AFM,Gross2012BondOrder,Dresselhaus2010Raman,Lin2018CVDGraphene}

The third step is to report negative evidence. If a predicted lattice has unstable phonons, reconstructs during molecular dynamics, collapses below a critical tube diameter or cannot be distinguished spectroscopically from a simpler defect model, that result is valuable, because it prevents the field from accumulating attractive but weakly constrained structures. In this sense, falsification-oriented validation is not conservative bureaucracy but the route by which speculative topology--curvature design becomes reliable chemistry and materials science.

Taken together, these steps define a staged workflow, each stage of which is tied to a question that can rule out an attractive but incorrect structural assignment; the rows of Fig.~\ref{fig:prediction-validation} follow the same sequence. At the structure-proposal stage, the target topology should be compared with explicit alternatives, including defects, reconstructions, multilayers and substrate variants; otherwise, an ambiguous dataset may be fitted to a single ideal structure by construction. Energetics and dynamics should then establish at least local plausibility through geometry optimisation, relative energies, phonons and finite-temperature dynamics with adequate cell sizes, rather than treating a high-energy or dynamically unstable motif as a material. Pathway assessment should ask whether accessible precursors, surfaces, pressure conditions or competing phases offer a realistic route and, where possible, quantify kinetic barriers; synthesisability cannot be inferred from a relaxed geometry alone.

The next stages should connect theory directly to observables. Microscopy, diffraction, Raman, core-level, optical and transport fingerprints should be simulated before comparison with experiment, so that theory predicts quantities that can actually be measured. Independent local imaging, spectroscopy and mesoscale characterisation should converge on the same topology rather than allowing a single technique to carry the assignment. Domain-size statistics, sample-to-sample reproducibility and defect-density estimates are required to distinguish a local motif from an extended lattice. Finally, operational stability must be tested under the thermal, chemical, electrochemical, mechanical or photonic environment relevant to the intended use; a structure validated only under unrelated conditions is not yet validated for the application.

A fourth requirement, which cuts across all of these stages, is reproducible reporting. Carbon lattice papers often contain information that is sufficient for a reader to understand the authors' interpretation but insufficient for another group to repeat the structural assignment. A reusable record should include atomic coordinates, lattice vectors, defect models, simulated observables, synthesis conditions, raw or minimally processed spectra and images, and the scripts used to transform raw data into the reported descriptors. The FAIR principles---findable, accessible, interoperable and reusable data---were not developed specifically for carbon materials, but they provide an appropriate minimum aspiration for this field.\cite{Wilkinson2016FAIR} High-throughput resources such as the Materials Project show how standardised structures, metadata and workflows can accelerate reuse in inorganic materials, even though analogous community databases for exotic carbon lattices remain less mature.\cite{Jain2013MaterialsProject}

For topology-rich carbon systems, reproducibility also requires the reporting of negative results and failed structures. If a proposed graphyne nanotube reconstructs below a certain radius, the critical diameter and the reconstructed geometry should be reported. If a GNR precursor gives multiple products, the minor products should be documented when they affect interpretation. If a machine-learning potential is used to screen strained or defective carbon networks, the training-domain coverage should be stated explicitly because extrapolation to unusual ring motifs, bond breaking or high curvature is a common risk.\cite{Rowe2020GAP20} This information is not a bureaucratic supplement; it is part of the scientific claim.

The same reporting logic should apply to figures. A ball-and-stick structure is useful for communication, but it does not establish a material. A convincing figure set should connect structure, evidence and falsification, as Figs.~\ref{fig:prediction-validation} and \ref{fig:fingerprint} attempt to do. For example, a proposed non-hexagonal nanotube should include the parent sheet, the rolling vector or construction rule, the relaxed tube, the phonon or finite-temperature stability check, and simulated experimental fingerprints. A proposed on-surface network should include the precursor, reaction pathway, atomically resolved image, simulated image and competing structural assignments. A proposed functional material should include the structure before and after operation. Without this chain, the figure may be visually persuasive but scientifically incomplete.

The reporting package should also depend on the type of claim. For a predicted two-dimensional lattice, reusable evidence should include relaxed coordinates, lattice vectors, ring statistics, relative energies and competing phases, along with phonons, a finite-temperature test when feasible, convergence settings, and simulated spectra or images; this allows independent stability checks rather than relying on a drawing alone. A predicted nanotube or nanoscroll should also specify the parent lattice, construction rule, diameter or curvature distribution, and relaxed geometry, followed by curvature energy, reconstruction thresholds, finite-temperature persistence, and inner/outer-surface descriptors, so an ideal roll-up is not confused with a realised one-dimensional material. For an on-surface network, the molecular precursor, substrate, annealing or coupling conditions and atomically resolved structural model should be accompanied by STM/nc-AFM simulations, domain statistics, defect densities and tests of substrate dependence, which distinguish local connectivity from an extended free-standing materials claim.

Corresponding experimental families need equally specific records. Graphdiyne or other acetylenic films should report the synthetic route, substrate, thickness or layer information and acetylenic-content analysis, then combine Raman/IR, diffraction or microscopy with impurity/defect assessment and comparison among candidate lattices; this separates generic acetylenic carbon from assignment to a specific ideal network. GNRs and nanographenes should document precursor design, edge and end structure, passivation and the exact carbon backbone, with bond-resolved imaging, STS or transport, spin spectroscopy where relevant and comparison with many-body or DFT models. Application devices should retain the structure before integration, processing route, contacts, electrolyte or operating environment and post-operation structure, together with device statistics, controls, durability and failure-mode analysis, because only then can one test whether the proposed topology--curvature descriptor survives processing and operation.

\subsection{Validation standards and common pitfalls}

Table~\ref{tab:methods-validation} summarises what each computational and experimental method constrains, its most common ambiguity and its best complement. On this basis, a minimum evidence package for a new planar carbon lattice should contain five elements. First, a local structural probe should directly image, or strongly constrain, the intended ring connectivity. Second, an ensemble method should quantify domain size, disorder, layer number and impurities. Third, spectroscopy should confirm the expected bonding environment and identify functional residues, adsorbates or catalyst contamination. Fourth, simulated observables should be compared with experimental images and spectra for more than one plausible structure. Fifth, the synthesis should be reproducible, with the substrate, transfer, cleaning and environmental conditions reported in enough detail to explain variability.

The most common pitfall is to confuse agreement with one descriptor for proof of the full topology. A calculated band gap close to an experimental value does not uniquely identify a lattice. A broad Raman signature consistent with \(sp^2\) carbon does not establish a particular ring sequence. A visually periodic STM image may reflect electronic contrast, not nuclear positions. A stable DFT geometry may be a metastable minimum unreachable by the claimed synthesis. A high-resolution image of a small domain does not prove that the bulk film has the same order.

\begin{table*}[!tp]
\caption{Methods, observables and validation limits for topology-rich carbon lattices. The most reliable assignments combine local imaging, ensemble spectroscopy, simulated observables and explicit comparison with alternative structures.}
\label{tab:methods-validation}
\footnotesize
\begin{tabularx}{\textwidth}{p{0.15\textwidth}p{0.29\textwidth}p{0.29\textwidth}p{0.19\textwidth}}
\toprule
Method or evidence type & What it constrains & Common ambiguity & Best complement \\
\midrule
DFT relaxation & Local minima, bond lengths, charge redistribution, relative energies and adsorption geometries & Does not prove synthetic accessibility, finite-temperature persistence or correct quasiparticle gaps & Phonons, molecular dynamics, many-body calculations and pathway modelling \\
Phonons & Harmonic dynamical stability of an ideal periodic cell & Model-, cell- and temperature-dependent; weak instabilities may be artefacts or real reconstructions & Finite-temperature dynamics and experimental vibrational spectra \\
ML potentials & Large-cell dynamics, defects, fracture, amorphisation, scrolling and rare events & Transferability can fail for unusual bonding, high curvature, surfaces or reactive chemistry & DFT validation on representative out-of-sample structures \\
Kinetic or pathway modelling & Competing products, barriers, precursor selectivity and surface assistance & Barriers are sensitive to substrate, coverage, charge state and solvent or vacuum environment & Experimental intermediates, temperature-dependent synthesis and in situ spectroscopy \\
STM/STS & Surface periodicity, electronic states, local density of states and edge or end states & Electronic contrast may not equal atom positions; substrate strongly matters & nc-AFM, simulated STM and spectroscopy \\
nc-AFM & Local bonding skeleton, intramolecular contrast and sometimes bond-order trends & Tip artefacts, height effects, charge effects and limited field of view & DFT-supported image simulation and ensemble probes \\
TEM/STEM and diffraction & Domain size, lattice order, amorphous networks, projected structure and defects & Beam damage, projection averaging, stacking ambiguity and sample-selection bias & Low-dose protocols, spectroscopy and simulated diffraction \\
Vibrational, core-level and magnetic spectroscopies & Bonding environment, defects, functional groups, hybridisation, composition and ensemble order & Spectra are often non-unique and sensitive to disorder, strain, doping and substrate & Structural imaging, isotope or excitation-dependent measurements and simulated spectra \\
Transport and optics & Functional electronic, excitonic and device-level behaviour & Contacts, disorder, screening, finite domains and environment can dominate & Structural validation, device modelling and independent spectroscopy \\
\bottomrule
\end{tabularx}
\end{table*}

A second pitfall is to understate the role of the substrate. Many on-surface carbon lattices are grown, stabilised and measured on metals. The metal can catalyse reactions, template registry, donate or withdraw charge, screen Coulomb interactions and alter apparent electronic gaps. The experimentally realised object is therefore often ``carbon lattice on substrate'', not the free-standing lattice assumed in a calculation. This does not weaken the result; it changes the definition of the material, which should be stated explicitly.

A third pitfall is to treat defects only as noise. In carbon lattices, defects are often the bridge between synthesis and function. Vacancies, non-hexagonal rings, edge terminations, residual hydrogens and heteroatoms can determine reactivity, magnetism, transport and spectroscopy. Validation should therefore report defect populations rather than merely seeking a perfect ideal cell. For amorphous and partially ordered monolayers, the distribution of rings is itself the structural result.

A fourth pitfall is to compare ideal and experimental materials at different length scales. Many calculations use infinite periodic cells, whereas experiments may produce molecules, finite ribbons, local domains, stacked films or supported samples. A good comparison should therefore specify the structural unit being compared. For example, the phrase ``graphdiyne film'' may refer to a multilayer film on copper, an ultrathin transferred film, a nanowall, a nanotube array, or a model monolayer. These objects share motifs, but they are not interchangeable materials.

A fifth pitfall is to omit negative evidence. If a proposed topology would produce a strong acetylenic IR mode, a distinctive diffraction periodicity, a characteristic radial-breathing feature or a topological edge state, the absence of that signature should be discussed explicitly. Negative evidence is especially valuable when several structures could fit the same positive observation. In practice, a validation table should list not only what was observed but also which plausible alternatives were excluded, as in the elimination matrix of Fig.~\ref{fig:fingerprint}h.

We therefore recommend an explicit evidence statement whenever a material is discussed, an approach that we have tried to follow throughout this Review. The statement should answer four questions: Is the structure predicted or experimentally realised? Is it free-standing, substrate-bound, supported, suspended or transferred? What length scale has been validated: molecule, finite ribbon, local domain, film or bulk sample? Which observables rule out the most likely alternative structures? Such statements make the literature more useful to theorists and experimentalists alike, and they help to avoid the recurring problem of treating all carbon-lattice names as equally established materials.

A compact reporting checklist would make the field more comparable. For every predicted lattice, authors should provide atomic coordinates, lattice vectors, ring statistics, density, reference energy, phonon calculation details, finite-temperature simulation conditions and a list of plausible reconstructions. For every one-dimensional descendant, they should report the parent lattice, construction operation, diameter or width, boundary condition, edge termination, curvature descriptor and whether the structure is closed, open or scrolled. For every experimental sample, they should report the synthesis route, substrate, domain size, layer number, transfer history, defect density, spectroscopic fingerprints, local structural evidence and reproducibility across multiple regions or samples.

This checklist is not intended to slow the field down, but to make strong claims portable. The best carbon-lattice papers already combine design, synthesis, microscopy, spectroscopy and theory; the remaining challenge is to make this integration routine. When this happens, topology-rich carbon will move from a catalogue of proposed allotropes towards a predictive chemistry in which a target connectivity, curvature and dimensionality can be connected to a plausible route, a measurable fingerprint and a functional test. The final section considers what is needed to reach that point.

\section{Perspectives and outlook: towards predictive topology--curvature design}
\label{sec:perspectives-outlook}

The central message of this Review is that topology and curvature should be treated as coupled design variables rather than as separate descriptors. Ring statistics, connectivity, pore geometry, edge structure, rolling direction and curvature define which electronic states are allowed, where strain is stored, which bonds become chemically activated, and how a two-dimensional parent can be transformed into a nanotube, nanoribbon or nanoscroll. The next stage of the field should therefore move beyond enumerating attractive carbon networks toward a predictive, experimentally testable discipline of topology--curvature design.

This transition will require a change in emphasis. A candidate lattice should no longer be considered mature because it has a relaxed structure and an interesting band structure. Instead, the most useful prediction includes a plausible formation route, competing products, computed experimental fingerprints, and clear criteria by which the proposed structure could be disproved. This standard is demanding, but it is consistent with the direction of modern data-driven materials science, where high-throughput databases, machine-learning potentials, automated experiments and FAIR data infrastructures are increasingly used to connect prediction, synthesis and validation.\cite{Jain2013MaterialsProject,Tabor2018SmartAutomation,Draxl2018NOMAD,Wilkinson2016FAIR}

We propose a simple organising principle for future work: every new carbon lattice should pass through three filters before it is promoted as a promising material. The first is \emph{local physical plausibility}: the bonding, phonons, finite-temperature behaviour and relevant competing structures must be examined. The second is \emph{pathway plausibility}: a candidate should be linked to precursors, surfaces, templates, chemical transformations or curvature constraints that could plausibly create it. The third is \emph{fingerprint falsifiability}: the proposed structure should generate simulated observables that let an experimentalist distinguish it from defective graphene, amorphous carbon, graphitic fragments, or mixed-domain products. The most important future shift is therefore not simply to calculate more structures, but to calculate structures in a form that can be made, measured, rejected or improved.

\subsection{From hypothetical lattices to pathway-aware design}

Many hypothetical carbon lattices are compelling because they combine structural simplicity with unusual electronic, mechanical or chemical properties. Yet carbon is also difficult to predict because many phases are close in energy, many local bonding patterns are metastable, and different networks can be connected by bond rotations, chain rearrangements, edge reconstruction, or substrate-mediated reactions. For this reason, a low formation energy or an absence of imaginary phonons should be treated as the beginning of a synthesis argument, not as its conclusion.

Pathway-aware design asks a different question from conventional structure prediction. It does not only ask whether a target lattice is a local minimum; it asks whether known or chemically plausible precursors, catalysts, substrates, temperatures and environments can favour that lattice over neighbouring alternatives. The contrast between ideal and real chemical vapour deposition of graphene is instructive: CVD can produce large-area graphene, but real films are affected by grain boundaries, wrinkles, contamination, transfer steps and growth-rate limitations.\cite{Lin2018CVDGraphene} A similar gap must be expected for emerging carbon lattices, especially those containing acetylenic linkages, non-hexagonal rings or large pores.

The most successful recent examples already contain elements of pathway-aware thinking. Researchers obtained graphdiyne films by cross-coupling chemistry on copper, where the precursor and catalytic surface encode aspects of the intended network.\cite{Li2010Architecture} Atomically precise graphene nanoribbons use designed molecular precursors to determine width and edge topology.\cite{Cai2010GNR,Ruffieux2016ZGNR} The biphenylene network shows that on-surface synthesis can access a non-hexagonal all-carbon sheet, which local probes validate.\cite{Fan2021Biphenylene} These examples suggest a practical rule: the more unusual the target topology, the more important it becomes to encode that topology into the precursor, substrate or growth pathway.

Future predictions will be far more valuable if every proposed carbon lattice is accompanied by a minimal pathway dossier:
the assumed precursor or parent structure; the elementary bond-forming and bond-breaking operations needed to reach the target; likely competing products; the role of the substrate or environment; and at least one simulated observable that would distinguish the target from nearby alternatives. This does not require every theoretical paper to become a synthesis paper; it requires theoretical proposals to be formulated in a way that experimentalists can test and falsify.

A useful pathway dossier should also distinguish four different meanings of ``stability''. Thermodynamic stability refers to the relative free energy with respect to competing phases or fragments. Dynamical stability refers to the absence of unstable vibrational modes around the proposed structure. Kinetic stability concerns the height of barriers connecting the target to reconstructed or decomposed structures. Operational stability describes persistence under the conditions where the material is meant to function: current, electrolyte, irradiation, humidity, oxygen, heat, strain or substrate contact. Many carbon lattices satisfy one or two of these criteria while failing another. A porous sheet may be dynamically stable in vacuum but collapse on adsorption; a narrow tube may remain intact in molecular dynamics but require a precursor route that is not chemically credible; a defect-rich product may be stable under ambient conditions but no longer possess the property that motivated the ideal structure.

This distinction is particularly important for one-dimensional descendants. Rolling a parent lattice into a tube changes strain distribution and eliminates lateral edges; cutting creates reactive edges and valley-mixing boundary conditions; scrolling introduces curvature without a closed circumferential quantum number. Pathway-aware design should therefore not treat nanotubes, nanoribbons and nanoscrolls as interchangeable geometries; each is associated with different likely synthesis routes, defect classes, characterisation signatures and failure modes.

Historical precedents support this pathway-centred view. The identification of \ce{C60} was followed by a macroscopic production route that made fullerene chemistry broadly accessible, and graphene became widely available through the development of scalable growth methods such as chemical vapour deposition.\cite{Kroto1985C60,Kratschmer1990FullereneProduction,Mattevi2011GrapheneCVD,Edwards2013GrapheneSynthesis,Li2016GrapheneCVDReview} In both cases, access to the material depended on a pathway rather than on the structural concept alone.

\subsection{Benchmark datasets and reproducible descriptors}

A second priority is creating benchmark datasets designed specifically for topology-rich carbon. General materials databases have transformed many areas of computational materials science by making structures, energies and derived properties searchable and reusable.\cite{Jain2013MaterialsProject} The same philosophy is needed here, but with descriptors tailored to carbon networks: ring-size distribution, ring adjacency, pore size and neck width, areal density, edge class, curvature radius, pyramidalisation angle, bond-length dispersion, sublattice balance, defect density and evidence status.

Such a benchmark should include both successful and unsuccessful cases. Positive examples should include experimentally realised structures such as graphene, graphdiyne films, biphenylene networks, graphene nanoribbons, monolayer amorphous carbon, and fullerene-derived sheets. Negative or ambiguous examples are just as important: structures that reconstruct during optimisation, candidates with unstable phonons, proposed lattices whose experimental assignment remains uncertain, or syntheses that produce amorphous or mixed products. Without negative examples, machine-learning models and design rules may learn an unrealistically clean version of the field.

The data types should also be broader than total energies. A useful benchmark for topology-rich carbon would contain optimised structures, force constants, phonon spectra, elastic constants, finite-temperature trajectories, defect and edge formation energies, adsorption geometries, simulated Raman spectra, simulated STM/nc-AFM images, electron diffraction patterns, optical transitions and transport descriptors. Machine-learning interatomic potentials for carbon, such as GAP-20, show that broad training and testing across crystalline, amorphous, surface and defect-containing structures can extend atomistic modelling beyond the length and time scales accessible to direct ab initio simulation.\cite{Rowe2020GAP20} The risk is extrapolation: models trained mostly on dense or weakly curved carbon may not be reliable for strained pores, highly curved tubes, radical edges or substrate-bound intermediates unless those environments are included explicitly.

The FAIR principles---that data should be findable, accessible, interoperable and reusable---are not an administrative detail but a scientific requirement in this field.\cite{Wilkinson2016FAIR} NOMAD and related infrastructures illustrate how computational materials data can be stored, normalised, mined and reused.\cite{Draxl2018NOMAD} For planar carbon lattices and their one-dimensional descendants, a FAIR dataset should also report uncertainty: convergence thresholds, exchange--correlation functional, supercell size, effective thickness convention for 2D mechanics, diameter definition for nanotubes, edge termination, substrate model and the method used to assign rings and pores. Reproducibility will remain limited if the community reports only images and material names rather than complete atomic coordinates and metadata.

The recent expansion of data-driven materials discovery illustrates both the opportunity and the risk. Large graph-network models have been used to propose very large numbers of stable inorganic crystals from first-principles data and learned interatomic potentials.\cite{Merchant2023GNoME} Such scale is impressive, but it should not be confused with solved synthesis. A critical response to that work emphasised that proposed compounds still need to satisfy novelty, credibility and utility, and that domain expertise in crystallography and synthesis remains essential.\cite{Cheetham2024AIDriving} The lesson for planar carbon lattices is direct: large enumerations of hypothetical carbon graphs should be treated as search spaces, not as discoveries. Discovery requires a chain of evidence connecting graph, geometry, bonding, pathway, fingerprint and function. The rapid development of materials databases, machine-learned stability predictors and autonomous experimentation is making such chains increasingly testable at scale,\cite{Horton2025MaterialsProject,Goodall2022CoarseGraining,Griesemer2023MLStability,MacLeod2020SelfDrivingLab,Liang2024AMASE} provided that the carbon-specific descriptors and evidence classes discussed in this Review are built into them.

A minimum reporting standard for topology--curvature carbon lattices should therefore be organised around seven information classes. The atomic structure should be reproducible from reported coordinates, lattice vectors, termination, substrate or vacuum model and relaxation protocol. Topology should be quantified through ring statistics, ring adjacency, pore dimensions, edge type, defect density and the evidence class, preventing structurally different systems from being hidden under the same material name. Geometry and curvature require an explicit diameter definition for tubes, scrolling radius where relevant, local pyramidalisation, strain distribution and bond-length dispersion, because these connect deformation to electronic, mechanical and chemical response. Energetics and stability should include relative energies, phonons, finite-temperature tests, kinetic barriers when available and competing phases, which distinguish a local minimum from a plausible material. Electronic-structure reporting should state the functional or Hamiltonian, spin treatment, band-alignment convention, band-gap method and uncertainty so that semilocal band structures or unsupported magnetic claims are not overinterpreted. Experimental fingerprints should include, as appropriate, simulated Raman, IR, EELS, diffraction, STM/nc-AFM, optical or transport observables to make the structural model falsifiable. Finally, coordinates, scripts, descriptors, negative results and metadata should be deposited in reusable form so that the study can support FAIR reuse, benchmarking and machine-learning development.

\subsection{Theory--experiment loops}

The most productive future workflow will be a loop rather than a line. In the simplest version, theory proposes a topology and computes fingerprints; synthesis attempts the corresponding pathway; characterisation constrains the actual product; and the discrepancy between predicted and measured observables updates the model. Such loops are not yet routine for carbon lattices, but the necessary pieces already exist.

Autonomous and closed-loop materials platforms show how computation, literature-derived knowledge, machine learning, robotics and active learning can be integrated. The A-Lab, for example, combined large-scale phase-stability data, literature-trained models and robotic experiments, reporting the realisation of 41 compounds from 58 targets over 17 days of operation.\cite{Szymanski2023ALab} Reviews of self-driving laboratories emphasise that autonomous synthesis requires not only robotics, but also automated interpretation of characterisation data and active-learning algorithms that choose the next experiment.\cite{Szymanski2021Autonomous} Other demonstrations, such as hierarchical active learning of nonequilibrium phase diagrams, show how physical constraints and uncertainty estimates can accelerate exploration of metastable synthesis spaces.\cite{Ament2021SARA}

Carbon-lattice synthesis will need a specialised version of this idea. The optimisation target cannot be only yield or a scalar property. It must include structural evidence: the probability that a measured image, spectrum or diffraction pattern corresponds to a particular topology rather than to a defect-rich variant. High-resolution scanning probe microscopy already provides a route to such comparisons. nc-AFM with functionalised tips can resolve molecular skeletons and on-surface products, and deep-learning approaches can infer molecular configurations from stacks of AFM images.\cite{Gross2009AFM,Alldritt2019AFM} For carbon networks, the natural extension is probabilistic structural assignment: a measured dataset should be compared with a library of candidate structures, defects, domains and substrate registries, returning not a single name but a ranked set of structural hypotheses with uncertainties.

Raman spectroscopy provides a complementary ensemble-level loop. It is sensitive to defects, strain, doping, dimensionality and nanotube diameter, and it can distinguish features of graphene and nanotube-like carbon systems when interpreted within the correct resonance and disorder framework.\cite{Dresselhaus2010Raman} The limitation is that Raman spectra are not unique fingerprints of topology. A robust assignment should therefore combine local probes, ensemble spectroscopy and simulations of the same observables. In the next stage of the field, a proposed new carbon lattice should be accompanied by an open set of simulated fingerprints, not only by an image of the ideal structure.

The loop should also include negative feedback. Failed syntheses, ambiguous spectra and reconstructed structures are not merely unsuccessful attempts; they are data about the topology--curvature landscape. For example, a failed attempt to make a porous sheet may reveal that a pore neck reconstructs, that an acetylenic linkage oxidises, or that the substrate templates a different ring pattern. A simulation that predicts a target structure but gives a Raman spectrum incompatible with experiment is similarly valuable. These negative constraints should be recorded because they define the boundaries of synthetic accessibility.

\begin{figure*}[!tp]
    \centering
    \includegraphics[width=1\linewidth]{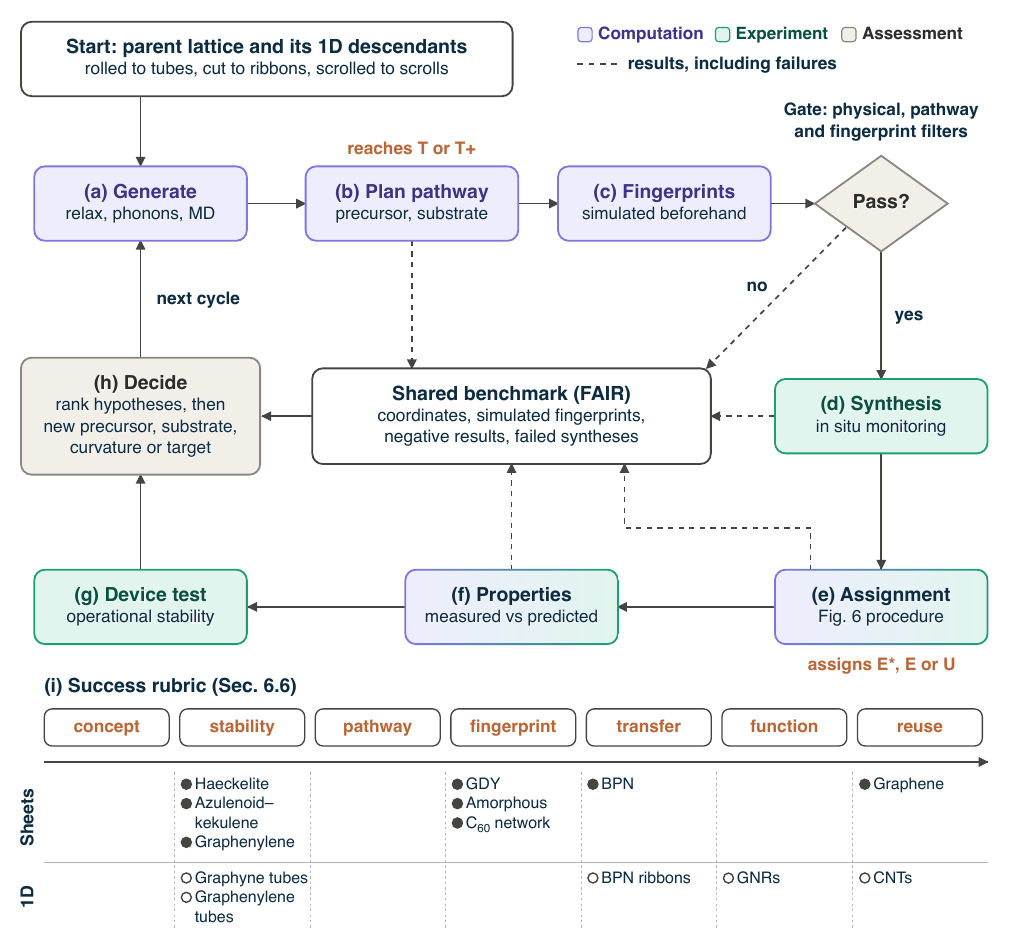}
    \caption{Roadmap for predictive topology--curvature design. Frame colours follow Fig.~\ref{fig:prediction-validation}. Starting from a parent lattice and its one-dimensional descendants, theory (a) generates candidates, (b) plans a synthesis pathway and (c) simulates fingerprints before any experiment (classes T or T+). Candidates that pass the physical, pathway and fingerprint filters proceed to (d) synthesis with in situ monitoring, (e) multimodal assignment (as in Fig.~\ref{fig:fingerprint}; classes E*, E or U), (f) property measurement and (g) device tests. (h) The decision stage selects the next precursor, substrate, curvature constraint or target. All results, including failures (dashed arrows), enter a shared FAIR benchmark. (i) Success rubric of Section~\ref{sec:success}: each family is placed at the highest level reached in the literature, with sheets (filled circles) and one-dimensional descendants (open circles) shown separately; the biphenylene network (BPN) and graphdiyne (GDY) are the worked examples of Figs.~\ref{fig:prediction-validation} and \ref{fig:fingerprint}. Only graphene and carbon nanotubes have reached community reuse.}
    \label{fig:topocarb-roadmap}
\end{figure*}

Fig.~\ref{fig:topocarb-roadmap} assembles these elements into a practical closed-loop workflow for topology-rich carbon. The loop starts with a candidate parent lattice and a set of one-dimensional descendants. The theoretical stage would compute stability, transformation pathways and fingerprints for the ideal structures and plausible defects. The synthetic stage would implement the most plausible pathway with in situ or post-synthesis monitoring. The characterisation stage would compare measured observables with a candidate library. The decision stage would update the probability of each structural hypothesis and choose a new precursor, substrate, curvature constraint or target. Crucially, all results, including failed syntheses and rejected candidates, would enter a shared FAIR benchmark (dashed arrows in Fig.~\ref{fig:topocarb-roadmap}). Such a workflow is more realistic than expecting a single calculation or a single microscopy image to establish a new carbon allotrope.

\subsection{Disruptive opportunities}

Beyond methodology, several scientific opportunities justify treating topology--curvature design as more than a classification exercise. The first is programmable porosity. Intrinsic carbon pores could be designed with specific size, shape, edge chemistry and curvature, allowing selective gas, water, ion or molecular transport. Fast transport through sub-2~nm carbon nanotube membranes already shows how one-dimensional carbon channels can produce flow behaviour that is not captured by simple continuum expectations.\cite{Holt2006FastTransport} The challenge is to transfer this level of control from conventional nanotubes to porous planar lattices, graphdiyne-like networks and scrolled or tubular descendants with defined pore orientation.

A second opportunity is curvature-selected electronics. In graphene-derived nanotubes, curvature changes orbital alignment, subband positions and small gaps in nominally metallic systems.\cite{Ouyang2001MetallicCNTGaps,Charlier2007CNTReview} In more complex parent lattices, curvature could do more than perturb a known band structure: it may select which local motifs dominate transport, change the relative coupling of inequivalent pores, or activate states that are weakly coupled in the plane. This opportunity is especially attractive for anisotropic and non-hexagonal lattices, where rolling direction can convert a two-dimensional anisotropy into a one-dimensional electronic filter.

A third opportunity is topology-controlled chemistry. Curvature, pore edges, non-hexagonal rings and acetylenic linkages can localise strain and charge, creating regions that are more reactive than the basal plane of graphene. This does not mean that every highly curved or defective site is useful. High reactivity must be balanced against chemical durability and reversibility. For catalysis, sensing, and energy storage, the relevant target is not simply maximum binding, but a controlled distribution of binding sites whose strength, accessibility, and stability match the operating environment. Examples from nanotube sensors, nitrogen-doped nanotube electrocatalysts and nanotube-based electrochemical capacitors show how one-dimensional carbon systems can convert structural and chemical features into function.\cite{Kong2000Sensors,Gong2009NCNTORR,Niu1997CNTCapacitors}

A fourth opportunity is all-carbon quantum, spin and optoelectronic functionality. Nanoribbons with defined zigzag edge topologies provide a route to edge-localised electronic states, while semiconducting nanotubes exhibit strong excitonic effects because of reduced dimensionality and weak screening.\cite{Ruffieux2016ZGNR,Wang2005CNTExcitons} The long-term opportunity is not merely to reproduce these effects in new materials, but to design parent lattices whose ring topology, curvature and edge structure determine localisation, selection rules and environmental sensitivity from the outset.

Finally, mechanically reconfigurable carbon electronics remain underexplored. Nanotubes, nanoscrolls and porous ribbons can bend, flatten, twist or change overlap. If such deformations are reversible, the material could become a strain-programmable conductor, sensor, resonator or molecular gate. The challenge is to identify geometries where deformation changes the electronic or transport response without causing irreversible reconstruction.

The disruptive element in all these opportunities is the coupling of descriptors. A pore is not only a void; it is also an edge, a mechanical weak point, a confinement volume and a chemical environment. Curvature is not only a radius; it is also an orbital rotation, a strain field and sometimes an electrostatic asymmetry between inner and outer surfaces. A nanoribbon edge is not merely a boundary; it can define a magnetic state, a topological class or a chemical vulnerability. The field will mature when these descriptors are optimised together, rather than one at a time.

\subsection{Ten testable questions}

The field will progress faster if future work is organised around questions that can be answered experimentally and computationally. We propose the following ten as a compact research agenda.

\begin{enumerate}[leftmargin=*,itemsep=2pt]
  \item Which non-hexagonal carbon lattices can be synthesised as extended domains rather than local surface motifs?
  \item Can a substrate or template stabilise a topology that is unstable as a free-standing sheet, and can that topology survive transfer or encapsulation?
  \item Which structural descriptors of a parent sheet survive rolling, cutting or scrolling into a one-dimensional system?
  \item What is the smallest tube or scroll radius at which pores remain open rather than collapsing or reconstructing?
  \item Can curvature create a qualitative electronic transition in a non-hexagonal or porous lattice, rather than only shifting an existing gap?
  \item Which spectroscopic signatures uniquely distinguish a target topology from defective graphene, amorphous carbon or mixed-domain products?
  \item How much defect density can a proposed topology tolerate before its defining property is lost?
  \item Can carbon-only pores or channels deliver selective molecular or ionic transport under realistic chemical conditions?
  \item What reporting standard would make simulated and experimental carbon-lattice structures reusable by other groups?
  \item Which topology--curvature designs offer a property advantage that survives integration into an actual device geometry?
\end{enumerate}

Several of these questions define the next validation frontier and can be translated into concrete tests. First, the field must establish whether non-hexagonal lattices can be synthesised as extended domains rather than only as isolated local motifs; that claim requires atomically resolved imaging, diffraction or statistically meaningful domain analysis together with an independent spectroscopic fingerprint. Second, the possibility that curvature stabilises a topology that is unstable when free-standing should be tested by matched free-standing and substrate-supported calculations, synthesis under controlled curvature or confinement and direct structural tracking; success would establish genuinely curvature-selected carbon phases. Third, the inheritance problem should be addressed experimentally by controlled comparisons between a parent lattice and its nanotube, nanoribbon or nanoscroll descendant, thereby defining which structure--property rules are transferable. Fourth, intrinsically porous lattices should be followed as a function of tube diameter or scroll geometry using structural measurements, simulations and transport tests to determine whether their pores remain open and useful for molecular sieving or ion transport. Fifth, structural assignments should report uncertainty through shared descriptors, explicit candidate libraries, simulated fingerprints and, where possible, probabilistic comparisons with experiment; this would improve reproducibility and reduce overassignment. Finally, device relevance must be tested under realistic contacts, substrates, electrolytes and chemical environments so that intrinsic promise can be separated from usable function.

\subsection{What would constitute success for the field?}
\label{sec:success}

A useful way to close the Review is to define success criteria that are stricter than adding new names to the catalogue of predicted carbon phases. The first criterion is structural: at least several non-hexagonal or porous carbon lattices should be reproducibly made with domain sizes, defect densities and substrate effects reported quantitatively. The second is transformational: for at least one family, a parent sheet, nanotube, nanoribbon or nanoscroll should be compared under a common descriptor framework, so that the community can see which properties are inherited and which are generated by the one-dimensional boundary condition. The third is methodological: published structures should be accompanied by reusable coordinates, simulated fingerprints and negative controls, making independent assignment possible. The fourth is functional: at least one topology--curvature descriptor should be shown to improve a device-relevant function after processing and operation, not only in an ideal isolated calculation.

These criteria are deliberately demanding. They reflect a central tension in the field: the most conceptually exciting lattices are often the least mature experimentally, whereas the most mature materials, such as graphene, conventional carbon nanotubes and selected graphene nanoribbons, are sometimes treated as already understood. A successful research programme should connect these two ends of the spectrum, using mature systems to establish reliable physical principles and emerging systems to test how far those principles can be transferred. In that sense, the topology--curvature framework proposed here is not a taxonomy of all possible carbon networks, but a way of deciding which networks are worth making, which claims are sufficiently supported and which measurements would most effectively change our understanding.

A final success criterion is cultural. The field would benefit if authors, reviewers and editors expected every proposed carbon lattice to answer four questions: What is the topology? What evidence distinguishes it from plausible alternatives? What mechanism links that topology to the claimed property? What experiment or calculation could falsify the assignment? If these questions become routine, the literature will become more cumulative. Predicted structures will guide synthesis more effectively; failed syntheses will constrain theory; and experimental fingerprints will become benchmarks rather than isolated observations.

The most urgent synergies are best formulated as paired theoretical and experimental requirements. For instance, predicting a curvature-selected electronic transition is only useful if the proposed transition produces a measurable spectroscopic, transport or scanning-probe signature. Conversely, observing an unusual spectral feature is only useful for structure discovery if theory has supplied a library of plausible topologies and defect alternatives. The central difficulty is not the absence of computational or experimental tools; it is the lack of integrated standards for using them together.

A particularly promising route is to treat topology--curvature descriptors as common variables shared by theory, synthesis and characterisation. A chemist can design a precursor to impose a ring sequence, a physicist can calculate how that sequence changes boundary states or phonon modes, and a microscopist can test whether the intended connectivity survives on the surface. A data scientist can then encode the same structure in a searchable form. This shared descriptor language would make it possible to compare a theoretical graphyne nanotube, an on-surface porous carbon network, a nanoribbon heterojunction and an amorphous monolayer within the same conceptual framework, even though their levels of order and evidence differ.

The risk is that the field may split into two literatures: one that predicts many ideal carbon networks with limited synthetic grounding, and another that reports experimentally complex carbon materials with insufficient atomistic assignment. The topology--curvature framework is meant to prevent that split. Its purpose is to ask every theoretical structure to produce experimental fingerprints and every experimental structure to be tested against a physically meaningful set of alternatives. Only then can the central promise of this Review---transferable rules from two-dimensional lattices to their one-dimensional descendants---become more than a useful narrative.

The corresponding success rubric can be expressed as a progression of levels, which Fig.~\ref{fig:topocarb-roadmap}i uses to place each lattice family at the highest level it has reached so far. At the \emph{concept} level, theory should provide a chemically sensible topology, coordinates and descriptor set, while experiment identifies a precursor, motif or comparison material; the outcome is a plausible and falsifiable structural hypothesis. At the \emph{stability} level, energetics, phonons, finite-temperature tests and competing structures should be paired with conditions under which the target is expected to persist, ensuring that the result is more than a relaxed drawing. At the \emph{pathway} level, theory should specify a reaction, surface, pressure, template or curvature route with likely intermediates, while synthesis and control experiments are designed to test the mechanism as well as the product. At the \emph{fingerprint} level, simulated microscopy, spectroscopy, diffraction or transport for both the target and plausible alternatives should be compared with multimodal measurements at matching length scales, so that assignment proceeds by exclusion rather than visual resemblance.

Higher levels require transfer and function. \emph{Descriptor transfer} should compare a parent lattice and its one-dimensional descendant using common topology--curvature variables and controlled experimental series varying width, diameter, edge or curvature, providing direct evidence for inherited, renormalised or newly created properties. At the \emph{function} level, calculations should include realistic boundaries, contacts, or environments, and experiments should include device controls and post-operation structural checks; success means the proposed mechanism survives processing and operation. Finally, \emph{community reuse} requires coordinates, scripts, negative examples and metadata, together with raw or minimally processed experimental data, calibration and uncertainties, turning an individual result into a benchmark for future theory and experiment. Measured against this rubric, the field is still young (Fig.~\ref{fig:topocarb-roadmap}i). Only graphene and carbon nanotubes have reached the level of community reuse, and atomically precise GNRs the function level. The biphenylene network and its ribbons have reached descriptor transfer, graphdiyne, amorphous monolayers and the \ce{C60} network the fingerprint level, whereas Haeckelite, azulenoid--kekulene and graphenylene sheets, as well as graphyne and graphenylene nanotubes, remain at the stability level.

\subsection{Conclusions}

Topology determines the allowed connectivity of a carbon lattice, but geometry and curvature decide how that connectivity is realised in space. A planar graph, a relaxed sheet, a nanotube, a nanoribbon and a nanoscroll may share local bonding motifs while exhibiting different boundary conditions, orbital alignments, strain fields, surface accessibility and reactivity. For this reason, rolling, cutting and scrolling should be understood as structural transformations that change the physical problem, not merely as changes of shape.

The strongest structure--property rules are conditional. Porosity can enhance accessibility but reduce stiffness. Curvature can increase reactivity but lower chemical robustness. One-dimensional confinement can open gaps and strengthen excitonic effects, but it also increases sensitivity to edges, contacts, disorder and environment. Non-hexagonal rings can create useful local states, but those states may be fragile if the lattice reconstructs or if the experimental product contains multiple domains.

The next stage of the field should therefore combine three practices. First, predictions should be pathway-aware, with explicit competing structures and simulated observables. Second, experiments should use multimodal validation rather than single-technique assignment. Third, data should be reported in reusable form: structures, descriptors, spectra, images, uncertainties and negative results. These practices are more demanding than current conventions, but they are necessary if planar carbon lattices and their one-dimensional descendants are to become a predictive materials platform rather than a catalogue of names.

The opportunity is substantial. A mature topology--curvature framework could enable carbon materials whose pores, edges, curvature and electronic states are designed together: selective channels, strain-tunable conductors, chemically programmed sensors, carbon-only catalytic environments and one-dimensional electronic systems with engineered confinement. The challenge is equally clear: every proposed structure must be tied to evidence, every property to a mechanism, and every mechanism to an experiment that can test it.

\section*{Author contributions}
G.B.K.: investigation, data curation, visualization (figures), writing -- original draft. R.P.: investigation, writing -- original draft, writing -- review \& editing, funding acquisition. R.M.T.: investigation, visualization (figures), writing -- original draft, writing -- review \& editing, funding acquisition. D.S.G.: conceptualization, supervision, writing -- review \& editing. L.A.R.J.: conceptualization, methodology, investigation, writing -- original draft, writing -- review \& editing, funding acquisition. A.F.F.: conceptualization, methodology, supervision, project administration, writing -- original draft, writing -- review \& editing. All authors discussed the content and approved the final version of the manuscript.

\section*{Conflicts of interest}
There are no conflicts to declare.

\section*{Data availability}
No primary research results, software or code have been included and no new data were generated or analysed as part of this Review. Any curated literature-derived datasets, figure source files or analysis scripts produced during manuscript preparation will be deposited in an appropriate repository and identified in the final statement.

\section*{Acknowledgements}
A.F.F is a fellow of the National Council for Scientific and
Technological Development (CNPq) under grant \#302009/2025-6 and
acknowledges grant \#2024/14403-4 from S\~{a}o Paulo Research
Foundation (FAPESP). D.S.G.  acknowledges the Center for Computing in
Engineering and Sciences at Unicamp for financial support through the
FAPESP/CEPID Grant (process number \#2013/08293-7). D.S.G. also
acknowledges support from INEO/CNPq and FAPESP grant \#2025/27044-5.
G.B.K. acknowledges finantial support from FAPESP (\#2024/15033-6).
R.P. acknowledges CNPq for grant \#313592/2023-3 and FAPESP for
financial support through project
\#2025/07474-5. L.A.R.J. acknowledges funding from FAPDF-PRONEM (grant
00193.00001247/2021-20), PDPG-FAPDF-CAPES Centro-Oeste (grant
00193-00000867/2024-94), CNPq (grants 301577/2025-0 and
444111/2024-7), and the Research Council of Norway (project
104795100). R.M.T. acknowledges CNPq for a Research Productivity
Fellowship (grant no. 307371/2025-5).

\bibliographystyle{achemso}
\bibliography{references}

\end{document}